\documentclass[11pt,dvipsnames]{article}
\usepackage{caption}
\usepackage{scalerel}
\usepackage{amsthm,latexsym,amsxtra,graphicx,appendix,epstopdf,feynmf,hyperref,setspace,fix-cm}
\usepackage[normalem]{ulem}
\usepackage{makeidx}
\usepackage{fullpage}
\usepackage{amsmath}
\usepackage{amssymb}
\usepackage{setspace}
\usepackage{bbm}
\usepackage{dsfont}
\usepackage{epsfig}
\usepackage[font=footnotesize,labelfont=bf,justification=centerlast,width=.94\textwidth]{caption}
\usepackage{cite}
 \usepackage{multirow}
\usepackage{array,booktabs,tabularx}
\usepackage{subcaption}
\usepackage{mathtools}
\usepackage{color}
\usepackage[makeroom]{cancel}
\usepackage{tikz}
\usepackage{pgfplots}
\usepackage{bm}

\usepackage{tensor}
\usepackage{simplewick}
\usepackage{frcursive}
\usepackage{pgfornament,multicol}
\usepackage{caption}
\usepackage{hyperref}

\usepackage[skip=0.2cm, indent=0pt]{parskip}

\hypersetup{
    colorlinks,%
    citecolor=blue,%
    filecolor=blue,%
    linkcolor=blue,%
    urlcolor=blue
}
\usepackage{float}
\usepackage{slashed}
\usepackage{tikz}
\usetikzlibrary{decorations.pathmorphing}

\hypersetup{bookmarksdepth=subsection}
\usepackage{etoolbox}
\pretocmd{\appendix}{
  \addtocontents{toc}{\protect\setcounter{tocdepth}{1}}
  \hypersetup{bookmarksdepth=section}
}{}{}

\usepackage{tcolorbox}
\usepackage{tabularx}
\usepackage{array}
\usepackage{colortbl}
\tcbuselibrary{skins}

\tcbset{tab2/.style={enhanced,fonttitle=\bfseries,fontupper=\normalsize\sffamily,
colback=Goldenrod!20!white,colframe=Blue!50!black,colbacktitle=Goldenrod!50!white,
coltitle=black,center title}}

\def\r{\rightarrow}

\newcommand{\bi}{\begin{itemize}}
\newcommand{\ei}{\end{itemize}}
\newcommand{\bea}{\begin{eqnarray}}
\newcommand{\eea}{\end{eqnarray}}

\def\={\, = \,}

\def\bomega{\bm{\omega}}
\def\r{\mathfrak{r}}

\def\L{\mathfrak{L}}

\def\r{\mathfrak{r}}

\def\bomega{{\boldsymbol{\omega}}}

\def\XXint#1#2#3{{\setbox0=\hbox{$#1{#2#3}{\int}$}
     \vcenter{\hbox{$#2#3$}}\kern-.5\wd0}}

\def\={\, = \,}

\newcommand{\beq}{\begin{equation}}

\newcommand{\eeq}{\end{equation}}

\usepackage{tikz}
\usetikzlibrary{positioning}
\usetikzlibrary{intersections}
\usetikzlibrary{fadings} 
\usetikzlibrary{arrows.meta} 
\usetikzlibrary{arrows}

\tikzfading[name=fade out,
inner color=transparent!0,
outer color=transparent!100]

\definecolor{cherryblossompink}{rgb}{1.0, 0.72, 0.77}
\definecolor{lightblue}{rgb}{0.68, 0.85, 0.9}

\usetikzlibrary{decorations.pathmorphing}
\usetikzlibrary{decorations.pathreplacing,decorations.markings}

\usetikzlibrary{backgrounds,automata}

\newcommand*{\affmark}[1][*]{\textsuperscript{#1}}

\newsavebox\CBox
\newcommand\hcancel[2][0.5pt]{%
  \ifmmode\sbox\CBox{$#2$}\else\sbox\CBox{#2}\fi%
  \makebox[0pt][l]{\usebox\CBox}%  
  \rule[0.75\ht\CBox-#1/2]{\wd\CBox}{#1}}

\numberwithin{equation}{section}
\allowdisplaybreaks  % allow page breaks in displayed eqs

\begin{document}

\vspace*{2.5cm}
\begin{center}
{ \huge {Stretched horizons near extremal black holes} }\\

\vspace*{1cm}
\end{center}

\renewcommand{\thefootnote}{\fnsymbol{footnote}}

\begin{center}
 Dami\'an A. Galante\affmark[1], Silvia Georgescu\affmark[1], and Andrew Svesko\affmark[1,2]
\end{center}
\begin{center}
{
\footnotesize
\vspace{0.2cm}
\affmark[1]Department of Mathematics, King's College London, Strand, London WC2R 2LS, UK\\
\affmark[2]Center of Gravity, Niels Bohr Institute, University of Copenhagen, Blegdamsvej 17, 2100 Copenhagen, Denmark
} 
% \affmark[4]The Center of Gravity, Niels Bohr Institute, University of Copenhagen\\ Blegdamsvej 17, DK-2100 Copenhagen Ø, Denmark
\end{center}
\begin{center}
{\textsf{\footnotesize{
damian.galante@kcl.ac.uk, silvia.georgescu@kcl.ac.uk, Andrew.Svesko@nbi.ku.dk}} } 
\end{center}

\renewcommand{\thefootnote}{\arabic{footnote}}

\vspace*{0.5cm}

%\end{center}
\vspace*{1.5cm}
\begin{abstract}

\noindent We study the linearized dynamics of Einstein--Maxwell theory with a finite
timelike boundary surrounding a Reissner--Nordstr\"om black hole. We impose conformal boundary conditions that fix the
conformal class of the induced metric and the trace of the extrinsic
curvature. For the Maxwell field, we impose Dirichlet conditions and comment
on Neumann conditions. We consider the stretched horizon limit, where the
boundary approaches the outer horizon, and the near-extremal limit, where
the inner and outer horizons nearly coincide. These limits do not commute.
Taking the stretched horizon limit first suppresses modes whose exponential
growth rates diverge at large angular momentum, whereas taking the
near-extremal limit retains them. At the outer photon sphere, the
boundary is umbilic and the growth rates remain bounded at large angular
momentum. Nonlinearly, the spherically symmetric boundary that moves away from the horizon also becomes
asymptotically umbilic. In the near-extremal limit, the spherically symmetric mode is
governed by a ``minus'' Schwarzian effective action.

\end{abstract}

\newpage

\setcounter{tocdepth}{2}
\tableofcontents

\newpage

\section{Introduction} \label{sec:intro} 

Conformal boundary conditions (CBCs), which fix the conformal class of the
induced metric and the trace $K$ of the extrinsic curvature at the boundary,
offer a promising alternative to Dirichlet boundary conditions in the study of the theory of general
relativity in the presence of timelike boundaries. The standard Dirichlet problem, that fixes the whole induced metric at the boundary, is generically, non-elliptic in Euclidean
signature \cite{Anderson:2006lqb,Witten:2018lgb} and ill-posed in Lorentzian signature~\cite{An:2021fcq}.\footnote{Though still non-elliptic, certain convexity properties in Euclidean signature can make the Dirichlet problem better behaved \cite{Anderson:2006lqb}. An analogous statement exists in Lorentzian signature as well \cite{An:2025gvr}.} Conformal boundary
conditions have been explored in a number of recent works~\cite{Odak:2021axr,Anninos:2022ujl, Anninos:2023epi,Anninos:2024wpy,Banihashemi:2024yye,Anninos:2024xhc,Banihashemi:2025qqi,Galante:2025tnt,Allameh:2025gsa,Galante:2025emz,Anninos:2025zgr,Hamdan:2026olq,Yu:2026hda,Caceres:2026yvs,Arias:2026csl,Anninos:2026bmd,Krishna:2026eoq,Galante:2026utq}.

The Euclidean problem with CBCs is elliptic~\cite{Anderson:2006lqb,Witten:2018lgb}. In Lorentzian signature,
a difficulty arises for boundaries in the conformal class of
$\mathbb{R}\times S^2$ with constant mean curvature $K$. For the static
spherical cylinder in Minkowski space, the linearized spectrum contains
modes with frequencies (in units of the inverse sphere radius) of the form $\omega\sim l+\nu l^{1/3}$, where $l$ is the angular momentum associated to the $S^2$ ~\cite{Anninos:2023epi,Liu:2024ymn}. For a given $l$, there are $(4l+2)$ modes whose $\operatorname{Im}\nu>0$, so
the exponential growth rate of those modes is unbounded as $l\to\infty$.  These modes were
used to show that solutions fail to depend continuously on the initial data~\cite{Liu:2025xij}.

Appendix~B of \cite{Anninos:2025zgr} extended the large-$l$ analysis to spherically
symmetric backgrounds of the type
\begin{equation}
    ds^2=-f(r)\,dt^2+\frac{dr^2}{f(r)}+r^2d\Omega_2^2\,.
\end{equation}
For a large class of boundaries situated at some $r=\mathfrak{r}$, the
frequencies measured with respect to $t$ take the form
\begin{equation}
    \frac{\omega\mathfrak{r}}{\sqrt{f(\mathfrak{r})}}
    =l+\nu\left(48\pi^2G_N^2\mathfrak{r}^{\,2}
         \bar{T}_{mn}\bar{T}^{mn}\right)^{1/3}l^{1/3}
    +\mathcal{O}(1)\,.
    \label{eq:intro-large-l}
\end{equation}
Here $\bar{T}_{mn}$ is the background conformal stress tensor \cite{Odak:2021axr}.
This result suggests two ways to suppress the large-$l$
growth. The first is to choose an umbilic boundary, for which
$\bar{T}_{mn}=0$. The nonlinear initial boundary value problem with
purely umbilic boundary conditions is well-posed~\cite{Fournodavlos:2021eye}. For CBCs, the
vanishing coefficient of $l^{1/3}$ suggests that umbilic background
boundaries may also be favourable. Indeed, no such growth has been found
at linear order for the $\mathrm{dS}_3$ boundary in Minkowski space~\cite{Anninos:2026bmd}
or for the photon sphere of Schwarzschild--AdS~\cite{Arias:2026csl}.

The second is to take the large-$K$ limit~\cite{Bredberg:2011xw,Anninos:2011zn, Anninos:2025zgr}. As the boundary
approaches a non-degenerate horizon at $r=r_{\mathrm h}$,
~\eqref{eq:intro-large-l} reduces at leading order in large
$|Kr_{\mathrm h}|$ to 
\begin{equation}
    \omega\simeq\frac{|\partial_r f(r_{\mathrm h})|}{2}
    \left(
        \frac{l}{|Kr_{\mathrm h}|}
        +\nu\left(\frac{l}{2|Kr_{\mathrm h}|}\right)^{1/3}+\mathcal{O}(1)
    \right)\,.
    \label{eq:intro-stretched-horizon}
\end{equation}
The expansion requires $l\gg |Kr_{\mathrm h}|$, so taking this
stretched-horizon limit first pushes the onset of $l^{1/3}$ growth to
parametrically large angular momentum. The resulting spectrum is captured
by the near-horizon Rindler geometry. In the patch between the boundary
and the horizon, imposing regularity at the future horizon gives a growing
branch that approaches an $l$-independent soft frequency
$\omega=i|\partial_r f(r_{\mathrm h})|/2=2\pi iT_{\mathrm h}$, where
$T_{\mathrm h}$ is the horizon temperature. The spectrum also contains
sound and shear modes consistent with a conformal fluid with vanishing
bulk viscosity and $\eta/s=1/(4\pi)$, as well as quasinormal-like modes
with purely imaginary frequencies.\footnote{The spectrum also contains a decaying soft mode whose leading frequency, $-2\pi i T_H$, coincides with that of the lowest quasinormal-like mode, but whose properties and subleading corrections differ.}

The prefactor in ~\eqref{eq:intro-stretched-horizon} vanishes at
extremality, where $\partial_r f(r_{\mathrm h})=0$. This suggests that
the growing modes might be further suppressed near extremality, though it might also indicate the need of rescaling the boundary clock. We test
these possibilities by studying linearized perturbations of
Reissner--Nordstr\"om (RN) black holes in Einstein--Maxwell theory \cite{Zerilli1974RN,Moncrief1974RNOdd,Moncrief1974RNEven,Moncrief1975RN}, with mass
parameter $M$ and electric charge parameter $Q$. 

The study of Einstein-Maxwell theory in the presence of boundaries obeying CBCs was initiated in \cite{Banihashemi:2025qqi}. See also \cite{Galante:2025tnt}. Here we analyze linearized dynamics in Lorentzian signature. We organize this analysis
by how we take the stretched-horizon limit $Kr_+\to\infty$, where $r_+$ is
the outer horizon radius, and the near-extremal limit $M\to Q$.

\textbf{Summary of main results and organization.} The rest of the paper is organized as follows. In Section \ref{sec:gravdynamics} we describe the background geometry in the presence of a finite conformal boundary, identifying the stretched horizon $K r_+ \to \infty$, and the near-extremal $M\to Q$ limits. This sets the stage for the linearized analysis that is described in detail in Section \ref{section3:lindynamicsKI}. The general linearized analysis uses the Kodama-Ishibashi formalism for $l \geq 2$.

We treat the $l=0,1$ modes separately. After initial exponential growth, the nonlinear $l=0$ evolution takes the boundary either to cross the outer horizon or to future null infinity, depending on the initial data. The outward branch reaches asymptotic infinity in finite boundary conformal time and becomes asymptotically umbilic. Related nonlinear behavior occurs in other examples with CBCs~\cite{Arias:2026csl,Anninos:2026bmd}. As the boundary approaches the AdS$_2$ boundary of the near-extremal throat, we find the $l=0$ mode decouples from the remaining dynamics and is governed by a Schwarzian action with the opposite overall sign to the standard Dirichlet Jackiw-Teitelboim action.

The behavior of the modes with $l \geq 2$ depends on how we take the three limits of interest, large angular momentum $l\to\infty$, stretched horizon $K r_+ \to \infty$, and near-extremal $M\to Q$.

In Section \ref{sec:largeLdyn}, we take the large angular momentum limit first. We find modes in the scalar sector that grow exponentially with rate proportional to $l^{1/3}$. The exception is when the boundary sits at the photon sphere, where there are no instabilities that depend on angular momentum (Appendix \ref{app:umbilicbc}). If we further take the stretched horizon limit, this growth is suppressed, while in the near-extremal limit it is not, unless we additionally take $KQ\rightarrow\infty$, instead of the more common $KQ\rightarrow 1$ limit.

In Section~\ref{section5:nonextremalRindler}, we take the stretched-horizon limit first and recover the Rindler spectrum of soft, fluid and quasinormal-like modes~\cite{Anninos:2025zgr}. The Maxwell field adds a gapless charge diffusion mode in the scalar sector and generically gives two quasinormal-like towers of modes. In this Rindler limit, there are no growing modes with angular momentum dependence.

In Section \ref{sec:lindynextbhs}, we take the extremal limit first. After taking the limit, we still find the large angular momentum modes of Section \ref{sec:largeLdyn}, meaning that these two limits commute.
The vector sector is stable and growing modes only appear in the scalar sector. In each sector, there is also a qualitatively new mode that appears in this limit, which is purely imaginary and linear in $l$ in the large-$l$ limit.

Finally, in Section \ref{section6:nearextremallimit}, we describe a near-extremal limit that interpolates between the stretched horizon and the extremal limit as a parameter $\varrho$ goes from zero ($KQ\rightarrow \infty$) to infinity ($KQ\rightarrow 1^+$). In each limit, we reproduce analytically the results of Sections \ref{section5:nonextremalRindler} and \ref{sec:lindynextbhs} respectively. For fixed $l$ (and azimuthal number $m$), we get $2l+1$ vector modes and $2l+5$ scalar modes, that we can follow numerically as they interpolate between the two analytic limits by varying $\varrho$ (see Figure \ref{fig:merge}). One interesting feature is the mixing of modes as we interpolate from one limit to the other. For instance, the growing soft mode and the gapless charge diffusion mode collapse into each other and merge into the pair of growing modes we found in the extremal limit.

We end with some remarks about umbilic surfaces in the RN background and the dynamics of inner patches. The already mentioned Appendix \ref{app:umbilicbc} deals with linearized dynamics around the umbilic surface that is the photon sphere, while the other appendices from \ref{app:LYdynamics} to \ref{app:detailsnearextremal}  provide additional technical calculations.

\section{General framework} 
\label{sec:gravdynamics}

We consider Einstein--Maxwell theory in
$(d+1)$ spacetime dimensions. For spacetimes $\mathcal M$ with a timelike boundary $\Gamma$, the Lorentzian action is 
\begin{equation}
    I=\frac{1}{16\pi G_N}\int_{\mathcal M}d^{d+1}x\,
      \sqrt{-\det g_{\mu\nu}}\,R
    +\frac{1}{8\pi G_Nd}\int_\Gamma d^dx\,
      \sqrt{-\det g_{mn}}\,K +I_{\mathrm{mat}} .
    \label{eq:IEMaction}
\end{equation}
Here $g_{mn}$ is the induced metric on $\Gamma$ and $K=g^{mn}K_{mn}$ is
the trace of the extrinsic curvature
$K_{mn}=\tfrac12\mathcal L_n g_{mn}$, with $n^\mu$ the outward-pointing
spacelike unit normal. The boundary term is $1/d$ times the
Gibbons--Hawking--York term and gives a variational principle in which the
conformal class of $g_{mn}$ and the trace $K$ are fixed,
\begin{align}
    \text{Conformal boundary conditions:}\hspace{0.3cm}\{ [g_{mn}|_{\Gamma}]_{\text{conf}},K|_{\Gamma}\}\;=\;\text{fixed}\;.
\end{align}
It is therefore
convenient to write the induced metric as
\begin{equation}
    ds^2\big|_\Gamma=g_{mn}\,dx^m dx^n
    =e^{2\boldsymbol{\omega}(x^m)}[g]_{mn}\,dx^m dx^n ,
    \label{eq:bdrymet}
\end{equation}
where $[g]_{mn}$ is a representative of the fixed conformal class  and
$\boldsymbol{\omega}$ is the dynamical Weyl factor.

For the matter sector we take Maxwell theory,
\begin{equation}
    I_{\mathrm{mat}}
    ={}-\frac{1}{64\pi G_N\mu_0}
         \int_{\mathcal M}d^{d+1}x\,\sqrt{-\det g_{\mu\nu}}\,
         \mathcal F_{\mu\nu}\mathcal F^{\mu\nu}
       +\frac{\varepsilon}{16\pi G_N\mu_0}
         \int_\Gamma d^dx\,\sqrt{-\det g_{mn}}\,
         n_\mu\mathcal F^{\mu m}a_m \,.
    \label{eq:bdryactIA}
\end{equation}
Here $\mathcal F_{\mu\nu}=\partial_\mu A_\nu-\partial_\nu A_\mu$ and
$a_m=A_m|_\Gamma$ is the pullback of the gauge field $A_\mu$ to $\Gamma$. The boundary conditions for the Maxwell field can be chosen independently of the boundary conditions for the metric. For Dirichlet boundary conditions, $\varepsilon=0$ and $a_m$ is fixed.
For Neumann boundary conditions, $\varepsilon=1$ and the boundary term
implements the Legendre transform that fixes the electric flux density
$\sqrt{-\det g_{mn}}\,n_\mu\mathcal F^{\mu m}$
\cite{Hawking:1995ap}. Note that the Maxwell action is Weyl invariant
when $d=3$.

For either choice of Maxwell boundary conditions, the bulk equations of
motion are
\begin{eqnarray}
    R_{\mu\nu} -\frac{1}{2} g_{\mu\nu} R & = & \frac{1}{2\mu_0}
      \left(\mathcal F_{\mu\alpha}\mathcal F_\nu{}^\alpha
      -\frac14\,g_{\mu\nu}\mathcal F_{\alpha\beta}\mathcal F^{\alpha\beta}
      \right) , \label{eq:Einmaxgraveom1} \\
    \nabla_\mu\mathcal F^{\mu\nu} & = & 0 \,.
    \label{eq:Einmaxgraveom}
\end{eqnarray}

At fixed $K$ (and $\varepsilon=0$), the on-shell variation of the action
with respect to the conformal representative and the boundary gauge
field takes the form
\begin{equation}
    \delta I
    =\int_\Gamma d^dx\,\sqrt{-\det[g]}\,
      \left(\frac12 T^{mn}\delta[g]_{mn}+[j]^m\delta a_m\right) .
    \label{eq:EMosvariation}
\end{equation}
The metric variation defines the conformal Brown--York stress tensor
\cite{An:2021fcq,Odak:2021axr},
\begin{equation}
    T_{mn}
    =-\frac{e^{(d-2)\boldsymbol{\omega}}}{8\pi G_N}
      \left(K_{mn}-\frac{K}{d}\,g_{mn}\right) ,
    \label{eq:conftmngen}
\end{equation}
which is traceless with respect to $[g]_{mn}$. The gauge field variation defines
the boundary current
\begin{equation}
    [j]^m=-\frac{e^{d\boldsymbol{\omega}}}{16\pi G_N\mu_0}\,
           n_\mu\mathcal F^{\mu m}\big|_\Gamma .
    \label{eq:EMboundarycurrent}
\end{equation}
We lower boundary indices with the conformal representative $[g]_{mn}$,
so that $[j]_m \equiv [g]_{mn}[j]^n$. Under a change of representative
$[g]_{mn} \to e^{2\boldsymbol{\sigma}}[g]_{mn}$ at fixed induced metric
$g_{mn}=e^{2\boldsymbol{\omega}}[g]_{mn}$, the Weyl factor shifts as
$\boldsymbol{\omega}\to\boldsymbol{\omega}-\boldsymbol{\sigma}$.
Then, 
$[j]_m\to e^{(2-d)\boldsymbol{\sigma}}[j]_m$, so the current with lower index has weight $(2-d)$ under changes of the conformal representative. This is the same weight as for $T_{mn}$.

It is convenient to introduce the boundary field strength as the pullback of $\mathcal F$ to $\Gamma$,
$
    [f]_{mn}=\mathcal F_{mn}\big|_\Gamma
            =\partial_m a_n-\partial_n a_m .
$   
We can now project the field equations onto the timelike boundary. The momentum constraint is
\begin{equation}
    \mathcal D^m T_{mn}
    =-\frac{d-1}{8\pi G_Nd}\,e^{d\boldsymbol{\omega}}\mathcal D_n K
      +[f]_{nm}[j]^m \,,
    \label{eq:momconstEM}
\end{equation}
where $\mathcal D_m$ and $R^{(\Gamma)}$ are the covariant derivative and Ricci
scalar of $[g]_{mn}$.
In pure gravity, the stress tensor is conserved for constant $K$.
In Einstein--Maxwell theory its divergence is the Lorentz force density
exerted by the boundary field strength on the current.
The normal projection of the Maxwell equation gives current conservation,
\begin{equation}
    \mathcal D_m[j]^m=0 .
    \label{eq:EMcurrentconservation}
\end{equation}
The tangential projection governs the normal evolution of the electric
flux. 
Finally, the normal--normal projection of Einstein equation gives the
Hamiltonian constraint,
\begin{equation}
    \begin{aligned}
    &\mathcal D^m\mathcal D_m\boldsymbol{\omega}
      +\frac{d-2}{2}\mathcal D_m\boldsymbol{\omega}\,
                     \mathcal D^m\boldsymbol{\omega}
      -\frac{R^{(\Gamma)}}{2(d-1)}
      +\frac{e^{2\boldsymbol{\omega}}}{2d}K^2
       -\frac{(8\pi G_N)^2}{2(d-1)}e^{-2(d-1)\boldsymbol{\omega}}
       T_{mn}T^{mn}\\
    &\quad =
      \frac{(8\pi G_N)^2\mu_0}{d-1}\,
      e^{-2(d-2)\boldsymbol{\omega}}[j]_m[j]^m
      -\frac{e^{-2\boldsymbol{\omega}}}{8\mu_0(d-1)}[f]_{mn}[f]^{mn} .
    \end{aligned}
    \label{eq:consteqnpuregravmainMW}
\end{equation}
Derivations of these formulas can be found in Appendix~\ref{app:LYdynamics}. In the remainder of this paper we specialize to $d=3$ and set $\mu_{0}=(16\pi G_{N})^{-1}$.

\subsection{Background solution}
\label{section21}

In this work, we will consider linearized perturbations around the Reissner-Nordstr{\" o}m (RN)  black hole background with metric
\beq d\bar{s}^{2}=\bar{g}_{\mu\nu}dx^{\mu}dx^{\nu}=-f(r)dt^{2}+f^{-1}(r)dr^{2}+r^{2}d\Omega_{2}^{2}\;,\quad d\Omega_{2}^{2}=d\theta^{2}+\sin^{2}(\theta)d\varphi^{2}\;,\label{eq:genbackgrnd}\eeq
for $t\in\mathbb{R}$, $\theta\in(0,\pi)$, and $\varphi\in(0,2\pi)$. We denote background quantities using barred notation, e.g., background metric $\bar{g}_{\mu\nu}$. Here the blackening factor is
\beq f(r)=1-\frac{2M}{r}+\frac{Q^{2}}{r^{2}}\;,\label{eq:RNblackfac}\eeq
for electric charge parameter $Q^{2}\equiv 4\pi G_{N}q^{2}$, and mass parameter $M=G_{N}m$, where $q$ and $m$ respectively denote the Komar electric charge and mass. We assume $M\geq Q$, which is the condition for the existence of a horizon.  
The blackening factor (\ref{eq:RNblackfac}) has two positive roots $r_{-}$ and $r_{+}$, denoting the inner and outer black hole horizon 
\beq r_{\pm}=M\pm\sqrt{M^{2}-Q^{2}}\;,\label{eq:horrad}\eeq
where $r_{-}\leq r_{+}$. In the limit $M=Q$, the inner and outer black hole horizons coincide, $r_{+}=r_{-}=Q$, % r_{\text{ext}}$
and the black hole is said to be extremal.

The Reissner-Nordstr{\" o}m black hole is a solution to the Einstein-Maxwell equations \eqref{eq:Einmaxgraveom1}-\eqref{eq:Einmaxgraveom}, supported by vector potential 1-form 
\beq \bar{A}=\bar{A}_{t}dt\;,\quad  \bar{A}_{t}=\frac{q}{r_+}\bigg(1-\frac{r_+}{r}\bigg)\;,\eeq
with field strength $d\bar{A}=\bar{\mathcal{F}}=\frac{1}{2}\bar{\mathcal{F}}_{\mu\nu}dx^{\mu}\wedge dx^{\nu}=\frac{q}{r^{2}}dr\wedge dt$. 

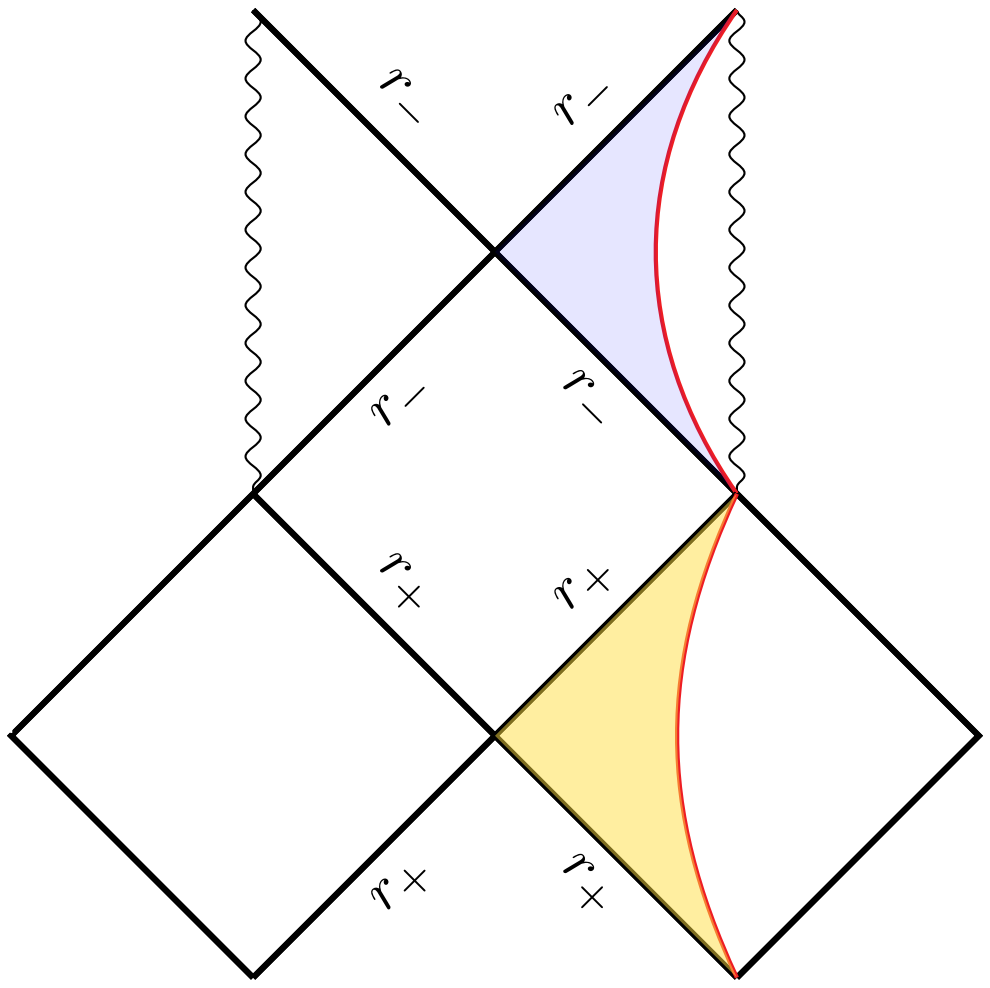
\begin{figure}[t!]
\centering
\begin{tikzpicture}[scale=0.8]
	\pgfmathsetmacro\myunit{4} 
           \draw [dashed, white]	(0,0)			coordinate (a)
		--++(90:\myunit)	coordinate (b);
	\draw [dashed, white] (b) --++(0:\myunit)		coordinate (c);
							
	\draw[dashed, white] (c) --++(-90:\myunit)	coordinate (d);
         % \draw [line width = .4mm] (b)  --  node[pos=.5, above, sloped] {${\color{black} r=r_{-}}$} (-2,2) -- (a);
           %\draw [line width = .4mm] (a)  --  node[pos=.5, below, sloped] {${\color{black} r=r_{-}}$} (-2,2) -- (b);
            \draw [line width = .4mm] (a)  --  node[pos=.5, above, sloped] {} (-2,-2) -- (0,-4) coordinate (n3);
             \draw [line width = .4mm] (n3)  --  node[pos=.5, below, sloped] {} (-2,-2) -- (a);
	\draw [line width = .4mm] (b)  --  node[pos=.5, above, sloped] {${\color{black} r_{-}}$} (2,2) -- (d);
 \draw [line width = .4mm] (d)  --  node[pos=.5, below, sloped] {${\color{black} r_{-}}$} (2,2) -- (b);
           \draw [line width = .4mm] (c) --  node[pos=.5, above, sloped] {${\color{black} r_{-}}$} (2,2) -- (a);
            \draw [line width = .4mm] (a) --  node[pos=.5, below, sloped] {${\color{black} r_{-}}$} (2,2) -- (c);
            %\draw [line width = .4mm] (c) -- node[pos=.5, above, sloped] {${\color{black} r=r_{-}}$} (6,2) -- (d);
             % \draw [line width = .4mm] (d) -- node[pos=.5, below, sloped] {${\color{black} r=r_{-}}$} (6,2) -- (c);
    \draw[dashed,white] (-2,0) coordinate (e) -- (-2,-4) coordinate (n1);
   % \draw [line width = .4mm] (a) to [out=15, in=165] node[pos=.5, above] {$r=-\infty$} (d);
    %\draw [line width = .4mm] (a) to [out=-15, in=-165] node[pos=.5, below] {$r=\infty$} (d);
    \draw [dashed,white]  (e) -- (-2,4) coordinate (f);
    \draw [white] (f) -- (b);   %node[pos=.5, above] {$r=4\infty$}; 
    %\draw [line width = .4mm]  (b) to [out=-15, in=-165] node[pos=.5, below] {$r=-\infty$} (c);
    \draw [white] (c) -- (6,4) coordinate (g);   %node[pos=.5, above] {$r=3\infty$}; 
    \draw [dashed,white] (g) -- (6,0) coordinate (h);
     \draw[dashed,white] (h) -- (6,-4) coordinate (n2);
    %\draw (h) -- (d)  node[pos=.5, below] {$r=2\infty$}; 
    \draw [decorate, decoration={snake, amplitude=0.5mm, segment length=2.5mm}] (c) -- (d)   node[pos=.5, above, sloped] {}; %rightsingularity
    \draw[thick, Red, name path=rB] (c) to[bend right=35] (d);
 \fill[fill=blue, fill opacity=0.1] (c) to[bend right=35] (d)  -- (2,2) -- (c);
     \draw [decorate, decoration={snake, amplitude=0.5mm, segment length=2.5mm}] (b) -- (a)   node[pos=.5, above, sloped] {}; %leftsingularity
     %\draw (n1) -- (n3);
     \draw [white] (n2) -- (4,-4) coordinate (n4);
      \draw [line width = .4mm] (n4)  --  node[pos=.5, below, sloped] {} (6,-2) -- (d);
             \draw [line width = .4mm] (d)  --  node[pos=.5, above, sloped] {} (6,-2) -- (n4);
              \draw [line width = .4mm] (a) --  node[pos=.5, above, sloped] {${\color{black} r_{+}}$} (2,-2) -- (n4);
              \draw [line width = .4mm] (n4) --  node[pos=.5, below, sloped] {${\color{black} r_{+}}$} (2,-2) -- (a);
               \draw [line width = .4mm] (n3)  --  node[pos=.5, below, sloped] {${\color{black} r_{+}}$} (2,-2) -- (d);
                \draw [line width = .4mm] (d)  --  node[pos=.5, above, sloped] {${\color{black} r_{+}}$} (2,-2) -- (n3);
                 \draw[thick, Red, name path=rB] (d) to[bend right=25] (n4);
\fill[fill=Goldenrod, fill opacity=0.5] (d) to[bend right=25] (n4)  -- (2,-2) -- (d);
               % \draw [line width = .4mm] (n3) to [out=15, in=165] node[pos=.5, above] {$r=\infty$} (n4);
\end{tikzpicture}
\caption{\small Penrose diagram of non-extremal Reissner-Nordstr{\"o}m black hole with finite boundaries. An inner patch (upper shaded blue region) lies between the boundary (thick red arc) and inner horizon $r_{-}$; an outer patch (bottom gold shaded region) is between the boundary and outer horizon $r_{+}$.}
\label{fig:penRN}
\end{figure}

We place a finite boundary $\Gamma$ at $r=\mathfrak{r}$, where the induced metric has the form
\beq ds^{2}|_{\Gamma}=\bar{g}_{mn}dx^{m}dx^{n}=-f(\mathfrak{r})dt^{2}+\mathfrak{r}^{2}d\Omega_{2}^{2}\;.\label{eq:indmetgen}\eeq
Here the indices $m,n$ range over coordinates $(t,\theta,\varphi)$. We select \eqref{eq:indmetgen} as our conformal representative such that for this choice the background Weyl factor vanishes $\bar\bomega=0$. The finite boundary delimits the spacetime into two regions of interest (see Figure \ref{fig:penRN}). In this work we focus on the outer horizon patch, $r\in(r_{+},\mathfrak{r})$.

The trace of the extrinsic curvature at the boundary is given by 
\beq
\begin{split} 
K|_{\Gamma}&=\left(\frac{\partial_{r}f(\mathfrak{r})}{2\sqrt{f(\mathfrak{r})}}+\frac{2\sqrt{f(\mathfrak{r})}}{\mathfrak{r}}\right)=\frac{Q^{2}-3M\mathfrak{r}+2\mathfrak{r}^{2}}{\mathfrak{r}^{2}\sqrt{Q^{2}-2M\mathfrak{r}+\mathfrak{r}^{2}}}
\end{split}
\;.\label{eq:KRNnonext}\eeq
We also introduce the gauge invariant quantity
\begin{align}\label{definitionPhi}
    \Phi&\equiv \frac{Q}{r_+}\bigg(1-\frac{r_+}{\mathfrak{r}}\bigg)\frac{\mathfrak{r}}{\sqrt{f(\mathfrak{r})}},
\end{align}
which has units of length, and has the interpretation of the electrostatic potential conjugate to $Q$ (see Appendix \ref{app:eucactenergy} for details). Fixing $\Phi$ is equivalent to fixing the gauge field at the boundary.
%which we will do so shortly.

\subsubsection*{Conformal energy and charge of the background}

For the Reissner-Nordstr{\" o}m  black hole, the right-hand side in the momentum constraint (\ref{eq:momconstEM}) identically vanishes since $K$ is constant and $[f]_{mn}$ is identically zero. Thus, the  conformal stress-tensor density is covariantly conserved with respect to the conformal metric, $\mathcal{D}^{m}T_{mn}=0$.

The conformal stress-tensor (\ref{eq:conftmngen}) for the background (\ref{eq:genbackgrnd}) has components 
\beq \bar{T}_{tt}=\frac{1}{24\pi G_{N}}\frac{\sqrt{f}}{r}\left(r\partial_{r}f-2f\right)\biggr|_{r=\mathfrak{r}}\;,\quad \bar{T}_{\theta\theta}=\frac{1}{\sin^{2}(\theta)}\bar{T}_{\varphi\varphi}=\frac{1}{48\pi G_{N}}\frac{r}{\sqrt{f}}(r\partial_{r}f-2f)\biggr|_{r=\mathfrak{r}}\;,\label{eq:Tmncompsgen}\eeq
such that
\begin{equation}
  (8\pi G_N)^2 \bar T_{mn}\bar T^{mn} = \left.\frac{(rf'(r)-2f(r))^2}{6r^2f(r)}\right|_{r=\mathfrak r} = \frac{2(\mathfrak r^2-3M\mathfrak r+2Q^2)^2}{3\mathfrak r^4(\mathfrak r^2-2M\mathfrak r+Q^2)} .
\end{equation}
The background conformal energy is \cite{Anninos:2024xhc} 
\beq E_{\text{conf}}\equiv \frac{\mathfrak{r}^{2}}{\sqrt{f(\mathfrak{r})}}\int d\Omega_{2}T_{tt}\quad \Longrightarrow \quad \bar{E}_{\text{conf}}=-\frac{(2Q^{2}-3M\mathfrak{r}+\mathfrak{r}^{2})}{3G_{N}\mathfrak{r}}\;.\label{eqconformalenergy}\eeq
This conformal energy coincides with the energy computed via the Euclidean path integral, after a rescaling that makes the time coordinate dimensionless, $u=\tfrac{\sqrt{f(\mathfrak{r})}}{\mathfrak{r}}t$ (see Appendix \ref{app:eucactenergy}). The corresponding energy becomes simply,
\begin{align}
    E&\equiv \frac{\mathfrak{r}}{\sqrt{f(\mathfrak{r})}} E_{\text{conf}} \,.
\label{eq:energyv2}\end{align}
Note that both energies  vanish when the boundary sits at 
\begin{align}\label{specialumbilicalposition}
\mathfrak r_\pm=\frac12\left(3M\pm\sqrt{9M^2-8Q^2}\right).
\end{align}
We note that $\mathfrak{r}_{+}$ is the familiar radius of the photon sphere for the RN black hole. Further, it is easy to verify the background conformal stress-tensor (\ref{eq:Tmncompsgen}) also vanishes at $\mathfrak{r}=\mathfrak{r}_{\pm}$, and hence these surfaces are umbilic, $K_{mn}=\frac{K}{3}g_{mn}$.

Since $\mathfrak r_-\leq r_+<\mathfrak r_+$, with the lower bound saturated at extremality, the energy is positive between the outer horizon and $\mathfrak r_+$, and negative beyond it. For extremal RN, the energy vanishes at 
$\mathfrak r_-=Q$ and $\mathfrak r_+=2Q$.

Finally, a second conserved boundary quantity can be obtained from the covariantly conserved current. For the Reissner–Nordstr{\"o}m black hole,
\begin{align}
   \mathcal{Q} \equiv \mathfrak{r}^2 \sqrt{f(\mathfrak{r})}\int d\Omega_2 [j]^t = 4\pi q\;.
\label{eq:chargecv}\end{align}
We can also define a dimenionless version of the electrostatic potential \eqref{definitionPhi}, by replacing $Q$ by $\mathcal{Q}$. We will denote it by $\Phi_{\mathcal{Q}}$. 
The boundary parameters $\{KQ,E,\mathcal Q\}$ or
$\{K\Phi,E,\Phi_{\mathcal Q}\}$ can in principle be used to determine
the bulk parameters $\{\mathfrak r,M,Q\}$, or equivalently
$\{\mathfrak r,r_+,Q\}$.

In the
Lorentzian mode calculations that follow we retain $Q$ as a convenient parameter of the background and impose Dirichlet boundary conditions on the Maxwell field. We also give
the corresponding Neumann conditions. Appendix~\ref{app:eucactenergy} treats the Euclidean
thermodynamics in both the fixed-charge and fixed-potential ensembles
and compares our near-extremal limits with the fixed-charge Euclidean
analysis of \cite{Galante:2025tnt}.

\subsection{Stretched horizon and near-extremal limits} \label{sec: three limits}

Throughout this paper we will be interested in two geometric regimes: the \emph{stretched horizon limit}, where the finite boundary approaches the (outer) horizon, $\mathfrak r\to r_+$, and the \emph{near-extremal limit}, where $M\rightarrow Q$, or equivalently $r_+\rightarrow Q$. For this, it will be convenient to introduce small dimensionful parameters $\epsilon$ and $\eta$ such that,
\begin{equation}
    \r = r_+ + \epsilon \,, \qquad r_+ = Q + \eta \,,
\end{equation}
where by small we mean $\epsilon \ll r_+$ and $\eta\ll Q$. Both the background and the perturbations depend on the order in which we take these limits, so we introduce the dimensionless $\varrho \equiv \epsilon/\eta$, that will further allow us to consistently take the double-scaled, stretched, near-horizon limit.

\textbf{Rindler limit.} We start by taking the $\varrho \to 0$. If we first take the stretched horizon limit, $\epsilon \ll \r_+$, independently of $\eta$, the extrinsic curvature diverges as
\beq K r_+|_{\Gamma}=\sqrt{\frac{r_+^2-Q^2}{4r_+}}\frac{1}{\sqrt{\epsilon}}+\mathcal{O}(\sqrt{\epsilon})\;.\label{eq:stretchhorKRN}\eeq
Since explicitly expressing $r_+$ in terms of boundary quantities is generally cumbersome, we retain $Kr_+$ as a dimensionless parameter.
If we further take the near-extremal limit, we obtain
\begin{equation}\label{largeKext}
KQ|_{\Gamma}\approx\sqrt{\frac{\eta}{2\epsilon}} \,, \quad \Phi\approx Q\sqrt{\frac{\epsilon}{2\eta}} \quad \longrightarrow \quad K\Phi|_{\Gamma}\to1/2 \,.
\end{equation}
We call this the Rindler limit, because after a re-writing of the radial coordinate as $r=r_{+}+\tfrac{z^{2}}{4(Kr_{+})^{2}}\partial_{r}f|_{r=r_{+}}$, the metric in this limit becomes planar Rinder,
\beq \label{Rindlermetric}
ds^{2}=\frac{1}{(Kr_{+})^{2}}\left(-\frac{z^{2}}{z_{0}^{2}}dt^{2}+dz^{2}+r_{+}^{2}(Kr_{+})^{2}d\Omega_{2}^{2}\right)\;,\eeq
for $z_{0}\equiv \frac{2}{\partial_{r}f(r_{+})}$. 
Note the background Maxwell field remains nontrivial at leading order and cannot be neglected. In the Rindler limit, the conformal energy \eqref{eqconformalenergy} is positive,
\beq
E_{\text{conf}}=\frac{r_+^2-Q^2}{6r_+G_N}+\mathcal{O}(\epsilon)\;.
\eeq

\textbf{Extremal limit.} In the opposite order ($\varrho \to \infty$), taking the near-extremal limit first gives
\beq K Q|_{\Gamma}=\frac{Q}{\mathfrak{r}^{2}}(2\mathfrak{r}-Q)+\mathcal{O}(\eta)\;,\label{eq:Kextremal}\eeq
Subsequently bringing the boundary to the horizon, $\mathfrak r=Q+\epsilon$, with $\eta\ll\epsilon$, yields $KQ|_{\Gamma}\approx1$ and $\Phi\approx Q$, or equivalently $K\Phi|_{\Gamma}\to1$. The two limits therefore do not commute.

Setting $M=Q$ and introducing the near-horizon coordinates
$r=Q+\epsilon R$ and $t=\frac{Q^{2}}{\epsilon}\tau$,  the limit $\epsilon\to0$ yields the Bertotti-Robinson
solution \cite{Bertotti:1959pf,Robinson:1959ev},
\beq
ds^{2}=Q^{2}\left(-R^{2}d\tau^{2}
+R^{-2}dR^{2}\right)+Q^{2}d\Omega_{2}^{2}\;,
\label{eq:extRNmet}
\eeq
with gauge potential $A_{\tau}=qR$. The geometry is AdS$_2\times S^2$, with every constant constant-$R$ hypersurface having $KQ=1$. This is unlike in
global AdS$_2$, where $KQ\to1$ only at the asymptotic
boundary \cite{Galante:2025tnt}.
Note that the conformal energy \eqref{eqconformalenergy} of the extremal black hole vanishes in the $\epsilon \to 0$ limit, while the dimensionless energy remains finite and given by $E\approx\frac{KQ^3}{3G_N}\approx\frac{K\Phi^3}{3G_N}$, in agreement with \cite{Galante:2025tnt}.

\textbf{Near-extremal limit.} In between, for finite $\varrho$, it is convenient to write
\begin{align}\label{doublescalingdef}
r_+=Q+\frac{\epsilon}{\varrho},\hspace{1cm}
\mathfrak r=r_++\epsilon=Q+\frac{\varrho+1}{\varrho}\epsilon,
\end{align}
such that, to leading order,
\beq KQ|_{\Gamma}=\frac{\varrho+1}{\sqrt{\varrho(\varrho+2)}}+\mathcal O\left(\frac{\epsilon}{Q\varrho}\right) \,, \quad \Phi=\frac{\varrho Q}{\sqrt{\varrho(\varrho+2)}}+\mathcal O\left(\frac{\epsilon}{\varrho}\right) \quad \longrightarrow \quad K\Phi|_{\Gamma}\approx\frac{\varrho+1}{\varrho+2} \,.
\label{eq:Knearnear}
\eeq
Thus, $\varrho\to0$ and $\varrho\to\infty$ reproduce $K\Phi|_{\Gamma}\to1/2$ and $K\Phi|_{\Gamma}\to1$, respectively, corresponding to the two ordered limits above. The latter limit is understood with $\epsilon/Q\ll 1$, so that the boundary remains in
the near-horizon region.

The background metric also interpolates between the two regimes. In particular, introducing the radial coordinate $\rho$ via $r=r_++\frac{\epsilon}{\varrho}\rho
=Q+\frac{\epsilon}{\varrho}(\rho+1)$, the horizon is at $\rho=0$ while the boundary sits at $\rho = \varrho$. After rescaling the time coordinate as
$t=Q^2\varrho\tilde{\tau}/\epsilon$, the near-horizon
metric becomes
\begin{align}\label{rindlerads2}
    ds^2=Q^2\left(
    -\rho(\rho+2)d\tilde{\tau}^2
    +\frac{d\rho^2}{\rho(\rho+2)}
    +d\Omega_2^2
    \right).
\end{align}
This is AdS$_2\times S^2$ in Rindler-AdS$_2$ coordinates, with the horizon at $\rho=0$ and the asymptotic AdS$_2$ boundary at $\rho\to\infty$.
For $\rho\ll1$, the $\varrho\to0$ limit recovers the same leading local Rindler geometry as \eqref{Rindlermetric}. 
Conversely, for $\rho\gg1$, the geometry approaches Poincar\'e AdS$_2\times S^2$, provided $\epsilon\rho/(Q\varrho)\to0$. The limits $\varrho\to0$ and $\varrho\to\infty$ therefore probe distinct regions of the AdS$_2$ throat.

Finally, the conformal energy \eqref{eqconformalenergy} is positive in this regimes and becomes
\beq
E_{\rm conf}
=\frac{KQ}{\sqrt{K^2Q^2-1}}
\frac{\epsilon}{3G_N\varrho}
+\mathcal O\left(\frac{\epsilon^2}
{G_N Q\varrho^2}\right)
=\frac{\epsilon(\varrho+1)}{3G_N\varrho}
+\mathcal O\left(\frac{\epsilon^2}
{G_N Q\varrho^2}\right)\;.
\eeq

\section{Linearized dynamics}
\label{section3:lindynamicsKI}

We consider linearized perturbations of the RN solution that satisfy the
boundary conditions at $\Gamma$ and are purely ingoing at the outer
horizon. We expand the metric and Maxwell potential as
\begin{equation}
    g_{\mu\nu}=\bar g_{\mu\nu}+\varepsilon h_{\mu\nu},\qquad
    A_\mu=\bar A_\mu+\varepsilon\,\delta A_\mu,\qquad
    |\varepsilon|\ll1.
\end{equation}
The field strength then takes the form
\begin{equation}
    \mathcal F_{\mu\nu}
        =\bar{\mathcal F}_{\mu\nu}+\varepsilon\,\delta\mathcal F_{\mu\nu},
    \qquad
    \delta\mathcal F_{\mu\nu}
        =\partial_\mu\delta A_\nu-\partial_\nu\delta A_\mu.
\end{equation}
The linearized conformal boundary conditions are
\begin{equation}
    \left.h_{mn}\right|_\Gamma
        =2\delta\bomega (x^m)\,\left.\bar g_{mn}\right|_\Gamma,
    \qquad
    \left.\delta K\right|_\Gamma\equiv K (g_{mn}+\varepsilon h_{mn}) - K (g_{mn})|_\Gamma=0,
    \label{eq:linCBCs}
\end{equation}
where the linearized Weyl factor $\delta\bomega(x^m)$ is free to fluctuate. For the Maxwell field, we focus on Dirichlet data, which fix the pullback
of the potential to $\Gamma$,
\begin{align}
    \delta A_{m}|_{\Gamma}=0.
\end{align}
A Maxwell gauge transformation
$\delta A_\mu\mapsto\delta A_\mu+\partial_\mu\lambda$ leaves
$\delta\mathcal F_{\mu\nu}$ invariant, and preserves the Dirichlet
data if $\partial_m\lambda|_\Gamma=0$; In particular, this is satisfied for a radial parameter
$\lambda(r)$ and only shifts $\delta A_r$.

An infinitesimal diffeomorphism generated by $\xi^\mu$ acts on the
linearized fields as
\begin{equation}
    h_{\mu\nu}\mapsto h_{\mu\nu}+ \bar{\nabla}_\mu\xi_\nu + \bar{\nabla}_\nu\xi_\mu,
    \qquad
    \delta A_\mu\mapsto\delta A_\mu+(\mathcal L_\xi\bar A)_\mu \,,
\end{equation}
shifting the field-strength perturbation by
$\mathcal L_\xi\bar{\mathcal F}$. 

The conditions on $\xi^\mu$ that preserve conformal
boundary conditions are given by Eqs.~(3.8) and (3.9) of
\cite{Anninos:2023epi}. Diffeomorphisms used as gauge transformations
do not move the boundary $\Gamma$, so their normal component
$\xi_\perp\equiv\bar n_\mu\xi^\mu$ vanishes on $\Gamma$. Locally
diffeomorphic perturbations with $\xi_\perp|_\Gamma\neq0$ describe
physical modes when they satisfy the full boundary conditions. Dirichlet boundary conditions for the gauge field require a compensating gauge parameter satisfying  $
    \left[(\mathcal L_\xi\bar A)_m+\partial_m\lambda\right]_\Gamma=0
$.

In four spacetime dimensions, both the linearized metric and gauge field have two bulk propagating degrees of freedom. The spherical symmetry of the background allows us to decompose them into a vector and a scalar sector. As discussed, the metric perturbation can also have contributions from locally diffeomorphic modes. In all, we have
\begin{equation}
    h_{\mu\nu}=h_{\mu\nu}^{(V)}+h_{\mu\nu}^{(S)} + \bar{\nabla}_\mu\xi_\nu + \bar{\nabla}_\nu\xi_\mu   \,, \qquad \delta\mathcal{F}_{\mu\nu}=\delta\mathcal{F}_{\mu\nu}^{(V)}
           + \delta\mathcal{F}_{\mu\nu}^{(S)}
           + (\mathcal{L}_\xi \bar{\mathcal{F}})_{\mu\nu} \,,
\end{equation} 
where $\xi_\perp|_\Gamma \neq0$. We expand the angular dependence of each sector in the corresponding spherical harmonics on $S^2$, labelled by the angular momentum $l\geq0$ and the azimuthal number $m=-l,\ldots,l$.
Spherical symmetry makes the linearized equations and boundary conditions independent of $m$ at fixed $l$, so we suppress the azimuthal label.

For $l\in\{0,1\}$, there are no gravitational vector and scalar modes. We discuss locally diffeomorphic perturbations
in these sectors in Section~\ref{locallydiffeomodes}. The $l=1$ sector also contains exceptional electromagnetic
perturbations~\cite{Kodama:2003kk}. As in \cite{Anninos:2023epi,Anninos:2024wpy,Anninos:2024xhc,Anninos:2025zgr}, for $l\geq2$, there are no physical diffeomorphisms for this background.  We therefore analyze the coupled gravitational
and electromagnetic bulk modes in Section~\ref{bulkmodesgeneralKI}
using the gauge-invariant Kodama--Ishibashi formalism
\cite{Kodama:2000fa,Kodama:2003kk,Kodama:2003jz,Ishibashi:2011ws}. The umbilic boundary at the outer photon sphere is an exceptional case, and is treated separately
in Appendix~\ref{app:umbilicbc}.

\subsection{Locally diffeomorphic modes}\label{locallydiffeomodes}

We consider the cases $l=0$ and $l=1$ separately.

\noindent\textbf{Locally diffeomorphic modes with $l=0$.} By the generalised Birkhoff theorem, any spherically symmetric
solution of the Einstein--Maxwell equations \eqref{eq:Einmaxgraveom1} is locally isometric to
a member of the RN family. Consequently, spherically symmetric
perturbations satisfying the linearized equations at fixed mass and
charge reduce to local diffeomorphisms.

The generator of the local diffeomorphism has the form
\begin{equation}
    \xi=\xi^r(t,r)\partial_r+\xi^t(t,r)\partial_t .
\end{equation}
Imposing the linearized boundary condition $\delta_\xi K|_\Gamma=0$ gives
\begin{equation}
    \left[
        \partial_t^2\xi^r
        -\left(\frac{M^2-Q^2}{r^4}+\frac{2f^2}{r^2}\right)\xi^r
    \right]_\Gamma=0 .
\label{eq:linbcl0}\end{equation}
Assuming $\xi^{r}(t,r)$ has time dependence $e^{-i\omega t}$ and $\xi^r|_\Gamma\neq0$, the
allowed frequencies are
\begin{equation}
    \omega_{\mathrm{diff}}
      =\pm\frac{i}{\mathfrak r^2}
        \sqrt{M^2-Q^2+2\mathfrak r^2 f(\mathfrak r)^2}.
    \label{eq:l0diff}
\end{equation}
Since $M\geq Q$ and $f(\mathfrak r)>0$, we find a single growing mode and
single decaying mode. At fixed non-extremality,  the stretched-horizon limit $\mathfrak r\to r_+$ yields
$\omega_{\mathrm{diff}}\to\pm i f'(r_+)/2$, in agreement with the
leading soft-mode frequencies found below.

Preserving the conformal class at the linearized level, meanwhile, relates the boundary values of the
time and radial components,
\begin{equation}
    \left.\xi^t\right|_\Gamma
      =\frac{1}{2i\omega_{\mathrm{diff}}}
        \left[\left(\frac{f'}{f}-\frac{2}{r}\right)\xi^r\right]_\Gamma .
\end{equation}
The angular metric variation gives
$\delta\boldsymbol{\omega}|_\Gamma=\xi^r|_\Gamma/\mathfrak r$.
The same frequency follows by linearising the boundary Hamiltonian
constraint~\eqref{eq:consteqnpuregravmainMW} in the spherically
symmetric sector. We study the non-linear completion of these modes in Section \ref{subsec:nonlinearL0}.

Imposing Dirichlet boundary conditions on the Maxwell field, the angular conditions hold automatically
and $\delta A_t|_\Gamma=0$ fixes the compensating gauge parameter,
\begin{equation}
    \left.\lambda\right|_\Gamma
      =\frac{1}{i\omega_{\mathrm{diff}}}
        \left[\xi^r\left(
          \partial_r\bar A_t
          -\frac{\bar A_t}{2}\left(\frac{f'}{f}-\frac{2}{r}\right)
        \right)\right]_\Gamma .
\end{equation}
Alternatively, to impose Neumann boundary conditions on the Maxwell field, we fix the normal electric flux density
$\sqrt{-\det g_{mn}}\,n_\alpha\mathcal F^{\alpha m}$.
For a spherically symmetric diffeomorphism of RN, the metric and
field-strength variations cancel in this combination. The Neumann
condition therefore admits the same frequencies~\eqref{eq:l0diff}.

\noindent\textbf{Locally diffeomorphic modes with $l=1$.}
Let $\hat\nabla_i$ be the covariant derivative compatible with the unit-sphere metric
$\sigma_{ij}$. For a scalar dipole $\mathbb S_1$ satisfying
$\hat\nabla^i\hat\nabla_i\mathbb S_1=-2\mathbb S_1$, we write
\begin{equation}
    \xi^r=e^{-i\omega t}\chi_r(r)\mathbb S_1,\qquad
    \xi^t=e^{-i\omega t}\chi_t(r)\mathbb S_1,\qquad
    \xi^i=e^{-i\omega t}\chi_{\Theta}(r)\hat\nabla^i\mathbb S_1 .
\end{equation}
Now impose the linearized conformal boundary conditions. The  condition $\delta K|_{\Gamma}=0$ yields
\begin{equation}
    \left[
        \chi_r(r)\left(
          \omega^2-\frac{2f(1-f)}{r^2}
          +\frac{M^2-Q^2}{r^4}
        \right)
    \right]_\Gamma=0 \;,
    \label{eq:l1diff-deltaK}
\end{equation}
whilst preserving the conformal class gives
\begin{equation}
    \left[f\chi_t+i\omega r^2\chi_{\Theta}\right]_\Gamma=0,\qquad
    \left[\frac{rf'-2f}{r}\chi_r+2(f-r^2\omega^2)\chi_{\Theta}\right]_\Gamma=0 .
    \label{eq:l1diff-conformal}
\end{equation}
For $\mathfrak r^2\omega^2\neq f(\mathfrak r)$, these two relations give
\begin{equation}
    \left.\chi_t\right|_\Gamma
       =-\left[\frac{ir\omega(rf'-2f)\chi_r}{2f(r^2\omega^2-f)}\right]_\Gamma,
    \qquad
    \left.\chi_{\Theta}\right|_\Gamma
       =\left[\frac{(rf'-2f)\chi_r}{2r(r^2\omega^2-f)}\right]_\Gamma .
\end{equation}
Consider next the linearized boundary conditions for Maxwell. Assuming Dirichlet boundary conditions, the pullback of the field-strength perturbation
must vanish. In particular,
\begin{equation}
    \left.\delta\mathcal F_{ti}\right|_\Gamma
      =-\left[\frac{q}{r^2}\partial_i\xi^r\right]_\Gamma .
\end{equation}
For nonzero charge this forces $\chi_r(\mathfrak r)=0$, eliminating the
boundary-displacing scalar dipoles. In the Schwarzschild limit the
Maxwell condition is automatic. The gravitational conditions then
admit scalar dipoles with
$\omega^2=M(4\mathfrak r-9M)/\mathfrak r^4$.

For Neumann boundary conditions, the temporal flux variation is proportional to
$q\hat\nabla_i\xi^i$. The divergence of the dipole generator is
$-2e^{-i\omega t}\chi_{\Theta}(r)\mathbb S_1$, so for nonzero charge the
condition sets $\chi_{\Theta}(\mathfrak r)=0$. The angular flux variation,
which is proportional to $\partial_t\xi^i$, then vanishes as well.
The conformal-class conditions~\eqref{eq:l1diff-conformal} give
$\chi_t(\mathfrak r)=0$ and $[(rf'-2f)\chi_r]_\Gamma=0$. Evidently then, a physical diffeomorphism with $l=1$ is
therefore only possible at the umbilic boundary, where $rf'-2f=0$.
Evaluating \eqref{eq:l1diff-deltaK} at the location of the umbilic boundary gives the following real pair of frequencies
\begin{equation}
    \omega_\pm^{(1)}
      =\pm\frac{\sqrt{f(\mathfrak r)}}{\mathfrak r}
            \sqrt{1+\frac{2Q^2}{\mathfrak r^2}} .
\end{equation}
The $l=1$ vector harmonics generate rotations of the two-sphere. The
conformal-class condition requires their boundary coefficients to be
time independent, so the surviving generators are bulk rotations up to
diffeomorphisms that vanish at $\Gamma$. Thus, the vector sector yields
no physical locally diffeomorphic perturbations. The $l=1$ sector also
contains exceptional electromagnetic modes~\cite{Kodama:2003kk}.

\subsection{Non-linear spherically symmetric mode}
\label{subsec:nonlinearL0}
Here we solve the $l=0$ dynamics exactly from the Weyl-factor equation \eqref{eq:consteqnpuregravmainMW}, obtaining the nonlinear completion of \eqref{eq:l0diff}. In the near-extremal limit, we further show that the same dynamics is captured by an effective action involving a pair of Schwarzian terms with opposite signs. 

\noindent\textbf{Weyl mode dynamics.} In this section it will be convenient to use the dimensionless time $u$, introduced in Section \ref{section21}. A spherically symmetric Weyl factor will be parameterised with the variable $R(u) \equiv \r e^{\bomega(u)}$, such that the induced metric at the boundary can be written as
\beq
ds^2|_{\Gamma}=R(u)^2\left(-du^2+d\Omega_2^2\right) \,.
\eeq
The Hamiltonian constraint \eqref{eq:consteqnpuregravmainMW} then gives the nonlinear equation
\beq
\partial_u^2 R(u) - \frac{(\partial_u R(u))^2}{2R(u)} + \frac{R(u)}{2}
= \frac{K^2 R(u)^3}{6} + \frac{Q^2}{2R(u)} - \frac{3G_N^2 E^2}{2R(u)^3}\,,
\label{eq:l0nonlinear}
\eeq
where $E$ is the conserved energy \eqref{eq:energyv2}. Multiplying \eqref{eq:l0nonlinear} by $2\partial_u R(u)/R(u)$ makes both sides total derivatives. Integrating gives
\begin{equation}
    (\partial_u R)^2+R^2V(R)=0,
    \qquad
    V(R)=f(R)-\left(\frac{KR}{3}-\frac{G_NE}{R^2}\right)^2,
    \qquad
    f(R)=1-\frac{2M}{R}+\frac{Q^2}{R^2}.
    \label{eq:l0firstintegral}
\end{equation}
Integrating again we obtain an equation for (monotonic) trajectories of the boundary,
\begin{equation}
    u-u_0=\pm\int_{R_0}^{R(u)}\frac{d\rho}{\rho \sqrt{-V(\rho)}}.
\end{equation}
Static boundaries sit at double zeros of $V$. Linearizing the second-order equation about these zeros recovers the growing and decaying modes \eqref{eq:l0diff}. 

\textbf{Asymptotic late-time behavior.} At the static values of $M$, $Q$ and $E$, the potential $V$ is strictly
negative outside the horizon except at the double zero of the static solution $R=\mathfrak r$. 
The two branches departing from $\mathfrak r$ therefore evolve
monotonically. The inward branch crosses the outer horizon in finite
proper time, while the outward branch expands to arbitrarily large $R$.

On the outward branch, \eqref{eq:l0firstintegral} for large $R$ becomes
$\partial_u R\sim KR^2/3$, so the radius diverges at a finite conformal
time $u_\ast$,
\beq
 R(u)\sim\frac{3}{K(u_\ast-u)}\,.
\eeq
In boundary proper time, $d\tau=R\,du$, the Weyl mode then grows linearly,
$\bomega(\tau)=K\tau/3+O(1)$ as $\tau\to\infty$. The boundary becomes
asymptotically umbilic and its induced geometry approaches
$\mathrm{dS}_3$ of radius $3/K$~\cite{Anninos:2026bmd}. For $E=0$ the
boundary is umbilic throughout the evolution, as in the
Schwarzschild--AdS$_4$ example in Appendix~B of \cite{Arias:2026csl}. We comment on these solution around \eqref{eq: umbilic discussion}.

\textbf{Near-extremal limit.} We now study the evolution of the non-linear spherically symmetric mode
in the near-extremal limit of Section~\ref{sec: three limits}.
Writing $r_+=Q+\eta$ and $\mathfrak r=r_++\epsilon$, we first take
\begin{equation}
    \frac{\eta}{Q}\to0,\qquad
    \frac{\epsilon}{Q}\to0,\qquad
    \varrho\equiv\frac{\epsilon}{\eta}\quad\text{fixed}.
\end{equation}
This gives the AdS$_2\times S^2$ throat. Within this throat, we then
move the boundary towards the AdS$_2$ boundary by taking
$\varrho\gg1$. By  
\eqref{eq:Knearnear}, this gives
\begin{equation}
    \varkappa\equiv KQ-1\simeq\frac{1}{2\varrho^2}\ll1.
\end{equation}
In this regime we write the time-dependent boundary radius as
$R(u)=Q+\phi(u)$. To have a smooth
solution, the first integral requires $E\to E_0=KQ^3/(3G_N)$.
We retain the leading energy shift by writing $G_N(E-E_0)=Q\delta$,
with $\delta=O(\eta\sqrt{\varkappa})$.
The spherical Hamiltonian constraint \eqref{eq:consteqnpuregravmainMW}
and its first integral \eqref{eq:l0firstintegral} then reduce to
\begin{equation}
    \partial_u^2\phi (u)=2\varkappa\,\phi (u)-\delta,
    \qquad
    (\partial_u\phi (u))^2=2\varkappa\,\phi^2(u)-2\delta\phi(u)+\eta^2.
    \label{eq:l0throat}
\end{equation}
The first equation is linear in $\phi$. Its solution is
\begin{equation}
    \phi(u)=\frac{\delta}{2\varkappa}+b\,e^{\sqrt{2\varkappa}\,u}+c\,e^{-\sqrt{2\varkappa}\,u},
    \qquad 16\varkappa^2bc=\delta^2-2\varkappa\,\eta^2.
    \label{eq:l0throatsol}
\end{equation}
The static solution has $b=c=0$ and $\delta=\eta\sqrt{2\varkappa}$. The two exponential behaviors reproduce the growing
and decaying $l=0$ modes we analysed earlier, but now in the near-extremal limit.

\textbf{The ``minus'' Schwarzian effective action.} Interestingly, these modes can be obtained from an effective action derived from the higher-dimensional Einstein–Maxwell action. We reduce on the two-sphere at fixed charge and expand to first order in \(\phi\). This gives Jackiw–Teitelboim gravity with a boundary term inherited from the four-dimensional conformal boundary conditions \cite{Banihashemi:2025qqi, Galante:2025tnt}. The proper-time element is \(d\tau=Q\,du\) at this order. As opposed to the standard Dirichlet problem in JT gravity \cite{Maldacena:2016upp}, here the CBCs allow the boundary dilaton \(\phi(u)\) to remain dynamical.

The bulk dilaton equation fixes the two-dimensional geometry locally to AdS\(_2\) of radius \(Q\). We parameterize the boundary curve by its Poincar\'e time $t(u)$.
Near the AdS$_2$ boundary, the expansion of the extrinsic curvature
gives a Schwarzian of $t(u)$ weighted by the dilaton. We absorb this
weight into a new clock, $du/d\hat u=Q\phi/G_N$. Up to the reference energy term, the Schwarzian chain rule gives
\begin{equation}
    I_{\text{Sch}}
    =-\int d\hat u\,
    \left[
        \operatorname{Sch}(t,\hat u)
        -\operatorname{Sch}\!\left(e^{\sqrt{2\varkappa}\,u},\hat u\right)
    \right]
    =-\int d\hat u\,
    \left[
        \operatorname{Sch}(t,\hat u)
        -\operatorname{Sch}(u,\hat u)
        +\varkappa(\partial_{\hat u}u)^2
    \right].
\label{eq:l0twoSch}
\end{equation}
The Weyl mode is encoded in $u(\hat u)$ and carries the opposite
Schwarzian sign to the Poincar\'e time. Even though in the action it seems like the two Schwarzians are decoupled, the boundary dilaton equation
requires the two Schwarzians to agree on shell. We give the derivation
in Appendix \ref{app: sch}. The minus Schwarzian action emerges as a consequence of coupling the Schwarzian mode $t(u)$ to a dynamical boundary \cite{Anninos:2018svg, Anninos:2021ydw}.

Note that the same relative sign appears in the circular reduction of AdS$_3$ with conformal boundary conditions, see (5.20) of \cite{Galante:2025tnt}. But this equivalence is only at leading order. Beyond the common Schwarzian limit, the quadratic dilaton potential
deforms the reduced AdS$_2$ geometry in the RN throat \cite{Galante:2025tnt}. Also, the
stress-squared source in the boundary Weyl equation carries a factor
$e^{-4\bomega}$ in RN and $e^{-2\bomega}$ in $d=2$.
The gradient term in \eqref{eq:consteqnpuregravmainMW} is proportional
to $d-2$. It vanishes for the $d=2$ boundary but will contribute
$\tfrac12(\partial_u\bomega)^2$ to the spherical
RN Weyl equation.

Finally, it is interesting to compare this Lorentzian dynamical problem with the Euclidean case. The usual Schwarzian fluctuations in the Euclidean thermal path integral
are off-shell. In this problem, the usual-sign Schwarzian
describes the embedding of the boundary in AdS$_2$ through its Poincar\'e
time $t(u)$, which is fixed on-shell up to an AdS$_2$ isometry.
The opposite-sign Schwarzian governs the physical boundary Weyl mode.
Its growing and decaying on-shell solutions \eqref{eq:l0throatsol}
change the size of the boundary while preserving its conformal class
and trace of extrinsic curvature, so they are physical perturbations.

\subsection{Bulk linearized modes} \label{bulkmodesgeneralKI}
Away from the photon sphere, the $l\geq2$ perturbations have no physical
diffeomorphism modes and are fully described by the gauge-invariant
Kodama--Ishibashi master fields $\Phi^{(S,V)}$ and $\mathcal A^{(S,V)}$.
We suppress their $(t,r)$ arguments and give the metric and Maxwell
components below. Details of the formalism and gauge choices are given in Appendix~\ref{app:KIformalism}.

\textbf{Linearized perturbations in the vector sector.} In the gauge $h_{ij}^{(V)}=0$, the
nonzero components of the vectorial perturbations are given by, 
\begin{equation}
\begin{cases}
    h_{ti}^{(V)}=-f\,\partial_r(r\Phi^{(V)})\,\mathbb V_i\,,\\
    h_{ri}^{(V)}=-\frac r f\,\partial_t\Phi^{(V)}\,\mathbb V_i\,,\\
    \delta A_i^{(V)}=\mathcal A^{(V)}\mathbb V_i\,,
\end{cases}
\label{eq:vecsecperts}\end{equation}
where $\mathbb V_i\equiv (\star d\mathbb{S})_{i}$ is a divergence-free vector harmonic on the unit sphere. 

\begin{figure}[t!]
    \centering
    \begin{subfigure}[t]{0.4\textwidth}
        \centering
        \includegraphics[width=\linewidth]{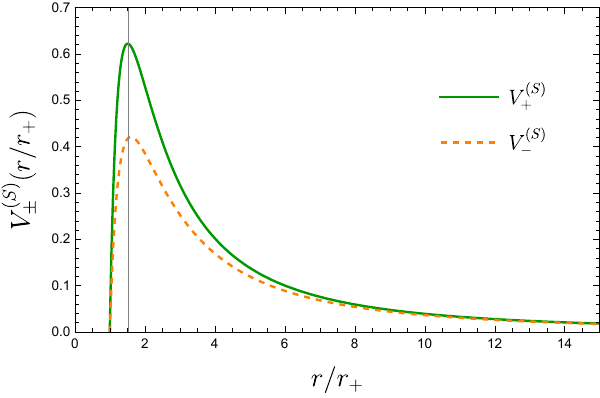}
        \caption{Scalar sector, $V_\pm^{(S)}(r/r_{+})$.}
        \label{fig:potentials-scalar}
    \end{subfigure}
    \qquad
    \begin{subfigure}[t]{0.4\textwidth}
        \centering
        \includegraphics[width=\linewidth]{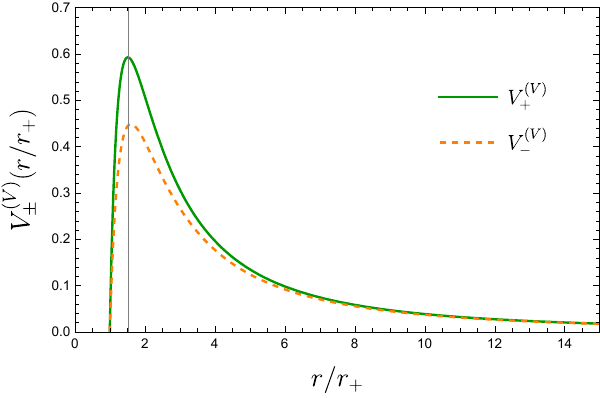}
        \caption{Vector sector, $V_\pm^{(V)}(r/r_{+})$.}
        \label{fig:potentials-vector}
    \end{subfigure}
    \caption{Effective potentials for $M=1$, $Q=3/4$ and $l=3$. Vertical line indicates photon sphere location.}
    \label{fig:vsmplots}
\end{figure}

\textbf{Linearized perturbations in the scalar sector.} The expressions for the linearized fields in the scalar metric are more complicated, but we work in a gauge where the metric perturbations are given by,
\begin{equation}
\left\{
\begin{aligned}
 h_{tt}^{(S)}&=-\frac{f\mathbb S}{HP}
    \left[\left(\mathcal L+ff'\partial_r+\frac{f'(H-rf')}{2r}\right)(rH\Phi^{(S)})
          +Cf(2f\partial_r+f')\mathcal A^{(S)}\right]\,,\\
 h_{tr}^{(S)}&=\frac{\mathbb S}{H}\,\partial_t
    \biggl[\left(\partial_r-\frac{f'}{2f}+\frac{r}{2fP}\mathcal W\right)(rH\Phi^{(S)})
          +\frac{C}{P}(rf\partial_r+rf'-f)\mathcal A^{(S)}\biggr]\,,\\
 h_{rr}^{(S)}&=\mathbb S\biggl[\frac{\mathcal L(rH\Phi^{(S)})}{2f^2H}
     +\frac CH\partial_r\mathcal A^{(S)}
     +\frac1{\sqrt f}\partial_r\biggl(\frac{r\bigl[\mathcal W(rH\Phi^{(S)})
                   +2Cf^2(\partial_r+\tfrac1r)\mathcal A^{(S)}\bigr]}{\sqrt f\,HP}\biggr)\biggr]\,,\\
 h_{ti}^{(S)}&=0\,,\\
 h_{ri}^{(S)}&=\frac{r\,\nabla_i\mathbb S}{2fHP}
    \left[\mathcal W(rH\Phi^{(S)})+2Cf^2\left(\partial_r+\frac1r\right)\mathcal A^{(S)}\right]\,,\\
 h_{ij}^{(S)}&=\frac{r^2\sigma_{ij}\mathbb S}{HP}
    \left[\left(\mathcal L+ff'\partial_r+\frac{f'(H-rf')}{2r}\right)(rH\Phi^{(S)})
          +Cf(2f\partial_r+f')\mathcal A^{(S)}\right]\,,
\end{aligned}
\right.
\label{eq:scalsecmetperts}\end{equation}
where $\mathbb{S}=Y_{ml}(\theta,\varphi)$ are the usual spherical harmonics, transverse eigenfunctions of the unit two-sphere Laplacian, 
$\sigma_{ij}$ is the unit two-sphere
metric and, 
\begin{equation}
\begin{gathered}
    H=l(l+1)-2+\frac{6M}{r}-\frac{4Q^2}{r^2}\,,\qquad
    P=rf'-2f\,,\qquad C=\frac{32\pi G_Nq}{r}\,,\\
    \mathcal L=\partial_t^2+f^2\partial_r^2\,,\qquad
    \mathcal W=\mathcal L+\frac{2f^2}{r}\partial_r+\frac{f(H-rf')}{r^2}\,.
\end{gathered}
\end{equation}
In the Maxwell gauge $\delta A_i^{(S)}=0$, the potential has components 
\begin{equation}
\begin{cases}
 \delta A_t^{(S)}&=-f\,\mathbb S\,\partial_r\mathcal A^{(S)}
   +\frac{q\,\mathbb S}{2rHP}
     \left[\mathcal W(rH\Phi^{(S)})+2Cf^2\left(\partial_r+\frac1r\right)\mathcal A^{(S)}\right]\,,\\
 \delta A_r^{(S)}&=-\frac{\mathbb S}{f}\,\partial_t\mathcal A^{(S)}\,.
\end{cases}
\label{eq:scalsecAperts}\end{equation}
\textbf{Master fields equation.} Linearising the Einstein-Maxwell equations \eqref{eq:Einmaxgraveom1}-(\ref{eq:Einmaxgraveom}), give coupled equations for $\Phi^{(S/V)}$ and $\mathcal{A}^{(S,V)}$. In \cite{Kodama:2003kk}, it was shown that a particular linear combination of them give decoupled master equations. Consider 
\begin{equation}
    \Phi_\pm^{(V)}
      \equiv N_\pm^{(V)}
        \left(\Phi^{(V)}-\frac{d_\mp}{q}\mathcal A^{(V)}\right), \qquad
    \Phi_\pm^{(S)}
      \equiv N_\pm^{(S)}
        \left[\left(1-\frac{d_\mp}{r}\right)\Phi^{(S)}
              -\frac{2d_\mp}{q}\mathcal A^{(S)}\right],
\end{equation}
where $d_\pm \equiv\frac{-3M\pm\sqrt{9M^2+4Q^2(\mathfrak{L}^{2}-2)}}{\mathfrak{L}^{2}-2}$ with $\mathfrak{L}^{2}\equiv l(l+1)$. The normalizations are such that
    \begin{equation}
    N_+^{(V)}=-\frac{Q}{d_-},\qquad
    N_-^{(V)}=1,\qquad
    N_+^{(S)}=\frac{Q}{2}(\mathfrak L^2-2),\qquad
    N_-^{(S)}=-d_-(\mathfrak L^2-2).
\end{equation}
Then perturbations (\ref{eq:vecsecperts}), (\ref{eq:scalsecmetperts}), (\ref{eq:scalsecAperts}) satisfy the linearized Einstein-Maxwell field equations provided the scalar master fields satisfy
\beq \Box\Phi_{\pm}^{(V,S)} (r,t) -\frac{1}{f}V^{(V,S)}_{\pm}(r)\Phi^{(V,S)}_{\pm}(r,t)=0\;.\label{eq:mastfieldEOMgen}\eeq
Here $\Box$ denotes the D'Alembertian in the $(t,r)$ sector of the geometry, $\Box\Phi_{\pm}=-f^{-1}\partial_{t}^{2}\Phi_{\pm}+[f\partial_{r}^{2}\Phi_{\pm}+(\partial_{r}f)\partial_{r}\Phi_{\pm}]$, and the potentials are given by 
\begin{equation}
V_\pm^{(V)}(r)=\frac{f}{r^2}\left[\mathfrak{L}^{2}+\frac{(\mathfrak{L}^{2}-2)d_\pm}{r}+\frac{4Q^2}{r^2}\right],\quad
V_\pm^{(S)}(r)=\frac{f}{r(r-d_\pm)}
\left[\mathfrak{L}^{2}+d_\pm\left(\frac{2f}{r-d_\pm}-(\partial_r f)\right)\right],
\end{equation}
where $\mathfrak{L}^{2}\equiv l(l+1)$, and
$d_\pm=\frac{-3M\pm\sqrt{9M^2+4Q^2(\mathfrak{L}^{2}-2)}}{\mathfrak{L}^{2}-2}$. For a particular value of $l$, $M$ and $Q$, the potentials are plotted in Figure \ref{fig:vsmplots}.

We Fourier decompose the master fields in time, with modes proportional
to $e^{-i\omega t}$. At fixed $\omega$, each radial master equation is
second order and its general solution has two integration constants.
Imposing purely ingoing behavior at the outer horizon selects a single
radial solution up to an overall normalization. We can then write
\begin{equation}
    \Phi_\pm^{(S/V)}(t,r)
      =c_\pm^{(S/V)}e^{-i\omega t}\phi_\pm^{(S/V)}(r),
\end{equation}
where $\phi_\pm^{(S/V)}$ are the ingoing radial profiles and
$c_\pm^{(S/V)}$ are their amplitudes.

To impose the boundary conditions at $\Gamma$, we invert the linear
combinations defining $\Phi_\pm^{(S/V)}$ and reconstruct the metric and
Maxwell perturbations from $\Phi^{(S/V)}$ and $\mathcal A^{(S/V)}$. In the
gauges chosen above, $\delta K|_\Gamma=0$ holds automatically in the
vector sector, while the scalar perturbations preserve the conformal
class of the induced metric.

In each sector, we are left with the Maxwell condition and one conformal boundary
condition. One fixes the relative amplitude $c_+^{(S/V)}/c_-^{(S/V)}$,
and the other selects the allowed frequencies. The overall amplitude
is arbitrary at linear order.  We discuss the vector and scalar sectors
separately below.

\textbf{Boundary conditions in the vector sector.}
Imposing the conformal class of the background is preserved in the vector sector leads to
\beq r \partial_{r}\Phi^{(V)}+\Phi^{(V)}|_{\Gamma}=0\;.\label{eq:vecbcmast1}\eeq
Additionally, we need to impose boundary conditions on the linearized gauge field $\delta A_{\mu}$. From the field strength perturbations, it follows
%$\delta A_{a}=0$ and $\delta A_{i}=\mathcal{A}^{(V)}\mathbb{V}_{i}$. Hence, 
the Dirichlet $\delta A_{t}|_{\Gamma}=0$ boundary condition is automatically satisfied, but we must impose that the angular components to the perturbation vanish, $\delta A_{i}|_{\Gamma}=0$. The temporal Neumann condition is also automatically satisfied, leaving the angular condition
\begin{align}
    \delta(\sqrt{-\text{det}g_{mn}}n_{\alpha}\mathcal{F}^{\alpha i})|_{\Gamma}=\frac{r^2}{q}\partial_r\mathcal{A}^{(V)}-\partial_r(r \Phi^{(V)})\big|_{\Gamma}=0\;.
\end{align}

\textbf{Boundary conditions in the scalar sector.} 
For $l\geq 2$ and $P(\mathfrak r)\neq 0$, the perturbation
\eqref{eq:scalsecmetperts} preserves the conformal class. The remaining
gravitational condition fixes $K$ at the boundary, so $\delta K|_\Gamma=0$.
In terms of the master fields,
\begin{align}
\delta K|_\Gamma={}&\sqrt f\,\mathbb S\biggl\{
\left[\partial_r+\frac{r}{P}
  \left(\frac{\mathfrak L^2-2f+Q^2/r^2}{r^2}
        +\frac{\partial_t^2-f'^2/4}{f}\right)\right]
\frac{\mathcal W(rH\Phi^{(S)})
      +2Cf^2(\partial_r+\tfrac1r)\mathcal A^{(S)}}{2fH}\notag\\
&\left. -\left(\tfrac32\partial_r+\tfrac{K}{2\sqrt f}\right)
\frac{\mathcal L(rH\Phi^{(S)})+2Cf^2\partial_r\mathcal A^{(S)}}{2fH}
+\frac{\partial_t^2}{fH}
\left[\sqrt f\,\partial_r\left(\frac{rH\Phi^{(S)}}{\sqrt f}\right)
      +C\mathcal A^{(S)}\right]\biggr\} \right|_\Gamma \,.
\label{eq:delKbc}
\end{align}
At the outer photon
sphere $P(\mathfrak r)=0$, so our gauge choice breaks down and perturbations must be treated separately
as in Appendix~\ref{app:umbilicbc}.

In the Maxwell gauge of \eqref{eq:scalsecAperts}, the Dirichlet
condition on the pullback of the potential reduces to 
\begin{equation}
\left.
\left[-f\,\partial_r\mathcal A^{(S)}
+\frac{q}{2rHP}
 \bigl(\mathcal W(rH\Phi^{(S)})
      +2Cf^2(\partial_r+\tfrac1r)\mathcal A^{(S)}\bigr)
\right]\right|_{\Gamma}=0.
\label{eq:deltaAscalbc}
\end{equation}
For Neumann data, one instead fixes the flux density
$\sqrt{-\det g_{mn}}\,n_{\mu}\mathcal F^{\mu m}$ at $\Gamma$.
Its temporal variation is proportional to
$\mathfrak L^2\mathcal A^{(S)}\mathbb S$, and its angular variation is
proportional to $\partial_t\mathcal A^{(S)}\nabla^i\mathbb S$.
Thus the Neumann condition is $\mathcal A^{(S)}|_\Gamma=0$.

For a given background $(M,Q,\mathfrak r)$ and angular momentum $l$,
the spectrum can be found numerically by integrating the master
equations with ingoing horizon data and imposing the boundary conditions. To track how the large-$l$, stretched-horizon and
near-extremal limits interact, we, instead, expand both the master equations
and the boundary conditions in the relevant limits.

\section{Linearized dynamics at large angular momentum} \label{sec:largeLdyn} 
Here we analytically solve the master field equations in the large-angular-momentum limit, keeping the geometric parameters fixed. We consider $\L \equiv \sqrt{l(l+1)} \gg 1$ in this section.

\subsection{General set-up}
We start with the master field equations \eqref{eq:mastfieldEOMgen},
\beq
-\partial_{t}^{2}\Phi_{\pm}^{(S,V)}
+f\left[f\partial^{2}_{r}\Phi_{\pm}^{(S,V)}
+(\partial_{r}f)\partial_{r}\Phi_{\pm}^{(S,V)}\right]
=V_{\pm}^{(S,V)}\Phi_{\pm}^{(S,V)}\;.
\eeq
Following \cite{Anninos:2025zgr}, we re-write the equations in Schr\"odinger-like form and apply a WKB approximation in the large-$\L$ limit. 

We introduce the tortoise coordinate $r^{\ast} \equiv \int^{r}\frac{dr'}{f(r')}$, that up to an additive constant becomes,
\beq
r^{\ast}(r)=r+
\frac{r_+^2}{r_+-r_-}\log\left(\frac{r-r_+}{M}\right)
-\frac{r_-^2}{r_+-r_-}\log\left(\frac{r-r_-}{M}\right) \;,
\label{eq:torcoord}
\eeq
for non-extremal RN and,
\beq
r^{\ast}(r)=r-Q-\frac{Q^{2}}{r-Q}
+2Q\log\left(\frac{r-Q}{Q}\right)\;,
\label{tortoiseextremal}
\eeq
in the extremal $M=Q$ case. In the outer horizon patch, $r^{\ast}\in(-\infty,\infty)$, with the outer horizon at $r^{\ast}\to-\infty$. We select solutions that are ingoing at the horizon, which behave as $e^{-i\omega r^{\ast}}$ as the horizon is approached.

We Fourier decompose the master fields in time as $\Phi_{\pm}^{(S,V)}(t,r)=e^{-i\omega t}\phi_{\pm}^{(S,V)}(r)$, such that the master field equations in tortoise coordinates become
\beq
\left(-\frac{1}{\mathfrak{L}^{2}}\partial^{2}_{r^{\ast}}+\tilde{V}_{\pm}^{(S,V)}\right)\phi^{(S,V)}_{\pm}(r^{\ast})=\frac{\omega^{2}}{\mathfrak{L}^{2}}\phi_{\pm}^{(S,V)}(r^{\ast})\;, \qquad \tilde{V}_{\pm}^{(S,V)}\equiv \mathfrak{L}^{-2}V_{\pm}^{(S,V)} \,,
\label{eq:masteom1D}
\eeq
These are one-dimensional Schr\"odinger-like equations with effective potentials $\tilde{V}_{\pm}^{(S,V)}$. We focus on modes for which $\omega/\mathfrak L$ has a finite limit as $\mathfrak L\to\infty$.

For both scalar- and vector-type perturbations, the potentials admit the same large-$\mathfrak{L}$ expansion up to $\mathcal{O}(\mathfrak{L}^{-2})$ corrections,
\beq \label{expansionpotentialL}
\tilde{V}_{\pm}^{(S,V)}=\frac{f(r)}{r^{2}}\pm \frac{2Qf(r)}{r^{3}}\frac{1}{\mathfrak{L}}+\mathcal{O}(\mathfrak{L}^{-2})\;,
\eeq
Our leading-order analysis therefore applies to both sectors unless otherwise specified.

The potentials $V_{\pm}^{(S,V)}$ are generally non-monotonic functions of the radial coordinate $r$ (see Figure \ref{fig:vsmplots}). At leading order in the large-$\mathfrak L$ expansion, they share a common maximum at $r=r_{\text{max}}=\mathfrak r_+$, the photon-sphere radius defined in \eqref{specialumbilicalposition}. We denote the corresponding maximum value by $V_{\text{max}}$.

For a given frequency $\omega$, turning points are defined by
\beq
\tilde{V}_{\pm}^{(S,V)}(r_t)\equiv \frac{\omega^{2}}{\mathfrak{L}^{2}}\;.
\label{eq:turnpointdef}
\eeq
For real frequencies with $0<\omega^2<V_{\text{max}}$, there are two turning points in the the outer horizon patch, which merge at $\omega^2=V_{\text{max}}$. For $\omega^2>V_{\text{max}}$, there are none.

We focus on boundaries located at $\mathfrak r<r_{\text{max}}$, where the potentials are monotonic between the horizon and the boundary. For real frequencies satisfying $0<\omega^2<V_{\pm}^{(S,V)}(\mathfrak r)$, there is a unique turning point in this interval. We subsequently extend the analysis to complex frequencies.

The special case $\mathfrak r=r_{\text{max}}$, corresponding at leading order to the umbilic boundary, requires a separate treatment, which we discuss in Appendix \ref{app:umbilicbc}.

\textbf{Solution structure.}
We solve the master field equation \eqref{eq:masteom1D} in a large-$\mathfrak{L}$ expansion. As explained in Appendix \ref{app:WKBlargeL}, we focus on the case where the boundary is close to a turning point of the potentials. We introduce the near-boundary coordinate
\begin{align}\label{radialzeta}
    \zeta=(\mathfrak{L}^2\partial_{r^*}\tilde{V}_{\pm}(\mathfrak{r}^*))^{1/3}
    (\mathfrak{r}^*-r^*)\,,
\end{align}
where $\mathfrak{r}^*$ is the boundary position in tortoise coordinates.

The near-turning-point expansion motivates the frequency ansatz
\beq
\omega=\omega_{0}\mathfrak{L}
+\omega_{1}\mathfrak{L}^{1/3}
+\mathcal{O}(\L^{-1/3})\;,
\label{eq:freqexpanlargeL}
\eeq
with $\mathfrak{L}$-independent coefficients $\omega_0$ and $\omega_1$. We also expand the master fields as
\begin{align}
    \phi_{\pm}^{(S/V)}
    =\phi_{(0)\pm}^{(S/V)}
    +\mathfrak{L}^{-1/3}\phi_{(1)\pm}^{(S/V)}
    +\mathcal{O}(\mathfrak{L}^{-2/3})\;.
\end{align}
At leading order, the master field equation \eqref{eq:masteom1D} yields
$
\omega_{0}^2=\tfrac{f(\mathfrak{r})}{\mathfrak{r}^{2}}\;. 
$
We henceforth choose $\omega_0>0$.\footnote{The structure of the master field equations and boundary conditions implies that, if $\omega$ is a solution, then so is minus its complex conjugate. We may therefore restrict to $\omega_0>0$, recovering the other solution by reversing the sign of the real part. We have verified this with an independent analysis for $\omega_0<0$.}

Proceeding to the next order in the large-$\mathfrak{L}$ expansion, the solution that is ingoing at the horizon takes the form (see Appendix \ref{app:WKBlargeL})
\beq
\phi_{(0)\pm}^{(S,V)}(\zeta)
=c_{\pm}\operatorname{Ai}\left(-e^{2\pi i/3}(\zeta+\nu)\right)\;.
\label{eq:solnphilargeL}
\eeq
Here $\operatorname{Ai}$ denotes the Airy function, and $\nu$ is related to $\omega_1$ via
\begin{align}
\label{rewritingw1}
\omega_1
&=\nu\frac{(\mathfrak{r}f'(\mathfrak{r})-2f(\mathfrak{r}))^{2/3}
f(\mathfrak{r})^{1/6}}{2\mathfrak{r}}=\nu\frac{\sqrt{f(\mathfrak{r})}}{\mathfrak{r}}
\left(48\pi^2G_N^2\mathfrak{r}^2
\bar{T}^{mn}\bar{T}_{mn}\right)^{1/3}\;.
\end{align}
In order to determine the allowed values of $\nu$, we impose conformal boundary conditions.

\subsection{Allowed frequencies}
As discussed in Section \ref{section3:lindynamicsKI}, in both the vector and scalar sectors, one conformal
boundary condition and one gauge-field boundary condition give two
equations for the relative normalization $c_-/c_+$ and the allowed
frequencies. At leading order in the large-$\mathfrak{L}$ expansion,
each equation factorises into a function of the frequency $\omega$ and
a linear combination of $c_+$ and $c_-$ with $\mathfrak{L}$-dependent
coefficients. If both frequency-dependent factors were nonzero, the
two conditions would impose different values of $c_-/c_+$. A nontrivial
solution therefore requires one factor to vanish, giving an equation
for $\omega$. The two branches described below correspond to whether this factor
vanishes in the conformal or in the gauge-field boundary condition.

\noindent \textbf{Vector sector.}
Using the gauge-field boundary condition to relate the coefficients $c_{\pm}$, we get the first branch of solutions corresponding to
\beq
c_{-}=\frac{2c_{+}}{\mathfrak{L}}\;.
\eeq
Preserving the conformal class of the induced metric then gives
\beq
\partial_{\nu}\operatorname{Ai}(-e^{2\pi i/3}\nu)=0\;.
\eeq
Since the zeros of the derivative of the Airy function are real and negative, the corresponding values of $\nu$ lie along the ray $\nu=|\nu|e^{-2\pi i/3}$ and have negative imaginary parts. The first three values are
\begin{align}
\nu^{(1)}&=-0.5094-0.882307i,\quad
\nu^{(2)}=-1.6241-2.81302i,\quad
\nu^{(3)}=-2.41005-4.17433i\;.
\end{align}
These values agree with those found in the vector sector of the four-dimensional de Sitter cosmic patch (see Section 3.2 of \cite{Anninos:2025zgr}) and the Schwarzschild horizon patch.

The second branch is obtained by using the conformal class equation to fix relative coefficients as
\beq
c_{-}=-\frac{2c_{+}}{\mathfrak{L}}\;.
\eeq
The Dirichlet gauge-field boundary condition then gives
\beq
\operatorname{Ai}(-e^{2\pi i/3}\nu)=0\;.
\eeq
The zeros of the Airy function are also real and negative, so the corresponding values of $\nu$ again have negative imaginary parts. The first three values are
\begin{align}
\nu^{(1)}&=-1.16905-2.02486i,\quad
\nu^{(2)}=-2.04397-3.54027i,\quad
\nu^{(3)}=-2.76028-4.78095i\;.
\end{align}
This second branch has no direct counterpart in the pure gravitational vector sector of Schwarzschild perturbations.

Although we have determined the frequencies only to the first subleading order, the structure of the master field equations and boundary conditions suggests that both branches can be consistently extended to higher orders in the large-$\mathfrak{L}$ expansion.

\noindent \textbf{Scalar sector.}
For the first branch, the Dirichlet gauge-field condition relates the coefficients as
\beq
c_{-}=\frac{4c_{+}}{\mathfrak{L}}\;.
\eeq
The conformal boundary condition $\delta K|_{\Gamma}=0$ then gives
\beq
4\nu^{2}\operatorname{Ai}(-e^{2\pi i/3}\nu)
+\partial_{\nu}\operatorname{Ai}(-e^{2\pi i/3}\nu)=0\;.
\label{thefamousAiryequation}
\eeq
Besides a tower of real solutions, this equation admits the complex solutions
\beq
\nu=0.336864-0.272343i\;,\qquad
\nu=-0.404288+0.155561i\;.
\label{eq:growmodeslargel}
\eeq
These values coincide with those found for scalar perturbations in the  dS$_4$ cosmic patch (see Eq.~(3.55) of \cite{Anninos:2025zgr}) and in 
the exterior spherical cavity in Minkowski spacetime \cite{Liu:2025xij}, 
as well as those obtained by applying the same analysis to the 
Schwarzschild black hole. The mode corresponding to $\nu=-0.404288+0.155561i$ grows exponentially in time in the $\mathfrak{L}\rightarrow\infty$ limit.

The second branch is obtained by imposing $\delta K|_{\Gamma}=0$ to relate the coefficients
\begin{align}
    c_-=-\frac{4c_+}{\mathfrak{L}}\;.
\end{align}
The gauge-field boundary condition then gives
\beq
\partial_{\nu}\operatorname{Ai}(-e^{2\pi i/3}\nu)=0\;.
\label{thesecondsetscalarsolutions}
\eeq
As in the vector sector, the corresponding values of $\nu$ all have negative imaginary parts, so these modes are dissipative at the order considered. Although consistency of the large-$\mathfrak{L}$ expansion has not been established to all orders, we have verified it at the next order. We identify this branch numerically in the extremal limit in Section \ref{subsection:extremalscalar}.

\subsection{Stretched horizon and near-extremal limits}

We now evaluate the large-$\mathfrak{L}$ frequencies derived above in the
three geometric limits introduced in Section~\ref{sec: three limits}.

\textbf{Rindler limit.} We first consider the Rindler limit, 
$
    \mathfrak{r}=r_++\epsilon
$.
Inverting  \eqref{eq:stretchhorKRN} and substituting into the frequency expansion \eqref{eq:freqexpanlargeL}, we obtain, at leading order in the stretched-horizon expansion,
\begin{align}\label{RindlerlimitlargeL}
\omega=\frac{\partial_r f(r_+)}{2}
\left[
\frac{\mathfrak{L}}{Kr_+}
+\nu\left(\frac{\mathfrak{L}}{2Kr_+}\right)^{1/3}
+\mathcal{O}\left(
\left(\frac{\mathfrak{L}}{Kr_+}\right)^{-1/3}
\right)
\right]\;.
\end{align}
This agrees with Eq.~(B.9) of \cite{Anninos:2025zgr}, obtained for uncharged black holes and shows that the growing mode \eqref{eq:growmodeslargel} is suppressed as $Kr_+\to\infty$. The  large-$\mathfrak{L}$ expansion is valid when $\mathfrak{L}\gg Kr_+$.
Approaching extremality, $\partial_r f(r_+)\propto\eta\to0$. The apparent suppression at extremality comes from a common prefactor in the frequencies that can be absorbed by rescaling the time coordinate.

\textbf{Extremal limit.}
For the extremal case, $M=Q$, the large-$\mathfrak{L}$ frequency expansion becomes
\begin{align}
    \omega
    &=\frac{\mathfrak{r}-Q}{\mathfrak{r}^2}\mathfrak{L}
    +\frac{\nu(\mathfrak{r}-Q)}{\mathfrak{r}^2}
    \left(\frac{2Q}{\mathfrak{r}}-1\right)^{2/3}
    \left(\frac{\mathfrak{L}}{2}\right)^{1/3}
    +\mathcal{O}(\mathfrak{L}^{-1/3})\;.
\end{align}
Bringing the boundary close to the extremal horizon, $\mathfrak{r}=Q+\epsilon$, we obtain, at leading order in $\epsilon/Q$,
\begin{align}\label{expandextremal}
\omega Q
=\frac{\epsilon}{Q}
\left(
\mathfrak{L}
+\nu\left(\frac{\mathfrak{L}}{2}\right)^{1/3}
+\mathcal{O}(\mathfrak{L}^{-1/3})
\right)\;,
\end{align}
The expression in brackets agrees with the large-$\mathfrak{L}$ spectrum
obtained in Poincar\'e AdS$_2\times S^2$. The overall factor
of $\epsilon$ reflects the time rescaling in the extremal near-horizon limit. Thus, the growing mode \eqref{eq:growmodeslargel} is not suppressed in the extremal limit.

\textbf{Near-extremal limit.} Finally, consider the double-scaling near-extremal limit \eqref{doublescalingdef}. Te frequency expansion becomes
\begin{align}\label{expomegadoublescaling}
\omega Q
=\frac{\epsilon}{Q\varrho}\frac{1}{\sqrt{K^2Q^2-1}}
\left(
\mathfrak{L}
+(KQ)^{2/3}\nu
\left(\frac{\mathfrak{L}}{2}\right)^{1/3}
+\mathcal{O}\left(
(KQ)^{4/3}\mathfrak{L}^{-1/3}
\right)
\right)\;,
\end{align}
where we used \eqref{eq:Knearnear} to express $\varrho$ in terms of $KQ$. The overall factor reflects the near-horizon time rescaling used to bring the near-horizon metric into the form \eqref{rindlerads2}.
Unlike the extremal result \eqref{expandextremal}, the $\mathfrak{L}^{1/3}$ term contains an additional factor $(KQ)^{2/3}$. Consequently, the large-$\mathfrak{L}$ expansion breaks down for $KQ\gtrsim\mathfrak{L}$, corresponding to $\varrho\to0$, as in the Rindler limit \eqref{RindlerlimitlargeL}. Conversely, as $KQ\to1^+$ ($\varrho\to\infty$), the expansion approaches the extremal result, provided the boundary remains in the near-horizon region.

\begin{center}
\pgfornament[height=5pt, color=black]{83}
\end{center}
\vspace{5pt}

In summary, the Rindler and near-extremal limits suggest a suppression of the $\mathfrak{L}^{1/3}$ growing modes as the boundary approaches the horizon. In both cases, however, the large-$\mathfrak{L}$ expansion eventually breaks down, unlike in the exactly extremal limit. In the following, we investigate the linearized dynamics in the regimes of Section \ref{sec: three limits}, taking the geometric limits before the large-$\mathfrak{L}$ expansion.

\section{Stretched horizons near non-extremal black holes: Rindler limit}
\label{section5:nonextremalRindler}
We now study linearized perturbations in the stretched-horizon limit of non-extremal RN black holes. As discussed in Section \ref{sec: three limits}, the near-horizon geometry becomes locally Rindler. For conformal boundaries approaching the Rindler horizon, the perturbation spectrum was analyzed in \cite{Anninos:2025zgr} and found to depend on the dimensionless parameter $\kappa\equiv k\mathfrak{z}$, where $k$ is the transverse momentum and $\mathfrak{z}$ the boundary position. The stretched-horizon limit corresponds to $\kappa\to0$. 

The spectrum contains three classes of modes: the \textbf{soft scalar modes}, whose frequencies are
\begin{equation} \label{Rindlersoftmodes}
\omega_{(+i)}z_0=i-\frac{i}{2}\kappa^2+\mathcal{O}(\kappa^4) \,, \qquad \omega_{(-i)}z_0=-i+\frac{i(3\pm\sqrt{17})}{8}\kappa^2\,,
\end{equation}
where $z_{0}^{-1}$ denotes the proper acceleration of the Rindler observer;
 the \textbf{fluid modes} have frequencies
\begin{equation} \label{fluidmodesRindler}
    \omega_{\mathrm{shear}}z_0
        =-\frac{i}{2}\kappa^2+\mathcal{O}(\kappa^4),
    \qquad
    \omega_{\mathrm{sound}}z_0
        =\pm\frac{\kappa}{\sqrt{2}}-\frac{i}{4}\kappa^2
        +\mathcal{O}(\kappa^3) \,,
\end{equation}
and \textbf{quasinormal-like modes}, with frequencies 
\begin{equation} \label{towersRinlder}
        \omega_{(S/V),n}z_0
        = -in+\frac{i(-1)^{n + \alpha} \kappa^{2n}}{2^{2n}\Gamma(n+1)\Gamma(n)}
           +\mathcal{O}(\kappa^{2n+2}) \,.
\end{equation}
Here scalar-type modes have $\alpha=0$ and $n\geq2$, while for vector-type modes $\alpha=1$ and $n\geq 1$. Notably, the growing modes with $\operatorname{Im}\omega\sim+k^{1/3}$ are absent in the stretched horizon limit. Below we recover the corresponding mode structure for non-extremal RN black holes.

\subsection{Vector perturbations}
We begin with the vector sector, introducing the near-horizon coordinate
\beq
r=r_{+}+\epsilon\rho\;,
\eeq
where $r_+$ is the outer horizon radius \eqref{eq:horrad} and $\epsilon>0$ is small. Substituting the decomposition $\Phi_{\pm}^{(V)}(t,r)=e^{-i\omega t}\phi_{\pm}^{(V)}(r)$ into the master field equations \eqref{eq:mastfieldEOMgen}, we obtain, at leading order in $\epsilon$,
\beq
4(M-r_{+})^{2}\rho
\left(\partial_{\rho}\phi_{\pm}^{(V)}
+\rho\partial_{\rho}^{2}\phi_{\pm}^{(V)}\right)
+r_{+}^{4}\omega^{2}\phi_{\pm}^{(V)}=0\;,
\label{eq:vecsecEOMsnonExt}
\eeq
where we used $Q^{2}=2Mr_{+}-r_{+}^{2}$. The general solutions are
\beq
\phi_{\pm}^{(V)}(\rho)
=c_{1}^{\pm}\cos\left(
\frac{\omega r_{+}^{2}}{2(r_{+}-M)}\log\rho
\right)
+c_{2}^{\pm}\sin\left(
\frac{\omega r_{+}^{2}}{2(r_{+}-M)}\log\rho
\right)\;,
\label{eq:vecsecSolnsnonExt}
\eeq
for integration constants $c_{1,2}^{\pm}$.

We select solutions propagating towards the horizon. Indeed, near the horizon, the master field equations in tortoise coordinates \eqref{eq:torcoord} reduce to
\beq
(\partial_{r^{\ast}}^{2}+\omega^{2})\phi_{\pm}^{(V)}=0\;,
\label{eq:masteomtor}
\eeq
since the potential is subleading. With time dependence $e^{-i\omega t}$, the horizon boundary condition selects $\phi_{\pm}^{(V)}\sim e^{-i\omega r^{\ast}}$. Expressing the general solutions \eqref{eq:vecsecSolnsnonExt} in terms of complex exponentials, we therefore obtain
\beq
\phi_{\pm}^{(V)}(\rho)
=c_{\pm}\rho^{-\frac{ir_{+}^{2}\omega}{2(r_{+}-M)}}\;,
\label{eq:physsolnnonExt}
\eeq
at leading order in $\epsilon$.

We now impose the conformal boundary condition \eqref{eq:vecbcmast1} and the Dirichlet gauge-field condition $\delta A_i|_{\Gamma}=0$. At leading order in $\epsilon$, the latter relates the coefficients as 
\begin{align}\label{relationctvec}
    c_+&=\frac{(\mathfrak{L}^2-2)\sqrt{(2M-r_+)r_+}}
    {3M+\sqrt{9M^2+4(\mathfrak{L}^2-2)(2M-r_+)r_+}}\,c_-\;.
\end{align}
Substituting this relation and the solutions \eqref{eq:physsolnnonExt} into \eqref{eq:vecbcmast1} yields
\begin{align}
    \omega=0 \qquad \text{or} \qquad c_-=0\;.
\end{align}
These alternatives lead to the shear and quasinormal-like modes, respectively. In the second case, \eqref{relationctvec} also implies $c_+=0$, so the leading-order master fields vanish.

\noindent\textbf{Fluid shear modes.}
We first consider the branch with $\omega=0$ at leading order. To determine the subleading frequency corrections, we expand the master fields and their coefficients as 
\begin{align}
\phi_{\pm}^{(V)}(\rho)
=c_{\pm}\rho^{-\frac{ir_+^2\omega}{2(r_+-M)}}
+\epsilon\phi_{\pm(1)}^{(V)}(\rho)
+\mathcal{O}(\epsilon^2)\;, \quad 
c_{\pm}
=c_{\pm}^{(0)}+\epsilon c_{\pm}^{(1)}
+\mathcal{O}(\epsilon^2)\;.
\label{expansioncoeff}
\end{align}
Solving the master field equations while preserving the horizon boundary condition fixes the corrections to the master fields. The Dirichlet gauge-field condition determines the relations between $c_+$ and $c_-$ order by order, starting with \eqref{relationctvec}. Imposing the conformal boundary condition \eqref{eq:vecbcmast1} and replacing $\epsilon$ using \eqref{eq:stretchhorKRN}, then yields 
\begin{align}
\omega z_0
&=-\frac{i(\mathfrak{L}^2-2)}{2(K r_+)^2}
-\frac{i(\mathfrak{L}^2-2)
\left(4+3\mathfrak{L}^2-8M/r_+\right)}
{16(K r_+)^4}
+\mathcal{O}((K r_+)^{-6})\;,
\end{align}
where we introduced
\begin{align}\label{definitionz0RN}
    z_0\equiv\frac{2}{\partial_r f(r_+)}
=\frac{r_+^2}{r_+-M}.
\end{align}
Taking the large-$\mathfrak{L}$ limit with $\kappa\equiv\mathfrak{L}/(Kr_+)\to0$, we recover
\begin{align}
\omega z_0
&=-\frac{i\kappa^2}{2}
-\frac{3i\kappa^4}{16}
+\mathcal{O}(\kappa^6)\;,
\end{align}
in agreement with the Rindler shear modes of \cite{Anninos:2025zgr}; see \eqref{fluidmodesRindler}.

\noindent\textbf{QNM-like modes.}
We now consider the branch $c_-=0$, which also implies $c_+=0$ at leading order through \eqref{relationctvec}. Nontrivial solutions therefore require going to higher orders in the small-$\epsilon$ expansion. At successive orders, the corrections to the master fields develop poles at particular frequencies. These can be absorbed by appropriately rescaling the integration constants $c_\pm$, yielding a tower of QNM-like modes with leading frequencies
\begin{align}\label{then1mode}
    \omega_n z_0=-in
    +\mathcal{O}((K r_+)^{-2n})\;,
    \qquad n=1,2,\ldots\,,
\end{align}
using the identification of $z_0$ in \eqref{definitionz0RN}. These leading frequencies agree with those of the vector QNM-like spectrum of the Rindler horizon patch
\cite{Anninos:2025zgr}; see \eqref{towersRinlder}.
Our numerical results indicate that each leading frequency
is generically approached by two branches, which split at
subleading order.

\subsection{Scalar perturbations}

As in the vector sector, we Fourier decompose the master fields as $\Phi_{\pm}^{(S)}(t,r)=e^{-i\omega t}\phi_{\pm}^{(S)}(r)$ and introduce $r=r_++\epsilon\rho$. At leading order in $\epsilon$, the master equations \eqref{eq:mastfieldEOMgen} reduce to the vector equations \eqref{eq:vecsecEOMsnonExt}, with solutions \eqref{eq:vecsecSolnsnonExt} and \eqref{eq:physsolnnonExt}.

\vspace{2mm}

\noindent\textbf{Imposing boundary conditions.}
At the boundary $\mathfrak r=r_++\epsilon$, the conformal boundary condition \eqref{eq:delKbc} gives, at leading order,
\begin{align}\label{deltaKstretchedhor}
    \omega^2\left[(M-r_+)^2+\omega^2r_+^4\right]
    \left[c_-(3M+\Upsilon)+8c_+\sqrt{r_+(2M-r_+)}\right]=0\;,
\end{align}
where $\Upsilon\equiv\sqrt{9M^2+4(\mathfrak{L}^2-2)(2M-r_+)r_+}$. The gauge-field boundary condition \eqref{eq:deltaAscalbc} yields 
\begin{align}
0 &= \omega^2 \Bigl(
    c_+\bigl[2i(3M+\Upsilon)(M-r_+)
              +8(2M-r_+)r_+^2\omega\bigr] \notag\\
  &\qquad
    -i c_-\sqrt{(2M-r_+)r_+}\,
    \bigl[(\mathfrak{L}^2-2)(M-r_+)
              +i(3M+\Upsilon)r_+\omega\bigr]
    \Bigr).
\end{align}
These conditions give rise to three classes of solutions: gapless, soft, and quasinormal-like modes, following the terminology of \cite{Anninos:2025zgr}.

\noindent\textbf{Gapless modes.}
We first consider modes with $\omega=0$ at leading order.
Solving the master equations and imposing the boundary
conditions at subleading orders yields a pair of sound modes,
\begin{align}
    \omega_{\pm} z_0
    &=\pm\frac{\mathfrak{L}}{\sqrt{2}\,K r_+}
    -\frac{i(\mathfrak{L}^2-2)}{4(Kr_+)^2}
    +\mathcal{O}\!\left((Kr_+)^{-3}\right)\;.
\end{align}
In the large-$\mathfrak{L}$ limit, with
$\kappa=\mathfrak{L}/(Kr_+)\to0$, these reproduce the
Rindler sound modes in \eqref{fluidmodesRindler}.
The gapless sector also contains a charge diffusion mode, 
\begin{align}\label{chargediffusion}
    \omega z_0
    =-\frac{i\,\mathfrak{L}^2}{2(Kr_+)^2}
    +\mathcal{O}\!\left((Kr_+)^{-4}\right)\;.
\end{align}

\noindent\textbf{Soft modes.}
The boundary conditions also admit modes with leading frequencies $\omega z_0=\pm i$. For the positive-frequency branch, solving the master equations and imposing the boundary conditions at subleading order gives
\begin{align}\label{plusimode}
\omega z_0
=i-\frac{i}{2(Kr_+)^2}
\left(\mathfrak{L}^2+2-\frac{2M}{r_+}\right)
+\mathcal{O}((Kr_+)^{-4})\;.
\end{align}
This mode is unstable, although its frequency vanishes as
extremality is approached within the regime
$\epsilon\ll\eta\ll Q$. Indeed, for $r_+=Q+\eta$,
we have $z_0\sim Q^2/\eta$, and hence
\beq
\omega Q\sim i\frac{\eta}{Q}\;.
\eeq
We revisit the exactly extremal geometry in
Section \ref{sec:lindynextbhs}.

For the negative-frequency branch, the perturbative master
fields develop resonances, as in the vector QNM-like analysis.
After rescaling the integration constants to obtain finite
solutions, imposing the boundary conditions yields three
frequency branches,
\begin{align}
\omega_j z_0
=-i-\frac{i\lambda_j}{(Kr_+)^2}
+\mathcal{O}\!\left((Kr_+)^{-4}\right)\;,
\qquad j=1,2,3\;.
\end{align}
Here $\lambda_j$ are the three roots of the cubic equation
\begin{align}
0&=32\lambda^3
+16\left(2\mathfrak{L}^2+2-\frac{5M}{r_+}\right)\lambda^2+2\left[
\mathfrak{L}^4
+\left(\frac{14M}{r_+}-4\right)\mathfrak{L}^2
+8\left(\frac{M^2}{r_+^2}-1\right)
\right]\lambda
\nonumber\\
& \qquad-\mathfrak{L}^4(\mathfrak{L}^2-2)
+12\mathfrak{L}^2\frac{M}{r_+}
\left(\frac{M}{r_+}-1\right)+16\left(\frac{M}{r_+}-1\right)^2
\left(\frac{2M}{r_+}-1\right)\;.
\end{align}
In the large-$\mathfrak{L}$ limit, with $\mathfrak{L}/(Kr_+)\to0$, the positive-frequency
branch and two of the three negative-frequency branches
reproduce the Rindler soft-mode spectrum of
\cite{Anninos:2025zgr}; see \eqref{Rindlersoftmodes}.
The remaining branch approaches a QNM-like mode associated with the electromagnetic sector, which is absent in the Schwarzschild limit $Q\to0$.

\noindent\textbf{QNM-like modes.}
As in the vector sector, we also find a tower of QNM-like modes arising from resonances in the perturbative expansion of the master fields. At successive orders in $\epsilon$, the corrections develop divergences at particular frequencies, requiring a corresponding rescaling of the integration constants to obtain finite, nontrivial solutions. This yields the leading-order spectrum
\begin{align}
    \omega_n z_0=-in
    +\mathcal{O}((Kr_+)^{-2n})\;,
    \qquad n=2,3,\ldots\,.
\end{align}
Higher-order corrections can be obtained by continuing the perturbative expansion. The leading frequencies agree with the scalar QNM-like tower of the Rindler horizon patch \cite{Anninos:2025zgr}; see \eqref{towersRinlder}. Just like in the vector sector, for each $n$, there are generically two branches with the same leading frequency, which split at subleading order.

\section{Stretched horizons near extremal black holes: extremal limit} \label{sec:lindynextbhs}
We now study linearized perturbations in the extremal limit $\eta\ll\epsilon$, introduced in Section \ref{sec:gravdynamics}. At leading order, the dynamics should coincide with perturbations of Poincar\'e AdS$_2\times S^2$ \cite{Porfyriadis:2018yag}, as we verify below. Subleading corrections depend on the relative scaling of $\eta$ and $\epsilon$. For $\eta\ll\epsilon^2/Q$, the dominant corrections arise from
moving the boundary away from the extremal horizon, whereas
for $\eta\gg\epsilon^2/Q$, they arise from deviations from
extremality. The crossover scaling $\eta\sim\epsilon^2/Q$ is precisely the regime considered in the Euclidean analysis of \cite{Galante:2025tnt}. As opposed to previous sections, here it is more convenient to work with $l$, instead of $\L$.

\subsection{Vector  perturbations}\label{subsection:vectorextremal} 

We set $M=Q$ and introduce the near-horizon coordinate $r=Q+\epsilon\rho$, together with the frequency rescaling $\omega\to\epsilon\omega/Q$, as dictated by the time rescaling in \eqref{eq:extRNmet}. Substituting the Fourier decomposition $\Phi_{\pm}^{(V)}(t,r)=e^{-i\omega t}\phi_{\pm}^{(V)}(r)$ into \eqref{eq:mastfieldEOMgen}, we obtain, at leading order in small $\epsilon$,
\beq \label{mastervectorextremal}
\begin{split}
&\left(Q^2\omega^2-(l+1)(l+2)\rho^2\right)\phi_+^{(V)}
+\rho^3\left(2\partial_\rho\phi_+^{(V)}
+\rho\partial_\rho^2\phi_+^{(V)}\right)=0\;,\\
&\left(Q^2\omega^2-l(l-1)\rho^2\right)\phi_-^{(V)}
+\rho^3\left(2\partial_\rho\phi_-^{(V)}
+\rho\partial_\rho^2\phi_-^{(V)}\right)=0\;.
\end{split}
\eeq
The general solutions are
\beq
\begin{split}
\phi_+^{(V)}(\rho)
&=\sqrt{\frac{Q\omega}{\rho}}
\left[
c_1^+J_{l+\frac32}\left(\frac{Q\omega}{\rho}\right)
+c_2^+J_{-l-\frac32}\left(\frac{Q\omega}{\rho}\right)
\right]\;,\\
\phi_-^{(V)}(\rho)
&=\sqrt{\frac{Q\omega}{\rho}}
\left[
c_1^-J_{l-\frac12}\left(\frac{Q\omega}{\rho}\right)
+c_2^-J_{\frac12-l}\left(\frac{Q\omega}{\rho}\right)
\right]\;,
\end{split}
\eeq
where $J_\nu$ denotes the Bessel function of the first kind.

To select the solutions propagating towards the horizon, recall that the extremal tortoise coordinate \eqref{tortoiseextremal} behaves as $r^*\sim-Q^2/(\epsilon\rho)$ near $\rho=0$. Since the potential is subleading, the horizon boundary condition selects
\beq
\phi_\pm^{(V)}
\sim e^{-i\epsilon\omega r^*/Q}
\sim e^{iQ\omega/\rho}\;.
\eeq
The horizon boundary condition selects Hankel functions of the first kind, whose large-argument behavior is proportional to $e^{iz}$. Thus, the physical master fields are
\beq
\begin{split}
\phi_+^{(V)}(\rho)
&=c_+\sqrt{\frac{Q\omega}{\rho}}
H^{(1)}_{l+\frac32}\left(\frac{Q\omega}{\rho}\right)\;,\qquad
\phi_-^{(V)}(\rho)
=c_-\sqrt{\frac{Q\omega}{\rho}}
H^{(1)}_{l-\frac12}\left(\frac{Q\omega}{\rho}\right)\;.
\end{split}
\label{eq:mastfieldvecHank}
\eeq
These solutions agree with the Poincar\'e AdS$_2\times S^2$ analysis of \cite{Porfyriadis:2018yag}, up to conventions for the time dependence. 
In the following, we make the additional substitution
$\omega\to\omega\rho_b/Q$, where the boundary is located
at $\rho=\rho_b$, and retain the symbol $\omega$ for the
resulting dimensionless frequency.

\noindent\textbf{Imposing boundary conditions.}
The Dirichlet condition on the gauge field gives
\begin{align}\label{gaugevectorext}
2c_+H^{(1)}_{l+\frac32}(\omega)
=c_-(l-1)H^{(1)}_{l-\frac12}(\omega)\;.
\end{align}
The absence of explicit $\rho_b$ dependence after the frequency
rescaling reflects the scaling symmetry of the
Poincar\'e AdS$_2\times S^2$ near-horizon geometry, for which
$KQ=1$ independently of the boundary position.

The conformal boundary condition \eqref{eq:vecbcmast1} yields
\begin{equation}\label{CBCvectorext}
\hspace{-0.5cm}c_-(l+2)\big(
\omega H^{(1)}_{l-\frac32}(\omega)
+H^{(1)}_{l-\frac12}(\omega)
-\omega H^{(1)}_{l+\frac12}(\omega)
\big)+2c_+\big(
\omega H^{(1)}_{l+\frac12}(\omega)
+H^{(1)}_{l+\frac32}(\omega)
-\omega H^{(1)}_{l+\frac52}(\omega)
\big)=0 \,.
\end{equation}
Eliminating $c_\pm$ using \eqref{gaugevectorext} and applying Hankel recurrence relations yields the frequency equation
\begin{align}\label{eqvectorexthankel}
&\omega\big(H^{(1)}_{l+\frac32}(\omega)\big)^2
+\left(\omega^2-2l-1\right)
H^{(1)}_{l+\frac12}(\omega)
H^{(1)}_{l+\frac32}(\omega) +(1-l)\omega
\big(H^{(1)}_{l+\frac12}(\omega)\big)^2=0\;.
\end{align}
Since the Hankel functions have half-integer order, this reduces to a polynomial equation of degree $2l+1$. Thus, for each fixed $l$ and suppressed $m$, the frequency equation has $2l+1$ roots. Numerically solving it for $2\leq l\leq200$, we find one purely imaginary root and $2l$ roots in pairs with opposite real parts, all with negative imaginary part. We henceforth consider the roots with positive real part.

Ordering these roots by decreasing real part, we find that,
at fixed mode number, their large-$l$ behavior is
\begin{align}\label{vectorsamelexp}
\omega_{\rm RN}Q
=\frac{\epsilon\rho_b}{Q}
\left(
l+\nu\left(\frac{l}{2}\right)^{1/3}
+\frac12+\mathcal{O}(l^{-1/3})
\right)\;,
\end{align}
where we have restored the frequency with respect to the
original RN time coordinate, to leading
order in $\epsilon$. For the mode with the largest real part, we obtain
$\nu_1=1.01879297\,e^{-2\pi i/3}$, where $1.01879297$ is the magnitude of the first zero of $\operatorname{Ai}'$. The second mode has
$\nu_2=2.33810741\,e^{-2\pi i/3}$, corresponding instead to the first zero of $\operatorname{Ai}$. The third returns to the $\operatorname{Ai}'$ branch, with
$\nu_3=3.248197582\,e^{-2\pi i/3}$, while the fourth corresponds to the second zero of $\operatorname{Ai}$.

Thus, the modes alternate between the two branches found in Section \ref{sec:largeLdyn}. Higher modes continue this pattern, recovering the extremal limit of the large-$l$ vector spectrum.

The exceptional purely imaginary root does not follow \eqref{vectorsamelexp}. Instead, its large-$l$ behavior is
\begin{align}\label{extramodevector}
\omega_{\rm RN}Q
\sim-i\alpha\frac{\epsilon\rho_b}{Q}
\left(l+\frac12\right)\;,
\end{align}
where $\alpha\approx0.662743$ is the positive solution of
$
1+\sqrt{1+\alpha^2}= \alpha e^{\sqrt{1+\alpha^2}}$. Its subleading corrections appear to admit an expansion
in powers of $1/l$, although further analysis is needed.

Finally, zeros of $H^{(1)}_{l+\frac32}$ or $H^{(1)}_{l-\frac12}$ do not furnish additional solutions, since they fail to satisfy the boundary condition \eqref{CBCvectorext} together with \eqref{gaugevectorext}. The modes above therefore exhaust the vector spectrum at this order. Corrections away from the horizon or from extremality can be studied perturbatively, but do not admit similarly simple closed-form expressions.

\subsection{Scalar  perturbations}\label{subsection:extremalscalar}
In the extremal near-horizon limit, the scalar master equations coincide with the vector equations \eqref{mastervectorextremal}. The horizon-selected solutions are therefore
\beq
\begin{split}
\phi_+^{(S)}(\rho)
&=c_+\sqrt{\frac{Q\omega}{\rho}}\,
H^{(1)}_{l+\frac32}\left(\frac{Q\omega}{\rho}\right)\;,\qquad \phi_-^{(S)}(\rho)
=c_-\sqrt{\frac{Q\omega}{\rho}}\,
H^{(1)}_{l-\frac12}\left(\frac{Q\omega}{\rho}\right)\;.
\end{split}
\eeq

\noindent\textbf{Imposing boundary conditions.}
As in the vector sector, the Dirichlet condition on the gauge field \eqref{eq:deltaAscalbc} fixes the ratio $c_+/c_-$. Substituting this into the conformal boundary condition \eqref{eq:delKbc}, and absorbing the boundary position through $\omega\to\omega\rho_b/Q$, gives a frequency equation independent of $\rho_b$. Using Hankel recurrence relations, it can be written as
\begin{align}\label{equationextremalscaalr}
&\omega\left(2\omega^2-l(l+1)\right)^2
\big(H^{(1)}_{l+\frac32}(\omega)\big)^2
-\mathcal P_l(\omega)
H^{(1)}_{l+\frac12}(\omega)
H^{(1)}_{l+\frac32}(\omega)+\omega(l+2)\mathcal Q_l(\omega)
\big(H^{(1)}_{l+\frac12}(\omega)\big)^2=0\;,
\end{align}
where
\begin{align}
\mathcal P_l(\omega)
&=l^2(l+1)^2(2l+1)
+2l(l-4)(l+1)^2\omega^2-2(2l^2-2l-5)\omega^4+2\omega^6\;,\\
\mathcal Q_l(\omega)
&=2l(l-1)(l+1)^2
-(l+1)(4l-3)\omega^2+2\omega^4\;.
\end{align}
For each $l$, the half-integer Hankel functions reduce this condition to a polynomial equation of degree $2l+5$, as in the vector sector.

We solve the frequency equation numerically for several values of $l$, finding one purely imaginary root and $l+2$ pairs with opposite real parts and equal imaginary parts. This pairing follows because, after the replacement $\omega\to i\omega$, the frequency equation becomes a polynomial with real coefficients. Among these pairs, we find one with positive imaginary part for each $l$. For the remaining pairs, we henceforth focus on the roots with positive real part.

Tracking the unstable mode with positive real part to large $l$,
and restoring the frequency with respect to the original RN
time coordinate, we find, at leading order in $\epsilon$,
\begin{align}\label{largelextremallimit}
\omega_{\rm RN}Q
&=\frac{\epsilon\rho_b}{Q}
\bigg(
l+\nu\left(\frac{l}{2}\right)^{1/3}
+\frac12+\mathcal{O}(l^{-1/3})
\bigg)\;,
\qquad
\nu\simeq-0.404289+0.155561i\;.
\end{align}
This agrees with the extremal limit of \eqref{expandextremal},
with the boundary displacement identified as $\epsilon\rho_b$.
For angular momenta $500\leq l\leq800$, we checked numerically
that the frequencies approach \eqref{largelextremallimit},
with relative errors scaling as $l^{-4/3}$ for the real part
and $l^{-2/3}$ for the imaginary part, consistent with the
large-$l$ expansion.

We order the remaining roots with positive real part by
decreasing real part and track them to large $l$. At fixed
mode number, their frequencies have the same asymptotic
form as \eqref{largelextremallimit}, with $\nu$ alternating
between the two scalar branches found in Section
\ref{sec:largeLdyn}. This reproduces the scalar spectrum
obtained in the large-$l$ analysis.

As in the vector sector, the purely imaginary root is exceptional. Its large-$l$ behavior agrees with \eqref{extramodevector}, with the same coefficient $\alpha\approx0.662743$.

Subleading corrections away from the horizon or from extremality can be studied perturbatively, although the corrected master fields are not generally available in closed form.

\section{Stretched horizons near near-extremal black holes}\label{section6:nearextremallimit} 

Here we analyze linearized perturbations for stretched horizons about nearly-extremal RN. To do so we implement the double-scaling limit \eqref{doublescalingdef} by
setting $r_+=Q+\epsilon/\varrho$ and
$r=Q+\epsilon(\rho+1)/\varrho$, with the boundary
at $\rho=\varrho$. At leading order,
$M=Q+\mathcal O(\epsilon^2/(Q\varrho^2))$.  
We rescale the frequency
as $\omega\to\epsilon\omega/(Q\varrho)$, retaining
the symbol $\omega$ for the rescaled frequency. For additional details, see Appendix \ref{app:detailsnearextremal}.

\subsection{Vector perturbations}

In the vector sector we obtain the following master field equations
\begin{align}\label{eq:eomnearextnearhor}
\partial_\rho^2\phi_-^{(V)}
&+\frac{2(\rho+1)}{\rho(\rho+2)}\partial_\rho\phi_-^{(V)}
+\frac{Q^2\omega^2-l(l-1)\rho(\rho+2)}
{\rho^2(\rho+2)^2}\phi_-^{(V)}=0\;,\nonumber\\
\partial_\rho^2\phi_+^{(V)}
&+\frac{2(\rho+1)}{\rho(\rho+2)}\partial_\rho\phi_+^{(V)}
+\frac{Q^2\omega^2-(l+1)(l+2)\rho(\rho+2)}
{\rho^2(\rho+2)^2}\phi_+^{(V)}=0\;.
\end{align}
The generic solution to these differential equations is a linear combination of the associated Legendre functions of the first- and second-kind, $P^{iQ\omega}_{l\pm1}(1+\rho)$ and $Q^{iQ\omega}_{l\pm1}(1+\rho)$, respectively. 
Near the horizon, the first-kind solutions behave,
up to an overall normalization, as
\begin{align}\label{genericasylegendre}
P_{l\pm1}^{iQ\omega}(1+\rho)
\sim\rho^{-iQ\omega/2}\;,\qquad \rho\to0^+\;.
\end{align}
Meanwhile, the second-kind functions $Q_{l\pm1}^{iQ\omega}$ contain both
ingoing and outgoing contributions. The condition that perturbations propagate towards the horizon therefore selects $P_{l\pm1}^{iQ\omega}$, such that,
\begin{align}\label{solutionnearextmas}
\phi_+^{(V)}(\rho)
&=c_+P_{l+1}^{iQ\omega}(1+\rho)\;,\qquad \phi_-^{(V)}(\rho)
=c_-P_{l-1}^{iQ\omega}(1+\rho)\;,
\qquad iQ\omega\notin\mathbb N\;.
\end{align}
An exception occurs at the discrete frequencies
\begin{equation}\label{specialcaseomega}
\omega=-\frac{in}{Q}\;,\qquad n=1,2,\ldots\,,
\end{equation}
where the Legendre order is an integer. Indeed, $P_{l\pm1}^n=0$ for $n>l\pm1$, while for $n\leq l\pm1$ the generic asymptotics \eqref{genericasylegendre} no longer apply. At these exceptional frequencies, we define the ingoing
solutions by continuation from generic frequency, choosing
an overall normalization that gives a finite, nontrivial limit. We treat them separately when imposing the boundary conditions.

\vspace{2mm}

\begin{figure}[t!]
    \centering
    {\small
    \textcolor[rgb]{0,0,1}{\large$\bullet$}~simple purely imaginary mode\qquad
    \textcolor[rgb]{0,0.667,0}{\large$\bullet$}~double complex mode\qquad
    \textcolor[rgb]{1,0.5,0}{\large$\bullet$}~growing mode}\\[2mm]
    \begin{subfigure}[t]{0.4\textwidth}
        \centering
        \includegraphics[width=\linewidth]{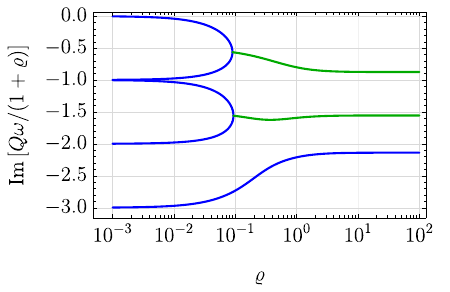}
        \caption{Vector sector}
        \label{fig:vector_interpolating}
    \end{subfigure}
    \qquad
    \begin{subfigure}[t]{0.4\textwidth}
        \centering
        \includegraphics[width=\linewidth]{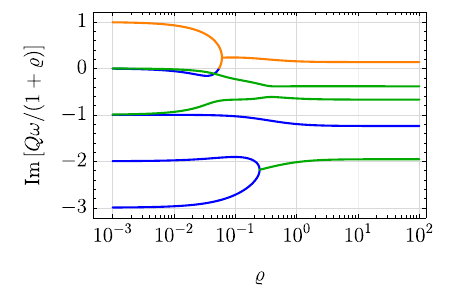}
        \caption{Scalar sector}
        \label{fig:scalar_interpolating}
    \end{subfigure}
    \caption{Numerical evolution of the modes between the Rindler ($\varrho\to0$) and extremal ($\varrho\to\infty$) limits for $l=2$. (a) Vector sector. All five modes remain stable throughout the interpolation. The shear mode and one of the branches emerging from $Q\omega=-i$ merge and form a damped pair with equal imaginary parts and opposite real parts. Similarly, the second branch emerging from $Q\omega=-i$ merges with the $Q\omega=-2i$ mode to form a second damped pair. The $Q\omega=-3i$ mode remains purely imaginary throughout and approaches the exceptional purely imaginary mode of the extremal spectrum. (b) Scalar sector. The growing soft mode and the gapless charge-diffusion mode merge and form a growing pair with equal positive imaginary parts and opposite real parts. The two sound modes remain a damped pair throughout the interpolation. Two of the three branches emerging from $Q\omega=-i$ merge to form another damped pair, while the third remains purely imaginary and approaches the exceptional mode of the extremal spectrum. Finally, the unsplit modes emerging from $Q\omega=-2i$ and $Q\omega=-3i$ merge to form a further damped pair.}
    \label{fig:merge}
\end{figure}

\noindent\textbf{Imposing boundary conditions.}
We impose boundary conditions at $\rho=\varrho$, with $\varrho$ related to $KQ$ through \eqref{eq:Knearnear}. For $iQ\omega\notin\mathbb N$, the gauge-field Dirichlet condition gives
\begin{align}\label{constantsdoub}
(l-1)c_-P_{l-1}^{iQ\omega}(1+\varrho)
=2c_+P_{l+1}^{iQ\omega}(1+\varrho)\;.
\end{align}
The conformal boundary condition \eqref{eq:vecbcmast1} yields
\begin{align}
&c_-(l+2)\left[
l(1+\varrho)P_{l-1}^{iQ\omega}(1+\varrho)
-(l-iQ\omega)P_l^{iQ\omega}(1+\varrho)
\right]\nonumber\\
&\quad+2c_+\left[
(l+2)(1+\varrho)P_{l+1}^{iQ\omega}(1+\varrho)
-(l+2-iQ\omega)P_{l+2}^{iQ\omega}(1+\varrho)
\right]=0\;.
\end{align}
Eliminating $c_+$ and using the associated Legendre recurrence relations, we obtain
\begin{align}\label{eqdoublescalingratio}
\frac{(l+2)(l-1+iQ\omega)}{R_{l-1}}
-(l-1)\left[
(2l+3)(1+\varrho)
-\frac{l+1+iQ\omega}{R_{l+1}}
\right]=0\;,
\end{align}
where we introduced the ratio
\begin{align}
R_n\equiv
\frac{P_n^{iQ\omega}(1+\varrho)}
{P_{n-1}^{iQ\omega}(1+\varrho)}\;.
\end{align}
For fixed $l$, Eq. \eqref{eqdoublescalingratio} is a rational equation in $\omega$ whose numerator has degree $2l+1$. We study its spectrum analytically in the limits $\varrho\to0$ ($KQ\to\infty$) and $\varrho\to\infty$ ($KQ\to1^+$), and numerically at intermediate $\varrho$. We present the numerical results in Figure \ref{fig:merge}.

\vspace{2mm}

\noindent\textbf{The $\varrho\to0$ limit.}
As $\varrho\to0^+$, the boundary approaches both the RN horizon and the Rindler-like horizon of \eqref{rindlerads2}. For $\omega\sim\varrho$, we have
$R_n=1+n\varrho+\mathcal{O}(\varrho^2)$, and \eqref{eqdoublescalingratio} gives a  gapless shear mode,
\begin{align}
\omega=-\frac{i(l(l+1)-2)}{Q}\varrho
+\mathcal{O}(\varrho^2)\;.
\end{align}
In terms of the original RN time coordinate, the
corresponding frequency is
\beq
\omega_{\rm RN}Q
=-\frac{i\epsilon}{Q}(l(l+1)-2)
+\mathcal O\left(\frac{\epsilon\varrho}{Q}\right)\;.
\eeq

In addition, there are $2l$ dissipative QNM-like modes,
\begin{align}
\omega_n=-\frac{in}{Q}
+\varrho^n\delta\omega_n+o(\varrho^n)\;,
\qquad n=1,\ldots,l+1\;.
\end{align}
For $1\leq n\leq l-1$, the correction $\delta\omega_n$ satisfies a quadratic equation, yielding two modes for each $n$. For $n=l,l+1$, it satisfies a linear equation, yielding one mode each.  At small but nonzero $\varrho$, the QNM-like frequencies are shifted away from the exceptional values \eqref{specialcaseomega}, justifying the generic Legendre solutions. The strict $\varrho=0$ limit is subtler, since the rational frequency equation becomes singular at these values.

Together, these branches account for all $2l+1$ modes. We have confirmed all of these modes numerically.

\noindent\textbf{The $\varrho\to\infty$ limit.}
In the opposite limit $\varrho\to\infty$, the conformal boundary approaches the asymptotic boundary of AdS$_2$ within the near-horizon region. There are no $\varrho$-independent frequencies. Instead, we set $\omega=\varrho\omega_0$, such that
the frequency with respect to the original RN time
coordinate becomes $\omega_{\rm RN}=\epsilon\omega_0/Q$,
in agreement with the extremal frequency rescaling
of Section \ref{sec:lindynextbhs}. The resulting frequency condition reduces to a polynomial
of degree $2l+1$, which coincides, up to a nonzero overall
factor, with the extremal vector equation of
Section \ref{subsection:vectorextremal}, with its
dimensionless frequency identified as $Q\omega_0$.
Thus, we recover the same spectrum, including its
large-$l$ behavior. This matching follows directly
from the Legendre-to-Hankel limit: with this scaling,
the associated Legendre functions reduce, up to
normalization factors, to Hankel functions as
$\varrho\to\infty$ (see
Appendix \ref{app:detailsnearextremal}).

Finally, for fixed $n\in\mathbb N$, the exact exceptional
frequencies $\omega=-in/Q$ are not allowed in either
the $\varrho\to0^+$ or $\varrho\to\infty$ limit.

\subsection{Scalar perturbations}
Here the resulting leading-order equations coincide with the vector equations \eqref{eq:eomnearextnearhor}, and hence admit the same associated Legendre solutions \eqref{solutionnearextmas}. The ingoing prescription, including the treatment of exceptional frequencies,
also carries over.

\noindent\textbf{Imposing boundary conditions.}
We first consider $iQ\omega\notin\mathbb N$. The Dirichlet gauge-field condition determines $c_+$ in terms of $c_-$. Substituting into the conformal boundary condition \eqref{eq:delKbc} and using Legendre recurrence relations yields
\begin{align}\label{eqscaalrne}
A+R_{l+1}R_l B+R_{l+1}^2R_l^2 C=0\;,
\qquad
R_n\equiv
\frac{P_n^{iQ\omega}(1+\varrho)}
{P_{n-1}^{iQ\omega}(1+\varrho)}\;.
\end{align}
The coefficients $A$, $B$, and $C$ depend on $l$, $\omega$, and $\varrho$, and are given explicitly in Appendix \ref{app:detailsnearextremal}. For fixed $l$, this condition reduces to a polynomial equation of degree $2l+5$ with $\varrho$-dependent coefficients. As in the vector sector, we study the limits $\varrho\to0$ and $\varrho\to\infty$ analytically, and intermediate values numerically. We present the numerical results in Figure \ref{fig:merge}.

\noindent\textbf{The $\varrho\to 0$ limit.} In this limit, we find three gapless modes.
Two of them correspond to sound modes,
\begin{align}
\omega_\pm
=\pm\frac{\sqrt{l(l+1)\varrho}}{Q}
-\frac{i\,(l(l+1)-2)}{2Q}\varrho
+O(\varrho^{3/2})\;,
\end{align}
while the third is a diffusive mode,
\begin{align}
\omega=-\frac{i\,l(l+1)}{Q}\varrho
+O(\varrho^2)\;.
\end{align}
This is precisely the electromagnetic diffusion mode \eqref{chargediffusion} found in the Rindler analysis of Section~\ref{section5:nonextremalRindler}, now with the additional near-extremal limit $M\to Q$.

We also find a growing mode,
\begin{align}
\omega=\frac{i}{Q}
-\frac{i\,l(l+1)}{Q}\varrho
+O(\varrho^2)\;,
\end{align}
which corresponds to the growing soft mode \eqref{plusimode} in the Rindler limit .

There are also $2l+1$ dissipative modes,
\begin{align}
\omega_n=-\frac{in}{Q}
+\varrho^n\delta\omega_n+o(\varrho^n)\;,
\qquad n=1,\ldots,l+1\;.
\end{align}
For $n=1$, the correction $\delta\omega_1$ satisfies a cubic
equation, yielding three branches. This sector may be understood
in the Rindler limit as the mixing of the two decaying gravitational
soft modes with an electromagnetic branch. For $2\leq n\leq l-1$, the correction $\delta\omega_n$
satisfies a quadratic equation, yielding two modes for each $n$,
while for $n=l,l+1$ it satisfies a linear equation, yielding one mode each.

Together, these branches account for all $2l+5$ modes.
We have confirmed all of these modes numerically.

\noindent\textbf{The $\varrho\to\infty$ limit.} In this limit, the allowed frequencies scale as $\omega\sim\varrho$. Setting
$\omega=\varrho\omega_0$, the frequency with respect
to the original RN time coordinate becomes $\epsilon\omega_0/Q$, in agreement with the extremal
frequency rescaling of Section \ref{sec:lindynextbhs}. The leading frequency equation becomes a polynomial of degree
$2l+5$, equivalent, up to a nonzero overall factor, to that of
the extremal scalar sector in Section
\ref{subsection:extremalscalar}, with its dimensionless frequency
identified with $Q\omega_0$. This matching follows directly from the Legendre-to-Hankel limit derived in Appendix \ref{app:detailsnearextremal}. 
Thus, the full scalar spectrum, including its unstable modes, matches the extremal result.

Finally, for fixed $n\in\mathbb N$, the exact exceptional
frequencies $\omega=-in/Q$ do not satisfy the boundary
conditions in either the $\varrho\to0^+$ or
$\varrho\to\infty$ limit, as in the vector sector.

\begin{center}
\pgfornament[height=5pt, color=black]{83}
\end{center}
\vspace{5pt} 

We have characterised the linearized spectrum of Reissner--Nordstr\"om
outer patches with conformal boundary conditions, exploring different
orderings of the stretched-horizon, near-extremal and large-angular-momentum
limits. The possibility of having a well-defined stretched-horizon limit is an advantage of the CBC problem, as compared to the Dirichlet
condition on the metric, that severely constrain the boundary dynamics~\cite{Anninos:2025zgr}.
Coupling to the Maxwell field introduces additional modes whose behavior
depends on how the limits are taken. 

The $l^{1/3}$ instability is suppressed in the Rindler regime, but persists in the extremal throat and in the near-extremal double
scaling at fixed $KQ$. The growth disappears at the outer photon
sphere, where the boundary is umbilic, see Appendix~\ref{app:umbilicbc}.

RN also admits moving spherical umbilic boundaries~\cite{CederbaumGalloway2021},
whose radius $R(\tau)$ as a function of the proper time $\tau$ follows, 
\begin{equation} \label{eq: umbilic discussion}
    \left(\frac{dR(\tau)}{d\tau}\right)^2=K^2R^2(\tau)/9-f(R(\tau)) \,.
\end{equation}
This equation is just the $E=0$ case of \eqref{eq:l0firstintegral}, for which the boundary remains exactly umbilic throughout its evolution. At fixed $M$, $Q$ and the photon-sphere value of $K$, these
trajectories are exact nonlinear continuations of the pure growing
and decaying $l=0$ modes, see Section~\ref{locallydiffeomodes}. As their minimum radius is taken to infinity, the rescaled
induced metric approaches that of $\mathrm{dS}_3$, making these
walls the RN analogues of the umbilic boundaries in
Minkowski space ~\cite{Anninos:2026bmd}.
The vanishing of $\bar T_{mn}$ removes the linear variation of
$T_{mn}T^{mn}$ in \eqref{eq:consteqnpuregravmainMW}, motivating further studies of stability around these moving boundaries.

Finally, a finite conformal boundary can enclose an inner patch
$\mathfrak r<r<r_-$. Euclidean analyses find inner patches with
positive specific heat both at fixed charge and at fixed
potential~\cite{Galante:2025tnt,Banihashemi:2025qqi}.
The full inner static region admits growing scalar-type
perturbations with boundary conditions at the
singularity~\cite{DottiGleiser2010}. Whether such an instability
survives with a finite conformal wall, particularly on the branches
with positive specific heat, is an open question. The near-extremal limit has proven fruitful for studying quantum aspects of black holes, see, for instance, \cite{Iliesiu:2020qvm,Turiaci:2023wrh}. Whether it can also shed light on the putative microscopic structure of conformal boundaries remains an open question. 

\noindent\section*{Acknowledgments}

We are grateful to Dionysios Anninos, Ra\'ul Arias, Roberto Emparan, and Chawakorn Maneerat for useful discussions. S.G. thanks all organizers and participants of the \href{https://www.ggi.infn.it/showevent.pl?id=543}{Pathways to Quantum Black Holes workshop} at the Galileo Galilei Institute for Theoretical Physics for stimulating discussions, and the University of Barcelona for its hospitality during part of this work.

The work of D.A.G. is funded in part by UKRI Stephen Hawking Fellowship EP/W005530/1 ``Quantum Emergence of an Expanding Universe'' and further supported by STFC consolidated grant ST/X000753/1.
S.G. is funded by a Royal Society Newton International Fellowship NIF/R1/241888. While this work was under completion A.S. was funded by the Royal Society under the grant “Concrete Calculables in Quantum de Sitter” and  further supported by the STFC consolidated grant ST/X000753/1. The Center of Gravity is a Center of Excellence funded by the Danish National Research Foundation under grant no. DNRF184.

We made use of Claude Code and ChatGPT to aid with numerical investigations, checking analytics, and manuscript preparation.

\appendix

\section{Boundary quantities and dynamics} \label{app:LYdynamics}
Here we derive various boundary quantities and the equation of motion for the Weyl factor in Einstein gravity minimally coupled to arbitrary matter. Our derivation involves recasting the Hamiltonian constraint leading to the  Lichnerowicz-York equation \cite{York:1972sj,Choquet-Bruhat:2009xil} adapted to a codimension-1 timelike boundary.

\subsection{Boundary geometry and conformal stress-tensor density}

\textbf{Geometric set-up.} Analogous to the ADM formulation, we imagine radially foliating a $(d+1)$-dimensional Lorentzian spacetime $\mathcal{M}$ with codimension-1 timelike hypersurfaces $\Gamma_{r}$ by introducing a global radial function $r(x)$, where $x^{\mu}$ ($\mu=0,1,...,d$) are coordinates on $\mathcal{M}$. We denote the conformal boundary $\Gamma_{\mathfrak{r}}$ simply by $\Gamma$. Coordinates on the hypersurfaces $\Gamma_{r}$ are denoted by $y^{m}(x^{\mu})$ ($m=0,...,d-1$). Together, $r$ and $y^{m}$ comprise a new coordinate system on $\mathcal{M}$, with coordinate basis vectors $r^{\mu}=\frac{\partial x^{\mu}}{\partial r}$ and $e^{\mu}_{m}=\frac{\partial x^{\mu}}{\partial y^{m}}$. The bulk metric on $\mathcal{M}$ is denoted by $g_{\mu\nu}$ while the induced metric on $\Gamma$ is 
\beq h_{\mu\nu}=g_{\mu\nu}-n_{\mu}n_{\nu}\;,\eeq
with $n^{\mu}$ being the spacelike unit normal to $\Gamma$, satisfying $g_{\mu\nu}n^{\mu}n^{\nu}=+1$. It is orthogonal to $e^{\mu}_{m}$, and $n^{\mu}h_{\mu\nu}=n^{\nu}h_{\mu\nu}=0$. Projecting onto the hypersurface, the induced metric on $\Gamma$ is alternatively denoted by $g_{mn}\equiv e^{\mu}_{m}e^{\nu}_{n}h_{\mu\nu}=e^{\mu}_{m}e^{\nu}_{n}g_{\mu\nu}$, and the extrinsic curvature is $K_{mn}=e^{\mu}_{m}e^{\nu}_{n}\nabla_{\mu}n_{\nu}$.

Let us also decompose the Maxwell field strength and stress-tensor into tangential and normal contributions to the timelike hypersurface. Using $\delta^{\mu}_{\nu}=h^{\mu}_{\nu}+n^{\mu}n_{\nu}$, then
\beq
\begin{split} 
\mathcal{F}_{\mu\nu}&=(h^{\alpha}_{\mu}+n^{\alpha}n_{\mu})(h^{\beta}_{\nu}+n^{\beta}n_{\nu})\mathcal{F}_{\alpha\beta}=h^{\alpha}_{\mu}h^{\beta}_{\nu}\mathcal{F}_{\alpha\beta}+n^{\alpha}n_{\nu}\mathcal{F}_{\mu\alpha}+n^{\alpha}n_{\mu}\mathcal{F}_{\alpha\nu}\\
&\equiv f_{\mu\nu}-n_{\mu}j_{\nu}+n_{\nu}j_{\mu}\;,
\end{split}
\eeq
where we defined the tangential field strength $f_{\mu\nu}$ and current $j_{\mu}$ tangent to the boundary $\Gamma$, 
\beq \label{deftancurrent} 
f_{\mu\nu}\equiv h^{\alpha}_{\mu}h^{\beta}_{\nu}\mathcal{F}_{\alpha\beta}\;,\quad j_{\mu}\equiv -n^{\beta}\mathcal{F}_{\beta\mu}\;.\eeq
Evidently $n^{\mu}j_{\mu}=0$ and $n^{\mu}f_{\mu\nu}=n^{\nu}f_{\mu\nu}=0$. It is then straightforward to write the normal-normal contraction of the Maxwell stress-tensor (with $\mu_{0}=(16\pi G_{N})^{-1}$) as
\beq
\begin{split} 
T_{\mu\nu}^{\text{Max}}n^{\mu}n^{\nu}&=\left(\mathcal{F}^{\alpha}_{\;\mu}\mathcal{F}_{\alpha\nu}-\frac{1}{4}g_{\mu\nu}\mathcal{F}_{\alpha\beta}\mathcal{F}^{\alpha\beta}\right)n^{\mu}n^{\nu}=\frac{1}{2}j_{\mu}j^{\mu}-\frac{1}{4}f_{\mu\nu}f^{\mu\nu}\;,
\label{eq:Maxstresstensnunu}
\end{split}
\eeq
where we used $\mathcal{F}_{\mu\nu}\mathcal{F}^{\mu\nu}=f_{\mu\nu}f^{\mu\nu}+2j_{\mu}j^{\mu}$. 

Since the quantities $f_{\mu\nu}$ and $j_{\mu}$ are purely boundary tensors, we can simply replace the bulk indices for boundary indices. In the following, we use that $ds^{2}|_{\Gamma}=g_{mn}dx^{m}dx^{n}=e^{2\bomega}[g]_{mn}dx^{m}dx^{n}$ for conformal metric $[g]_{mn}$, in order to write explicitly the Weyl dependence. For example, it is easy to see that $n_{\mu}=e^{\bomega}[n]_{\mu}$ and $n^{\mu}=e^{-\bomega}[n]^{\mu}$, where the quantities in brackets are defined as invariant under Weyl transformations. Since $\mathcal{F}_{\alpha\beta}$ is invariant under Weyl transformations, it follows that $j_{m}=e^{-\bomega}[j]_{m}$ and $j^{m}=e^{-3\bomega}[j]^{m}$, where $[j]^{m}\equiv -[n]_{\mu}[g]^{\mu \alpha} [g]^{m \beta}\mathcal{F}_{\alpha\beta}$, namely the indices are raised with the conformal metric. Also, $f_{\mu\nu}$ is invariant under the Weyl transformations (such that $f_{\mu\nu}=[f]_{\mu\nu}$).\footnote{Here $j_{m}=e^{\mu}_{m}j_{\mu}$ and $f_{mn}=e^{\mu}_{m}e^{\nu}_{n}f_{\mu\nu}$.} Hence,
\beq T_{\mu\nu}^{\text{Max}}n^{\mu}n^{\nu}=\frac{1}{2}j_{m}j^{m}-\frac{1}{4}f_{mn}f^{mn}=e^{-4\bomega}\left(\frac{1}{2}[j]_{m}[j]^m-\frac{1}{4}[f]_{mn}[f]^{mn}\right)\;,\label{eq:Tmaxnunu}\eeq
where we used $f^{mn}=e^{-4\omega}[g]^{mp}[g]^{nq}[f]_{pq}$.

\textbf{Conformal stress-tensor density.} Consider $(d+1)$-dimensional Einstein gravity with a cosmological constant $\Lambda$, minimally coupled to matter, 
\beq I=\frac{1}{16\pi G_{N}}\int_{\mathcal{M}}d^{d+1}x\sqrt{-\text{det}g_{\mu\nu}}(R-2\Lambda)+\frac{\Theta}{8\pi G_{N}}\int_{\Gamma}d^{d}y\sqrt{-\text{det}g_{mn}}K+I_{\text{mat}}\;,\eeq
where $\Gamma$ denotes the timelike boundary of manifold $\mathcal{M}$, $g_{mn}$ the induced metric on $\Gamma$, and $\Theta=\frac{1}{d}$ when the boundary geometry obeys conformal boundary conditions. An on-shell variation of the action yields (see Appendix A of \cite{Galante:2025tnt})
\begin{align} \label{eq:varIapp}
\hspace{-5mm}\delta I&=\frac{1}{16\pi G_{N}}\int_{\Gamma}d^{d}y\sqrt{-\text{det}g_{mn}}(K_{mn}-g_{mn}K)\delta g^{mn}+\frac{(\Theta-1)}{8\pi G_{N}}\delta\left(\int_{\Gamma}d^{d}y\sqrt{-\text{det}g_{mn}}K\right)+\delta I_{\text{mat}}^{\Gamma}\nonumber\\
&=\frac{1}{16\pi G_{N}}\int_{\Gamma}d^{d}y\sqrt{-\text{det}g_{mn}}\left(K_{mn}-\Theta g_{mn}K\right)\delta g^{mn}+\delta I_{\text{mat}}^{\Gamma}\;,
\end{align}
where $\delta I_{\text{mat}}^{\Gamma}$ is a potential boundary term arising from varying the matter action. For example, assuming the matter contribution is Maxwell, and imposing Dirichlet boundary conditions on the gauge field, then the following variation vanishes\footnote{If we included the boundary term $I_{A}$ (\ref{eq:bdryactIA}) in the full action, then the $\delta I_{\text{mat}}^{\Gamma}$ would be replaced for 
$$\delta I_{\text{Max}}^{\Gamma}+\delta I_{A}=\frac{1}{16\pi G_{N}\mu_{0}}\int_{\Gamma}d^{d}y\delta(\sqrt{-\text{det}g_{mn}}n_{\alpha}\mathcal{F}^{\alpha\beta})A_{\beta}\;.$$}
\beq \delta I_{\text{Max}}^{\Gamma}=-\frac{1}{16\pi G_{N}\mu_{0}}\int_{\Gamma}d^{d}y\sqrt{-\text{det}g_{mn}}n_{\alpha}\mathcal{F}^{\alpha\beta}\delta A_{\beta}=\frac{1}{16\pi G_{N}\mu_{0}}\int_{\Gamma}d^{d}y\sqrt{-\text{det}g_{mn}}j^{m}\delta A_{m}\;.\label{eq:bdrymaxterm}\eeq
To arrive to the second line in (\ref{eq:varIapp}) we used $\delta K|_{\Gamma}=0$ for conformal boundary conditions. Also, note that, since for the $\Theta=\frac{1}{d}$, the bracket is traceless, it only couples to the traceless variation of the metric, which is the variation of the metric $\hat{g}_{mn}=(\text{det} g_{mn})^{1/d}g_{mn}$.

Assuming the matter action does not contain any contribution with $\delta g^{mn}$ (as is the case for Maxwell), we can define a boundary stress-tensor as the on-shell variation with respect to the boundary induced metric,
\beq T_{mn}^{\text{bdry}}\equiv -\frac{2}{\sqrt{-\text{det}g_{mn}}}\frac{\delta I}{\delta g^{mn}}=-\frac{1}{8\pi G_{N}}\left(K_{mn}-\frac{1}{d}g_{mn}K\right)\;.\eeq
To arrive at the CBC boundary stress-tensor in the main text, we exchange the induced metric $g_{mn}$ for the conformal metric $[g]_{mn}$.
Consequently, $T^{\text{bdry}}_{mn}\equiv -\frac{2e^{-(d-2)\bomega}}{\sqrt{-\text{det}[g]_{mn}}}\frac{\delta I}{\delta [g]^{mn}}$, and we introduce
\beq T^{\text{CBC}}_{mn}\equiv -\frac{2}{\sqrt{-\text{det}[g]_{mn}}}\frac{\delta I}{\delta [g]^{mn}}=e^{(d-2)\bomega}T^{\text{bdry}}_{mn}=-\frac{e^{(d-2)\bomega}}{8\pi G_{N}}\left(K_{mn}-\frac{1}{d}g_{mn}K\right)\;.\label{eq:cbcstresstensden}\eeq
Similarly, from the variation (\ref{eq:bdrymaxterm}) we define
\beq j^{m}\equiv \frac{1}{\sqrt{-\text{det}g_{mn}}}\frac{\delta I^{\Gamma}_{\text{Max}}}{\delta A_{m}}=\frac{e^{-d\bomega}}{\sqrt{-\text{det}[g]_{mn}}}\frac{\delta I^{\Gamma}_{\text{Max}}}{\delta A_{m}}\equiv e^{-d\bomega}[j]^{m}\;,\label{eq:defjtake2}\eeq
using $16\pi G_{\text{N}}\mu_{0}=1$. Here the bracketed current $[j]$, defined variationally, should be distinguished, for general $d$, from the bracketed current introduced in \eqref{eq:Tmaxnunu}, where the brackets denote the quantity obtained by factoring out the Weyl dependence. Comparing the two definitions, $[j]^m_{\rm var}=e^{(d-3)\omega}[j]^m_{\rm geom}$, so they coincide for $d=3$. This is the case relevant to the main text and the reason why we do not introduce separate notation for the two currents.

\subsection{Hamiltonian and momentum constraints}

\textbf{Hamiltonian constraint.} The Hamiltonian constraint for Einstein gravity minimally coupled to matter along a codimension-1 timelike boundary $\Gamma$ is
\beq
\begin{split} 
-\frac{1}{2}(R^{(d)}-K^{2}+K_{mn}^{2})&=G_{\mu\nu}n^{\mu}n^{\nu}=(8\pi GT_{\mu\nu}^{\text{mat}}-\Lambda g_{\mu\nu})n^{\mu}n^{\nu}\;,
\end{split}
\label{eq:Hamconst}\eeq
where $R^{(d)}$ is the Ricci scalar associated with  $g_{mn}$ and $G_{\mu\nu}$ is the Einstein tensor.
In the second equality we applied Einstein's equations for generic background matter stress-tensor $T_{\mu\nu}^{\text{mat}}$.

Express the induced metric as $g_{mn}=e^{2\bomega}[g]_{mn}$, for conformal representative $[g]_{mn}$. The Ricci scalar $R^{(d)}(g_{mn})$ is then (via the usual conformal transformation rule)
\beq R(g)=e^{-2\bomega}\left[R([g])-2(d-1)\mathcal{D}_{m}\mathcal{D}^{m}\bomega-(d-2)(d-1)\mathcal{D}_{m}\bomega\mathcal{D}^{m}\bomega\right]\;,\label{eq:Ricciconf}\eeq
where we have dropped the superscript on $R$, and $\mathcal{D}_{m}$ is the covariant derivative with respect to $[g]_{mn}$ and all the boundary indices are raised using $[g]_{mn}$.

Further, recall the conformal stress-tensor (\ref{eq:cbcstresstensden}) such that 
\beq T^{\text{CBC}}_{mn}T^{\text{CBC}}_{pq}g^{pm}g^{qn}=\frac{e^{2(d-2)\bomega}}{(8\pi G_{N})^{2}}\left(K_{mn}K^{mn}-\frac{1}{d}K^{2}\right)\;.\eeq
Rearranging, 
\beq K_{mn}K^{mn}=(8\pi G_{N})^{2}(T^{\text{CBC}}_{mn})^{2}e^{-2d\bomega}+\frac{1}{d}K^{2}\;,\label{eq:Kmnsqapp}\eeq
where we denoted $(T^{\text{CBC}}_{mn})^{2}\equiv T^{\text{CBC}}_{mn}T_{pq}^{\text{CBC}}[g]^{pm}[g]^{qn}$.
Substituting the Ricci scalar (\ref{eq:Ricciconf}) and (\ref{eq:Kmnsqapp}) into the constraint (\ref{eq:Hamconst}) gives
\beq
\begin{split}
-16\pi G_{N}T_{\mu\nu}^{\text{mat}}n^{\mu}n^{\nu}&=e^{-2\bomega}R([g])-2(d-1)e^{-2\bomega}(\mathcal{D}^{m}\mathcal{D}_{m}\bomega)-(d-2)(d-1)e^{-2\bomega}(\mathcal{D}_{m}\bomega)^{2}\\
&+(8\pi G_{N})^{2}(T^{\text{CBC}}_{mn})^{2}e^{-2d\bomega}-\frac{(d-1)}{d}K^{2}-2\Lambda\;.
\end{split}
\eeq
For clarity, we emphasize that the boundary indices on the right-hand side of the equation are raised using the conformal metric $[g]_{mn}$. The conformal stress-tensor, as well as $K$, are not Weyl invariant, and are computed with respect to the full boundary metric $g_{mn}$. The indices inside the combination $(T^{\text{CBC}}_{mn})^2$ are raised with $[g]_{mn}$, as explained.

Dividing through by $-2(d-1)e^{-2\bomega}$ yields 
\beq
\begin{split} 
\frac{8\pi G_{N}}{(d-1)}e^{2\bomega}T_{\mu\nu}^{\text{mat}}n^{\mu}n^{\nu}&=\mathcal{D}^{m}\mathcal{D}_{m}\bomega+\frac{(d-2)}{2}(\mathcal{D}_{m}\bomega)^{2}-\frac{R([g])}{2(d-1)}\\
&-\frac{(8\pi G_{\text{N}})^{2}}{2(d-1)}(T^{\text{CBC}}_{mn})^{2}e^{-2(d-1)\bomega}+\frac{e^{2\bomega}}{2d}\left(K^{2}+\frac{2d\Lambda}{(d-1)}\right)\;.
\end{split}
\label{eq:consteqnpuregrav}\eeq
The Hamiltonian constraint cast this way is the  Lichnerowicz-York equation \cite{York:1972sj,Choquet-Bruhat:2009xil} adapted to the timelike boundary (opposed to a codimension-1 spacelike hypersurface). Specifying boundary data and the conformal stress-tensor, this equation characterizes the dynamics of the Weyl factor $\bomega$. When the background to be sourced by the Maxwell stress-tensor and using (\ref{eq:Tmaxnunu}), we may cast the Hamiltonian constraint for Einstein-Maxwell entirely in terms of boundary quantities, yielding 
\begin{align} \label{eq:consteqnpuregravmain}
&\mathcal{D}^{m}\mathcal{D}_{m}\bomega+\frac{(d-2)}{2}\mathcal{D}_{m}\bomega \mathcal{D}^{m}\bomega -\frac{R^{(\Gamma)}}{2(d-1)}-\frac{(8\pi G_{\text{N}})^{2}}{2(d-1)}T_{mn}^{2}e^{-2(d-1)\bomega}\nonumber\\
&+\frac{e^{2\bomega}}{2d}\left(K^{2}+\frac{2d\Lambda}{(d-1)}\right)=\frac{8\pi G_{N}}{(d-1)}e^{2\bomega}T_{\mu\nu}^{\text{mat}}n^{\mu}n^{\nu}\;,
\end{align}

\textbf{Momentum constraint.} To derive the momentum constraint, first recall how the covariant derivative acting on an arbitrary 2-tensor $T_{mn}$ behaves under a conformal transformation
\beq 
\begin{split}
D_{m}T^{m}_{\;n}&=\partial_{m}T^{m}_{\;n}+\Gamma^{m}_{\;mq}T^{q}_{\;n}-\Gamma^{q}_{\;mn}T^{m}_{\;q}=\mathcal{D}_{m}T^{m}_{\;n}+\delta \Gamma^{m}_{\;mq}T^{q}_{\;n}-\delta\Gamma^{q}_{\;mn}T^{m}_{\;q}\\
&=\mathcal{D}_{m}T^{m}_{\;n}+dT^{q}_{\;n}(\partial_{q}\bomega)-\left(T^{m}_{\;m}\partial_{n}\bomega+T^{q}_{\;n}\partial_{q}\bomega-[g]_{mn}[g]^{qd}(\partial_{d}\bomega)T^{m}_{\;q}\right)\;,
\end{split}
\eeq
where $D_{m}$ is the covariant derivative compatible with metric $g_{mn}$ on the $d$-dimensional hypersurface and $T^m_n=g^{mp}T_{pn}$. To arrive to the second equality we used that for $g_{mn}=e^{2\bomega}[g]_{mn}$, the Christoffel symbol transforms as $\Gamma^{c}_{\;ab}(g)=[\Gamma]^{c}_{\;ab}([g])+\delta\Gamma^{c}_{\;ab}$, with $\delta\Gamma^{c}_{\;ab}\equiv\delta^{c}_{a}\partial_{b}\bomega+\delta^{c}_{b}\partial_{a}\bomega-[g]_{ab}[g]^{cd}\partial_{d}\bomega$. If we now take $T_{mn}$ to be symmetric and traceless, we arrive at
\beq D_{m}T^{m}_{\;n}=\mathcal{D}_{m}T^{m}_{\;n}+dT^{q}_{n}(\partial_{q}\bomega)\;.\label{eq:derivid1}\eeq

 Further,
\beq \mathcal{D}_{m}(T^{m}_{\;n})^{\text{bdry}}=\mathcal{D}_{m}(e^{-d\bomega}[g]^{mp}T_{pn}^{\text{CBC}})=e^{-d\bomega}(\mathcal{D}_{m}([g]^{mp}T_{pn}^{\text{CBC}})-d [g]^{mp}T_{pn}^{\text{CBC}}\partial_{m}\bomega)\;,\eeq
where we used the relation between the boundary stress-tensor and conformal stress-tensor density (\ref{eq:cbcstresstensden}), $T^{\text{bdry}}_{mn}=e^{-(d-2)\bomega}T^{\text{CBC}}_{mn}$. Combined with (\ref{eq:derivid1}), we find
\beq D_{m}(T^{m}_{\;n})^{\text{bdry}}=e^{-d\bomega}\mathcal{D}_{m}([g]^{mp}T_{pn}^{\text{CBC}})\equiv e^{-d\bomega}\mathcal{D}^m T_{mn}^{\text{CBC}}\;,\label{eq:CBCandbdrycovd}\eeq
where we emphasize that in the last term the boundary index is raised with $[g]_{mn}$.

Let us now turn to the momentum constraint. Along a codimension-1 timelike boundary $\Gamma$ with induced metric $g_{mn}$ and extrinsic curvature $K_{mn}$, we have
\beq D^{m}(K_{mn}-Kg_{mn})=8\pi G_{\text{N}}T^{\text{mat}}_{\mu\nu}n^{\mu}h^{\nu}_{n}\;.\eeq
Using this, notice
\beq 
\begin{split}
 D^{m}T_{mn}^{\text{bdry}}=-\frac{1}{8\pi G_{\text{N}}}D^{m}(K_{mn}-\frac{1}{d}g_{mn}K)=-\frac{(d-1)}{8\pi G_{\text{N}}d}g_{mn}D^{m}K-T_{\mu\nu}^{\text{mat}}n^{\mu}h^{\nu}_{n}\;.   
\end{split}
\eeq
Applying the identity (\ref{eq:CBCandbdrycovd}) then yields 
\beq \mathcal{D}^{m}T_{mn}^{\text{CBC}}=-\frac{(d-1)}{8\pi G_{\text{N}}d}e^{d\bomega}\mathcal{D}_{n}K-e^{d\bomega}T_{\mu\nu}^{\text{mat}}n^{\mu}h^{\nu}_{n}\;,\eeq
where we used $D_{n}K=\mathcal{D}_{n}K$. 
Restricting to (3+1)-dimensional Einstein-Maxwell, note
\begin{align}
   T_{\mu\nu}^{\text{Max}}n^{\mu}h^{\nu}_n&=n^{\mu}\mathcal{F}^{\alpha}_{\;\mu}\mathcal{F}_{\alpha\nu}h^{\nu}_n-\frac{1}{4}g_{\mu\nu}\mathcal{F}_{\alpha\beta}\mathcal{F}^{\alpha\beta} n^{\mu}h^{\nu}_n=j^{\alpha} \mathcal{F}_{\alpha\nu}h^{\nu}_n=j^{\alpha}f_{\alpha\nu}h^{\nu}_n= j^m f_{mn}\;,
\end{align}
such that
\begin{align}\label{finalformmomentum}
    \mathcal{D}^m T^{\text{CBC}}_{mn}&=-\frac{e^{3\bomega}}{12\pi G_N}\mathcal{D}_n K- [j]^m [f]_{mn}\;.
\end{align}

\vspace{2mm}

\textbf{Current conservation.} Consider the (bulk) covariant divergence of the current $j^{\mu}$,
\beq \nabla_{\mu}j^{\mu}=\nabla_{\mu}(h^{\mu}_{\nu}j^{\nu})=-Kn_{\nu}j^{\nu}-n^{\mu}j^{\nu}(\nabla_{\mu}n_{\nu})+h^{\mu}_{\;\nu}\nabla_{\mu}j^{\nu}=-n^{\mu}j^{\nu}(\nabla_{\mu}n_{\nu})+D_{m}j^{m}\;,\label{eq:covdjmu}\eeq
where we used $\nabla_{\mu}h^{\mu}_{\nu}=-\nabla_{\mu}(n^{\mu}n_{\nu})=-Kn_{\nu}-n^{\mu}\nabla_{\mu}n_{\nu}$, and $n_{\mu}j^{\mu}=0$. Further, from Maxwell's equations we have
\beq
\begin{split}
0&=n_{\nu}\nabla_{\mu}\mathcal{F}^{\mu\nu}=\nabla_{\mu}(n_{\nu}\mathcal{F}^{\mu\nu})-\mathcal{F}^{\mu\nu}\nabla_{\mu}n_{\nu}\\
&=\nabla_{\mu}j^{\mu}-\mathcal{F}^{\mu\nu}\nabla_{\mu}n_{\nu}\\
&=\nabla_{\mu}j^{\mu}-(\nabla_{\mu}n_{\nu})f^{\mu\nu}+n^{\mu}(\nabla_{\mu}n_{\nu})j^{\nu}\;,
\end{split}
\eeq
where to arrive to the last line we used $\mathcal{F}^{\mu\nu}=f^{\mu\nu}-n^{\nu}j^{\nu}+n^{\nu}j^{\mu}$, and $n^{\nu}\nabla_{\mu}n_{\nu}=0$. Combining with (\ref{eq:covdjmu}), we find
\beq D_{m}j^{m}=(\nabla_{\mu}n_{\nu})f^{\mu\nu}=0\;,\eeq
where we evaluated the right-hand side using $f^{\mu\nu}=h^{\mu}_{\alpha}h^{\nu}_{\beta}f^{\alpha\beta}$.

Since the (boundary) covariant divergence of $j^{m}$ transforms under a Weyl scaling as
\beq D_{m}j^{m}=\mathcal{D}_{m}j^{m}+3j^{m}\partial_{m}\bomega\;,\eeq
it follows
\beq
\mathcal{D}_{m}[j]^m=0\;.\eeq

\section{On-shell Euclidean action and energy} \label{app:eucactenergy}

Here we evaluate the on-shell Euclidean action of the RN black hole with a finite conformal boundary and compute the energy in the fixed charge and potential ensembles \cite{Galante:2025tnt,Banihashemi:2025qqi}. On-shell, the Euclideanized Einstein-Maxwell action \eqref{eq:IEMaction} for the RN black hole is 
\begin{align}
    I^{\text{on-shell}}_{\text{EM}}&=\frac{2\pi Q^2 r_+^2\left(\mathfrak{r}-r_+\right)}
{\mathfrak{r} \left(Q^2-r_+^2\right)G_N}\;,
\end{align}
where we Wick rotated the RN background (\ref{eq:genbackgrnd}) Lorentzian time coordinate $t=-it_{E}$. Meanwhile, the boundary terms evaluate to
\begin{align}
    I^{\text{on-shell}}_{\Gamma}&=-\frac{\,\tilde{\beta} K \mathfrak{r}^{3}}{6 G_N}\;,\\
    I^{\text{on-shell}}_{A}&=\frac{\tilde{\beta} Q^2 \mathfrak{r}\left(\mathfrak{r}-r_+\right)}
{G_N \sqrt{r_+\left(\mathfrak{r}-r_+\right)\left(\mathfrak{r}r_+-Q^2\right)}}\;.
\end{align}
Here $\tilde{\beta}$ denotes the inverse (conformal) temperature \cite{Galante:2025tnt}
\begin{align}
    \tilde{\beta}&=\frac{4\pi}{|f'(r_{+})|}\frac{\sqrt{f(\mathfrak{r})}}{\mathfrak{r}}=\frac{
4\pi r_+^{5/2}
\sqrt{(r_+-\mathfrak r)(Q^2-r_+\mathfrak r)}}{(r_+^2-Q^2)\mathfrak r^2}\;,
\end{align}
found from fixing the periodicity of the Euclidean time circle such that the Euclideanized RN geometry is regular at the horizon. More precisely, following \cite{Galante:2025tnt}, we work with the rescaled Euclidean time coordinate $\tilde{u}=\frac{\sqrt{f(\mathfrak{r})}}{\mathfrak{r}}t_{E}$, with periodicity $\tilde{u}\sim \tilde{u}+\tilde{\beta}$. 

Below we compute the quasi-local energy from the on-shell action by adapting the Gibbons-Hawking prescription \cite{Gibbons:1976ue}. We do this first in canonical ensemble, where electric charge is fixed, and then in the grand canonical ensemble, where the electrostatic potential is fixed. We then compare our findings to the Lorentzian result derived from the conformal stress-tensor.

\subsection{Canonical ensemble}
The conformal canonical ensemble is defined as the thermal ensemble with $(\tilde{\beta},K,Q)$ fixed. Since we fix the electric charge $Q$, the Maxwell boundary term is necessary to have a well-posed variational problem such that the total action is 
\begin{align}
    I_Q&\equiv I_{\text{EM}}+I_{\Gamma}+I_{A}\;.
\end{align}
According to the Gibbons-Hawking prescription, the internal energy is equal to 
\beq E_{Q}\equiv -\partial_{\tilde{\beta}}\log \mathcal{Z}|_{K,Q}\;,\eeq
where $\mathcal{Z}$ is the canonical gravitational partition function. In the semi-classical saddle-point approximation, the partition function has the expansion
\beq \mathcal{Z}(\tilde{\beta})\approx \sum_{g^{\ast},A^{\ast}}e^{-I^{\text{on-shell}}[g^{\ast},A^{\ast}]}\;,\eeq
where $\{g^{\ast},A^{\ast}\}$ denote smooth solutions to the Euclidean Einstein-Maxwell equations obeying conformal boundary conditions. 

Since $K,Q$ are fixed, and $r_+=r_+(\tilde{\beta})$ and $\mathfrak{r}=\mathfrak{r}(\tilde{\beta})$, we use $\partial_{\tilde{\beta}}K=0$ and $\partial_{\tilde{\beta}}\tilde{\beta}=1$ to extract $r'_+(\tilde{\beta})$ and $\mathfrak{r}'(\tilde{\beta})$. 
Consequently, the energy at fixed charge, $E_{Q}$, in the saddle-point approximation is
\begin{align}
    E_Q&\equiv d_{\tilde{\beta}} I^{\text{on-shell}}_Q\biggr|_{K,Q}=\frac{\partial I^{\text{on-shell}}_Q}{\partial r_+} r'_+ +\frac{\partial I^{\text{on-shell}}_Q}{\partial \mathfrak{r}} \mathfrak{r}'+ \frac{\partial I^{\text{on-shell}}_Q}{\partial \tilde{\beta}}\nonumber\\
    &=\frac{
\mathfrak{r}\left[
Q^2\left(3\mathfrak{r}-4r_+\right)
+\mathfrak{r}r_+\left(-2\mathfrak{r}+3r_+\right)
\right]
}{
6 G_N\sqrt{\left(\mathfrak{r}-r_+\right)r_+\left(\mathfrak{r}r_+-Q^2\right)}
}=\frac{\mathfrak r}{\sqrt{f(\mathfrak{r})}}
\left(
-\frac{2Q^2+\mathfrak r(-3M+\mathfrak r)}{3 G_N\mathfrak r}
\right)\;.
\label{eq:EQapp}\end{align}
Comparing with the conformal energy \eqref{eqconformalenergy}, we identify
\begin{align}
    E_Q&= \frac{\mathfrak r}{\sqrt{f(\mathfrak{r})}} E_{\text{conf}}\;.
\label{eq:EQECBCapp}\end{align}

\subsection{Grand canonical ensemble}
The grand canonical ensemble is defined as the thermal ensemble with $(\tilde{\beta},K,\Phi)$ fixed, for electrostatic potential $\Phi$. In this case, the gauge field obeys Dirichlet boundary conditions, such that we do not include the Maxwell boundary term. Hence, the total action is
\begin{align}
    I_{\Phi}&=I_{\text{EM}}+I_{\Gamma}\;.
\end{align}
After Wick rotating the Lorentzian time coordinate and using $\tilde{u}=\frac{\sqrt{f(\mathfrak{r})}}{\mathfrak{r}}t_{E}$, the gauge field supporting the RN background is
\begin{align}
    A&=-\frac{i q}{r_+}\left(1-\frac{r_+}{r}\right)\frac{r}{\sqrt{f(r)}} d\tilde{u}\;,
\end{align}
where we choose a gauge such that gauge field vanishes at the horizon. Therefore, the electric potential at the boundary is 
\begin{align}
    \Phi&\equiv
    \frac{Q}{r_+}\left(1-\frac{r_+}{\mathfrak{r}}\right)\frac{\mathfrak{r}}{\sqrt{f(\mathfrak{r})}}\;.
\end{align} 
For convenience, we prefer to express the potential in terms of $Q$ instead of $q$. The standard potential would be $\Phi_{\rm std}=i(A_{\tilde{u}}(\mathfrak{r})-A_{\tilde{u}}(r_+))=\frac{q}{r_+}\left(1-\frac{r_+}{\mathfrak{r}}\right)\frac{\mathfrak{r}}{\sqrt{f(\mathfrak{r})}}$, and is related to ours via $\Phi=\sqrt{4\pi G_N}\Phi_{\rm std}$.

It is straightforward to work out
\begin{align}
    \tilde{\beta} \Phi&=-\frac{2 G_N}{Q} I^{\text{on-shell}}_{\text{EM}}\;,
\end{align}
such that the on-shell action is
\begin{align}
    I^{\text{on-shell}}_{\Phi}&=-\frac{\tilde{\beta}K \mathfrak{r}^{3}}{6 G_N}\,-\frac{ Q\tilde{\beta}\Phi}{2 G_N}\;.
\end{align}

Let us now compute the grand canonical energy. Note that  $K,\Phi$ are fixed, and $r_+=r_+(\tilde{\beta})$, $\mathfrak{r}=\mathfrak{r}(\tilde{\beta})$, $Q=Q(\tilde{\beta})$. From $\partial_{\tilde{\beta}}K=0$, $\partial_{\tilde{\beta}}\tilde{\beta}=1$ and $\partial_{\tilde{\beta}}\Phi=0$, we extract $r'_+(\tilde{\beta})$, $\mathfrak{r}'(\tilde{\beta})$, $Q'(\tilde{\beta})$, yielding
\begin{align}
    d_{\tilde{\beta}} I^{\text{on-shell}}_{\Phi} =\frac{\partial I^{\text{on-shell}}_{\Phi}}{\partial r_+} r'_+ +\frac{\partial I^{\text{on-shell}}_{\Phi}}{\partial \mathfrak{r}} \mathfrak{r}'+\frac{\partial I^{\text{on-shell}}_{\Phi}}{\partial Q} Q'+ \frac{\partial I^{\text{on-shell}}_{\Phi}}{\partial \tilde{\beta}}\;.
\end{align}
Consequently, the grand canonical energy is 
\begin{align}
    E_{\Phi}\equiv d_{\tilde{\beta}} I^{\text{on-shell}}_{\Phi}\biggr|_{K,\Phi} &=\frac{
\mathfrak r\left[
Q^2\left(-3\mathfrak r+2r_+\right)
+\mathfrak r r_+\left(-2\mathfrak r+3r_+\right)
\right]
}{
6 G_N\sqrt{(\mathfrak r-r_+)r_+\left(\mathfrak r r_+-Q^2\right)}
}\;.
\end{align}
Notice
\begin{align}
    E_{\Phi}-E_Q&=\frac{
Q^2\mathfrak r(-\mathfrak r+r_+)
}{
G_N\sqrt{(\mathfrak r-r_+)r_+\left(\mathfrak r r_+-Q^2\right)}} = \frac{\mathfrak r}{\sqrt{f(\mathfrak r)}}\,\frac{Q^2}{G_N}
\left(
\frac{1}{\mathfrak r}
-
\frac{1}{r_+}
\right)=-\frac{\Phi Q}{G_N}\;.
\end{align}
Clearly, the two energies are related by the standard Legendre transform between canonical and grand canonical ensembles\footnote{Using the standard $\Phi$ with $q$ instead of $Q$, and replacing $Q$ by $q$ or $\mathcal{Q}$, we can absorb the factor of $G_N$ and obtain the usual Legendre transform between canonical and grand canonical quantities.} 
\begin{align}
    E_{\Phi}=E_Q - \frac{Q\Phi}{G_N}\;.
    \end{align}

\subsection{Matching with the Lorentzian computation}

In Appendix \ref{app:LYdynamics} we derived the momentum constraint \eqref{finalformmomentum}. For the RN background, $f_{mn}=0$ and $K$ is constant at the boundary, such that the conformal stress-tensor (\ref{eq:cbcstresstensden}) is covariantly conserved,
\begin{align}
    \mathcal{D}^m T^{CBC}_{mn}=0\;.
\end{align}
Thus, we can define the conserved conformal energy (cf. Eqs. (2.14)--(2.15) in \cite{Anninos:2024xhc}), given by \eqref{eqconformalenergy}. The definition of energy, of course, depends on the choice of time coordinate. Rescaling the time by $\frac{\mathfrak{r}}{\sqrt{f(\mathfrak{r})}}$, the conformal energy   \eqref{eqconformalenergy} matches the Euclidean result for the energy in the fixed charge ensemble (\ref{eq:EQapp}). Indeed, as noted,  the Euclidean energy is computed with respect to Euclidean time $\tilde{u}=\frac{\sqrt{f(\mathfrak{r})}}{\mathfrak{r}}t_{E}$ while the Lorentzian energy \eqref{eqconformalenergy} is computed with respect to the RN time $t$. This precisely explains the relation (\ref{eq:EQECBCapp}).

We emphasize that the Lorentzian energy is independent of imposing different boundary conditions for the gauge field, i.e., it is the same in fixed charge and fixed electrostatic potential ensembles. More precisely, the Lorentzian action with or without the boundary term implementing fixed charge yield the same energy $E_{\text{conf}}$. By contrast, the Euclidean computation yields $F+\frac{S}{\tilde{\beta}}$, where $F$ is the free energy, which depends on the ensemble. In the fixed charge case, it gives $E_Q=\frac{\mathfrak r}{\sqrt{f(\mathfrak{r})}}E_{\text{conf}}$, while in the fixed potential case, it gives $E_{\Phi}=\frac{\mathfrak r}{\sqrt{f(\mathfrak{r})}}E_{\text{conf}}-\frac{Q \Phi}{G_N}$.

Nevertheless, we can define
\begin{align}
   T_{mn}&\equiv T_{mn}^{\text{CBC}}+\tilde{T}_{mn}\;,
\end{align}
where the additional term is 
\begin{align}
    \tilde{T}_{mn}&=e^{\omega}\big((A_m j_n+A_n j_m) - g_{mn} A_q j^q\big)\;,
\end{align}
where $j^m$ is the same boundary current defined in \eqref{deftancurrent} and $A_m$ is the pullback of the gauge field to the boundary $A_m=e^{\mu}_m A_{\mu}$. It is straightforward to verify that $\mathcal{D}^m (T^{CBC}_{mn}+\tilde{T}_{mn})$ evaluates to zero in the RN background, yielding another conserved quantity, 
\begin{align}
    \tilde{E}_{\text{conf}}&\equiv\frac{\mathfrak{r}^2}{\sqrt{f(\mathfrak{r})}}\int d\Omega_2 \tilde{T}_{tt}=\frac{Q^2}{G_N}\bigg(\frac{1}{\mathfrak{r}}-\frac{1}{r_+}\bigg)\;.
\end{align}
Observe, then,
\begin{align}
    E_{\text{conf}}+\tilde{E}_{\text{conf}}&
    %E_{\text{conf}}+\frac{Q^2}{G_N}\bigg( \frac{1}{\mathfrak{r}}  - \frac{1}{r_+}\bigg)
    = \frac{\sqrt{f(\mathfrak{r})}}{\mathfrak{r}} E_{\Phi}\;,
\end{align}
reproducing $E_{\Phi}$, up to the same rescaling factor coming from the different time used in the Lorentzian and Euclidean computations.

To conclude, the Lorentzian and Euclidean computations yield the same conformal energy, up to a rescaling of the time coordinate and a Legendre transform. The latter is required because the Euclidean computation directly leads to the ensemble-dependent quantity $F+\frac{S}{\tilde{\beta}}$, while the Lorentzian conformal stress-tensor always computes the ensemble-independent energy.

\subsection{Comparison with Euclidean near-extremal limits}

We now compare the near-extremal limits  in Section \ref{sec:gravdynamics} with the Euclidean analysis of \cite{Galante:2025tnt}.

The limit studied in Section 2.2.2 of \cite{Galante:2025tnt}, with
$r_+=Q+\epsilon_{\rm there}$ and
$\mathfrak r=Q+\varrho_{\rm there}\epsilon_{\rm there}$,
coincides with our double-scaling limit \eqref{doublescalingdef}, upon
identifying $\varrho_{\rm there}=1+\varrho$ and
$\epsilon_{\rm there}=\epsilon/\varrho$. As $KQ\to1^+$, the inverse conformal temperature diverges and the dimensionless energy approaches $E=Q^2/(3G_N)$, in agreement with the Euclidean result.

The second limit, considered in Section 2.2.4 of \cite{Galante:2025tnt}, takes $KQ\to1$ and $\tilde\beta\to\infty$ with $(KQ-1)\tilde\beta^2$ fixed. In our parametrization, this corresponds to $\eta\sim\epsilon^2/Q$, within the extremal regime $\eta\ll\epsilon$. Thus, while the leading geometry is extremal, subleading corrections capture deviations from extremality, consistently with the discussion in Section \ref{sec:gravdynamics}.

\section{Derivation of effective action for the spherically symmetric mode} \label{app: sch}

Here we derive the effective action for the $l=0$ mode, including its higher-order correction leading to interactions. 

We start from Einstein-Maxwell action \eqref{eq:IEMaction} with $d=3$, at fixed charge $Q$, and perform spherical dimensional reduction.  For our spherically symmetric metric ansatz, we take
\beq
ds^2=g_{ab}\,dx^adx^b+r^2d\Omega_2^2\;.
\eeq
Here the two-dimensional metric $g_{ab}$ and radius $r$ depend only on the coordinates $x^a$. Integrating out the two-sphere leaves the following two-dimensional dilaton gravity theory
\beq
I=\frac{1}{4G_N}\int d^2x\sqrt{-g}\left[r^2\mathcal R+2(\partial r)^2+2-\frac{2Q^2}{r^2}\right]+\frac{1}{2G_N}\int_\Gamma d\tau\,R^2\,k-\frac{K}{3G_N}\int_\Gamma du\,R^3\;.
\label{eq:l02daction}
\eeq
Here $\mathcal R$ is the Ricci scalar of $g_{ab}$, $k$ is the extrinsic curvature of the boundary worldline with respect to $g_{ab}$, and $R=r|_\Gamma$, in boundary line element $ds^2|_\Gamma=R(u)^2\left(-du^2+d\Omega_2^2\right)$ with $R(u)\equiv\mathfrak r\,e^{\bomega(u)}$.  The bulk term with $Q^2$ comes from the Maxwell term.\footnote{To arrive at the boundary we used $K|_{\Gamma}=k+\tfrac2r\partial_nr$, and that the Einstein--Hilbert term produces, after an integration by parts, a boundary term $-\tfrac{1}{G_N}\int d\tau\,r\partial_nr$. We further used that the volume element of $\Gamma$ is $R^3du\,d\Omega_2$.} 

\textbf{Leading order action.} Expanding $r=Q+\phi(u)$ for $\phi/Q\ll1$ to leading order in dilaton $\phi$ gives, up to a topological term, the reduced action 
\beq 
I=-E_0\int du
+\frac{Q}{2G_N}\int d^2x\,\sqrt{-g}\,\phi
  \left(\mathcal R+\frac{2}{Q^2}\right)
+\frac{Q^2}{G_N}\int_\Gamma du\,\phi(k-K), 
\label{eq:leadordact}\eeq
for extremal energy $E_0\equiv\frac{KQ^3}{3G_N}$. We recognize the bulk term as Jackiw-Teitelboim gravity. Imposing the dilaton equation of motion in the bulk sets
 \(\mathcal R=-2/Q^2\), while varying the boundary action with respect to $\phi$ fixes  \(k=K\). Varying the metric gives the equations of motion for the dilaton $\nabla_a\nabla_b \phi=g_{ab}\phi/Q^2$. 

 Working in the near-extremal limit, such that the 2D geometry is nearly-AdS$_{2}$, we take the worldline to be near the asymptotic boundary of AdS$_2$. In Poincar\'e coordinates, $ds^2=Q^2(-dt^2+dz^2)/z^2$, the worldline is parametrized by $(t(u),z(u))$, where the induced length condition is $(\partial_{u}t)^{2}-(\partial_{u}z)^{2}=z^{2}$. The extrinsic curvature of the worldline is\footnote{Here, $k=\frac{t'(t'^{2}+z'^{2}+zz'')-zz' t''}{(t'^{2}+z'^{2})^{3/2}}$, where prime denotes $u$-derivatives.}
\beq
Qk=1-\text{Sch}(t,u)+\dots\;,\qquad\text{Sch}(t,u)\equiv\frac{\partial_u^3t}{\partial_ut}-\frac32\left(\frac{\partial_u^2t}{\partial_ut}\right)^2\;.
\eeq
Working partially on-shell by implementing $\mathcal R=-2/Q^2$ and introducing small parameter $\varkappa\equiv KQ-1\ll1$, the boundary term of the leading order action (\ref{eq:leadordact}) becomes
\beq
I=-E_0\int du-\frac{Q}{G_N}\int du\,\phi\left[\text{Sch}(t,u)+\varkappa\right]\;.
\label{eq:l0XSch}
\eeq
Here both $t(u)$ and $\phi(u)$ are dynamical, with the following
\beq
\text{Sch}(t,u)=-\varkappa\;,\qquad\partial_u^3\phi+2\,\text{Sch}(t,u)\,\partial_u\phi+\phi\,\partial_u\text{Sch}(t,u)=0\;.
\label{eq:l0XScheom}
\eeq
For $\varkappa$ constant, the second equation becomes $\partial_{u}^{3}\phi=2\varkappa \partial_{u}\phi$, which integrates to the throat equation with the integration constant fixed by the energy, cf. (\ref{eq:l0throat}).

To keep the dilaton equation explicit under the change of clock, introduce an arbitrary parameter \(s\) and write \(N=(du/ds)/(Q\phi/G_N)\). The chain rule puts the action in the form
\[
I+E_0\int du
=-\int\frac{ds}{N}\,
\left[
\operatorname{Sch}(t,s)
-\operatorname{Sch}\!\left(e^{\sqrt{2\varkappa}\,u},s\right)
\right].
\]
Varying with respect to \(N\) equates the two Schwarzians; choosing \(N=1\) then gives the clock \(\hat u\), i.e., $du/d\hat u=Q\phi/G_N$,  and returns the action (\ref{eq:l0twoSch}).

\textbf{Second order action.} Going to second order in small $\phi/Q$ in the action reduced action (\ref{eq:l02daction}) leads to $\phi^{2}/Q^{2}$ corrections in both the bulk and boundary actions, modifying the equations of motion. Working in Gaussian normal coordinates, going partially on-shell as before and performing a `radial' integration, we are left with the following one-dimensional effective action
\begin{align}
I ={}& -E_0 \int du
-\frac{Q}{G_N}\int du\,\phi
\left[
\operatorname{Sch}(t,u)+\varkappa
\right]+\frac{1}{G_N}\int du\,
\left[
2\phi^2\operatorname{Sch}(t,u)
-\frac{7}{2}\left(\partial_u\phi\right)^2
-\varkappa\phi^2
\right]
+\cdots .
\label{eq:interacting-schwarzian-action}
\end{align}
Varying with respective to $\phi$ gives
\begin{equation}
\operatorname{Sch}(t,u)
=-\varkappa
+\frac{7\,\partial_u^2\phi-6\varkappa\phi}{Q}
+O\!\left(\frac{\phi^2}{Q^2}\right),
\label{eq:corrected-schwarzian-eom}
\end{equation}
while varying with respect to $t$ yields
\begin{equation}
\partial_u^3\left(\phi-\frac{2\phi^2}{Q}\right)
+2\,\operatorname{Sch}(t,u)\,
\partial_u\left(\phi-\frac{2\phi^2}{Q}\right)
+\partial_u\operatorname{Sch}(t,u)\,
\left(\phi-\frac{2\phi^2}{Q}\right)
=0 .
\label{eq:t-eom-corrected}
\end{equation}
Combining these two equations we find that the  $\phi$ equation of motion is a total $u$ derivative; upon integrating we find
\begin{equation}
\partial_u^2\phi
-2\varkappa\phi
+\frac{1}{Q}
\left[
3\phi\,\partial_u^2\phi
-\frac{1}{2}\left(\partial_u\phi\right)^2
-5\varkappa\phi^2
\right]
=C,
\label{eq:corrected-phi-eom}
\end{equation}
for constant $C$. Note that this equation is consistent with linearizing the Hamiltonian constraint (\ref{eq:l0nonlinear}) up to second order, after substituting $R=Q+\phi$, $E=\frac{KQ^{3}}{3}+Q\delta$ and treating $\phi,\delta\ll Q$. We can recognize the equation of motion (\ref{eq:corrected-phi-eom}) as a non-linear deformation to the one-dimensional Liouville equation. To wit, introduce $\chi=\log(\phi/\phi_{\ast})$ for some reference $\phi_{\ast}$. Then changing to the clock $\hat{u}$,
we have
\beq
\ddot{\chi}
-\mu^2 e^{2\chi}
-\nu e^\chi
+\alpha\left[
3e^\chi\ddot{\chi}
-\frac{1}{2}e^\chi\dot{\chi}^2
-\frac{5}{2}\mu^2 e^{3\chi}
\right]
=0\;,
\eeq
where dots denote derivatives with respect to $\hat{u}$, and  
\beq \mu^{2}\equiv \frac{2Q^{2}\varkappa\phi_{\ast}^{2}}{G^{2}}\;,\quad \alpha\equiv \frac{\phi_{\ast}}{Q}\;,\quad \nu\equiv \frac{CQ^{2}\phi_{\ast}}{G^{2}}\;.
\eeq
The leading three terms we recognize as the one-dimensional Liouville equation with source $\nu e^{\chi}$. The term in brackets arises from the correction stemming from the $(\phi/Q)^{2}$ corrections to the reduced action, such that we can interpret of $\alpha$ as a deformation parameter.

\section{Kodama-Ishibashi toolkit} \label{app:KIformalism}

Here we provide additional details on the Kodama-Ishibashi (KI) formalism used to characterize linearized perturbations about static black holes. 

\subsection{Set-up}

We are interested in a $(1+1+2)$-dimensional spacetime with a warped product structure $\mathcal{M}=\mathcal{N}^{2}\times\mathcal{K}^{2}$, endowed with metrics of the type,
\beq ds^{2}=g_{\mu\nu}dx^{\mu}dx^{\nu}=g_{ab}(y)dy^{a}dy^{b}+r^{2}(y)\sigma_{ij}(z)dz^{i}dz^{j}\;.\label{eq:backgrndmet}\eeq
Here $\mu,\nu,...$ indices range over the whole four-dimensional spacetime, $a,b,...$ indices range over the (1+1)-dimensional spacetime $\mathcal{N}^{2}$, and $i,j,...$ indices range for the two-dimensional Einstein space of constant curvature $\mathcal{K}^{2}$. The coordinates $x^{\mu}=\{y^{a},z^{j}\}$. For our purposes,  $y^{a}=\{t,r\}$ with radial coordinate $r$.  Further, we denote $\nabla_{\mu}$, $D_{a}$, $\hat{\nabla}_{i}$ as the covariant derivatives compatible with $g_{\mu\nu}$, $g_{ab}$, and $\sigma_{ij}$, respectively. 

For black hole backgrounds electrically charged under Maxwell, the field strength 2-form denoted $\mathcal{F}\equiv \frac{1}{2}\mathcal{F}_{\mu\nu}dx^{\mu}\wedge dx^{\nu}$, has the decomposition
\beq \mathcal{F}=\frac{1}{2}\mathcal{F}_{ab}dy^{a}\wedge dy^{b}+\frac{1}{2}\mathcal{F}_{ij}dz^{i}\wedge dz^{j}\;.\eeq
From $\nabla_{[\mu}\mathcal{F}_{\nu\lambda]}=0$, one finds $\mathcal{F}_{ab}=E_{0}(y)\epsilon_{ab}$ and $\mathcal{F}_{ij}=\mathcal{F}_{ij}(z)$, and $\partial_{[k}\mathcal{F}_{ij]}=0$. Further, Maxwell's equations $\nabla_{\mu}\mathcal{F}^{\mu\nu}=0$ gives
\beq 
\begin{split}
&0=\nabla_{\nu}\mathcal{F}^{a\nu}=\frac{1}{r^{2}}\epsilon^{ab}D_{b}(r^{2}E_{0})\;,\\
&0=\nabla_{\nu}\mathcal{F}^{i\nu}=\hat{\nabla}_{j}\mathcal{F}^{ij}\;.
\end{split}
\eeq
Together, these imply $E_{0}=\frac{q}{r^{2}}$ for electric charge parameter $q$, and $\mathcal{F}^{\mathcal{K}}_{ij}\equiv \frac{1}{2}\mathcal{F}_{ij}dz^{i}\wedge dz^{j}$ is a harmonic form which is often set to zero for convenience.

In particular, for the static black hole background, we have that $\mathcal{K}^{2}$ is the unit 2-sphere, with $i,j\in\{\theta,\varphi\}$, while $g_{ab}dy^{a}dy^{b}=-f(r)dt^{2}+f^{-1}(r)dr^{2}$ for blackening factor $f(r)$. The near-horizon extremal RN background and the Nariai solution can also be put into the form, where the radius $r$ is some constant. 

\subsection{Decomposition of metric and gauge field perturbations}

The KI formalism provides a gauge invariant way to describe metric and matter perturbations, $\delta g_{\mu\nu}\equiv h_{\mu\nu}$ about static backgrounds. In this approach the metric perturbations $h_{\mu\nu}$ decompose into three types, tensor, vector, and scalar, based on their transformation properties with respect to the space $\mathcal{K}^{2}$. In what follows we need only focus on vector and scalar-type metric perturbations, denoted $h_{\mu\nu}^{(V)}$ and $h_{\mu\nu}^{(S)}$, respectively, such that $h_{\mu\nu}=h_{\mu\nu}^{(S)}+h_{\mu\nu}^{(V)}$. Similarly, the gauge field strength (and consequently gauge field), and the matter stress-tensor perturbations can be decomposed in a similar fashion, as we summarize below. 

\subsubsection{Vector-type perturbations}

Vector-type metric perturbations are decomposed as
\beq h^{(V)}_{ab}=0\;,\quad h_{ai}^{(V)}=rf_{a}\mathbb{V}_{i}\;,\quad h^{(V)}_{ij}=2r^{2}H_{T}\mathbb{V}_{ij}\;,
\eeq
for vector harmonics $\mathbb{V}_{i}$ and symmetric trace-free tensors $\mathbb{V}_{ij}$ satisfying
\beq (\hat{\nabla}^{j}\hat{\nabla}_{j}+k^{2}_{V})\mathbb{V}_{i}=0\;,\quad \hat{\nabla}^{i}\mathbb{V}_{i}=0\;,\eeq
\beq \mathbb{V}_{ij}=-\frac{1}{2k_{V}}(\hat{\nabla}_{i}\mathbb{V}_{j}+\hat{\nabla}_{j}\mathbb{V}_{i})\;,\eeq
with $k_{V}$ being some real number. We choose $H_{T}=0$ such that $h_{ij}^{(V)}=0$. With this choice, the function $f_{a}=f_{a}(t,r)$ ends up being a gauge-invariant quantity, denoted as $F_{a}=F_{a}(t,r)$.

Further, perturbations of the field strength $\delta \mathcal{F}_{\mu\nu}^{(V)}$ can be expressed in terms of a single gauge-invariant variable $\mathcal{A}^{(V)}$,
\beq \delta\mathcal{F}^{(V)}_{ab}=0\;,\quad \delta\mathcal{F}^{(V)}_{ai}=(D_{a}\mathcal{A}^{(V)})\mathbb{V}_{i}\;,\quad \delta \mathcal{F}_{ij}^{(V)}=\mathcal{A}^{(V)}(\hat{\nabla}_{i}\mathbb{V}_{j}-\hat{\nabla}_{j}\mathbb{V}_{i})\;.\eeq
Finally, the perturbations of the Maxwell stress-tensor have the decomposition
\beq \delta T^{(V)a}_{b}=0\;,\quad \delta T^{(V)a}_{i}=-E_{0}\epsilon^{ab}(D_{b}\mathcal{A}^{(V)}\mathbb{V}_{i})\;,\quad \delta T^{(V)i}_{\;j}=0\;,\eeq

\vspace{2mm}

\noindent \textbf{Master field variables.} Plugging these gauge invariant perturbations into the perturbed Einstein-Maxwell equations gives a set of gauge invariant perturbation equations. Remarkably, these gauge invariant perturbation equations can be reduced to a coupled set of wave equations with a source in the two-dimensional spacetime $\mathcal{N}^{2}$ by introducing a master variable $\Omega^{(V)}$ related to $F_{a}$ via\footnote{Here we assume $m_{V}\neq0$. The scenario for exceptional modes where $m_{V}=0$ requires a separate treatment.} 
\beq rF^{a}=\epsilon^{ab}D_{b}\Omega^{(V)}\;,\label{eq:fadet}\eeq
 where $\epsilon_{ab}$ denotes the Levi-Civita tensor with respect to metric $g_{ab}$. Inserting this into the perturbative Einstein-Maxwell equations gives the following pair of coupled  master field equation of motion
\beq r^{2}D_{a}\left(\frac{1}{r^{2}}D^{a}\Omega^{(V)}\right)-\frac{m_{V}}{r^{2}}\Omega^{(V)}=\frac{16\pi G_{N}q}{r^{2}}\mathcal{A}^{(V)}\;,\label{eq:mastvecfeom1}\eeq
\beq D_{a}D^{a}\mathcal{A}^{(V)}-\frac{1}{r^{2}}\left(k^{2}_{V}+1+\frac{4Q^{2}}{r^{2}}\right)\mathcal{A}^{(V)}=\frac{qm_{V}}{r^{4}}\Omega^{(V)}\;,\label{eq:mastvecfeom2}\eeq
for $m_{V}\equiv k_{V}^{2}-1$, and where we assume there is no additional matter beyond Maxwell.

\vspace{2mm}

\noindent \textbf{Perturbations about the RN black hole}

Let us now apply the above formalism for the RN background.  From (\ref{eq:fadet}), where $F_{a}=f_{a}$ with our choice $H_{T}=0$, we can immediately determine the only non-zero components of the vector-type metric perturbations are
\beq 
\begin{split} 
h^{(V)}_{ai}&=r\mathbb{V}_{i}f_{a}=\mathbb{V}_{i}\left(g_{ac}\epsilon^{cb}D_{b}\Omega^{(V)}\right)\;.
\end{split}
\eeq
Explicitly, 
\beq h_{ri}^{(V)}= -\frac{1}{f(r)}\mathbb{V}_{i}\partial_{t}\Omega^{(V)}\;,\quad h_{ti}^{(V)}=-f(r)\mathbb{V}_{i}\partial_{r}\Omega^{(V)}\;,\eeq
where we used  $\epsilon^{tr}=1$. 

The coupled master field equations of motion (\ref{eq:mastvecfeom1}) and (\ref{eq:mastvecfeom2}) can be decoupled by introducing the following linear combination 
\beq \Phi_{\pm}^{(V)}=\frac{a_{\pm}}{r}\Omega^{(V)}+b_{\pm}\mathcal{A}^{(V)}\;,\label{eq:decoupmsfields}\eeq
for $ \Phi^{(V)}\equiv \Omega^{(V)}/r$ and for constants
\beq
\begin{split} 
&a_{+}=\frac{Qm_{V}}{3M+\Delta}\;,\quad a_{-}=1\;,\\
&b_{+}=\frac{Q}{q}\;,\quad b_{-}=-\frac{4Q^{2}}{q(3M+\Delta)}\;,
\end{split}
\eeq
with $\Delta^{2}=9M^{2}+4m_{V}Q^{2}$. Then, the coupled master field equations of motion become the pair of decoupled equations for $\Phi^{(V)}_{\pm}$, 
\beq D_{a}D^{a}\Phi_{\pm}^{(V)}-\frac{1}{f}V^{(V)}_{\pm}\Phi^{(V)}_{\pm}=0\;,\eeq
for potentials $V^{(V)}_{\pm}$
\beq V^{(V)}_{\pm}=\frac{f}{r^{2}}\left(k_{V}^{2}+1+\frac{4Q^{2}}{r^{2}}+\frac{\mu_{\pm}}{r}\right)\;,\label{eq:potsvecsec}\eeq
with $\mu_{\pm}=-3M\pm \Delta$. Note that for this background $D_{a}D^{a}\Phi=(\partial_{r}f)(\partial_{r}\Phi)+f\partial_{r}^{2}\Phi-f^{-1}\partial_{t}^{2}\Phi$, for generic scalar field $\Phi$.

\subsubsection{Scalar-type perturbations} \label{sssec:scalpert}

Scalar-type metric perturbations are decomposed as
\beq h_{ab}^{(S)}=f_{ab}\mathbb{S}\;,\quad h_{ai}^{(S)}=rf_{a}\mathbb{S}_{i}\;,\quad h_{ij}^{(S)}=2r^{2}(\gamma \sigma_{ij}\mathbb{S}+H_{T}\mathbb{S}_{ij})\;,\label{eq:scalmetperts}\eeq
for scalar harmonics $\mathbb{S}$ satisfying
\beq 
\begin{split} 
&(\hat{\Delta}+k_{S}^{2})\mathbb{S}=0\;,\quad \mathbb{S}_{i}=-\frac{1}{k_{S}}\hat{\nabla}_{i}\mathbb{S}\;,\\
&\mathbb{S}_{ij}=\frac{1}{k^{2}_{S}}\hat{\nabla}_{i}\hat{\nabla}_{j}\mathbb{S}+\frac{1}{2}\sigma_{ij}\mathbb{S}\;,\quad \mathbb{S}^{i}_{\;i}=0\;.
\end{split} 
\label{eq:spherharmonics}\eeq
Here the $f_{a}$ and $H_{T}$ are not generally the same as in the vector case. Moving forward, we will select the convenient gauge $H_{T}=0$ and $f_{t}=0$ such that $h_{ti}^{(S)}=0$. The metric functions above can be cast in terms of the following gauge-invariant quantities
\beq 
\begin{split}
&F=\gamma+\frac{1}{r}(D^{a}r)X_{a}\;,\quad F_{ab}=f_{ab}+D_{a}X_{b}+D_{b}X_{a}\;,
\end{split}
\label{eq:FFab}\eeq
for 
\beq X_{a}=\frac{r}{k_{S}}f_{a}\;,\eeq
 Meanwhile, perturbations of the Maxwell field strength are
\beq \delta\mathcal{F}^{(S)}_{ab}=\epsilon_{ab}\mathbb{S}[\mathcal{E}-D_{c}(E_{0}X^{c})]\;,\quad \delta\mathcal{F}^{(S)}_{ai}=\epsilon_{ab}\mathbb{S}_{i}[r\mathcal{E}^{b}+k_{S}E_{0}X^{b}]\;,\quad \delta\mathcal{F}_{ij}^{(S)}=0\;.\label{eq:mwpertsgen}\eeq
Here $\mathcal{E}$ and $\mathcal{E}_{a}$ are gauge invariant functions, with 
\beq \mathcal{E}=-\frac{1}{k_{S}}D_{c}(r\mathcal{E}^{c})\;.\eeq
Momentarily, we will see how these quantities may be recast in terms of master variables as in the vector sector. From the last of the field strength perturbations, $\delta\mathcal{F}_{ij}^{(S)}=\hat{\nabla}_{i}\delta A^{(S)}_{j}-\hat{\nabla}_{j}\delta A^{(S)}_{i}=0$, we see that $\delta A^{(S)}_{i}=\mathcal{B}\mathbb{S}_{i}$ for some scalar function $\mathcal{B}(t,r)$. Indeed, 
\beq \mathcal{F}^{(S)}_{ij}=\mathcal{B}(\hat{\nabla}_{i}\mathbb{S}_{j}-\hat{\nabla}_{j}\mathbb{S}_{i})=-\frac{1}{k_{S}}\mathcal{B}(\hat{\nabla}_{i}\hat{\nabla}_{j}-\hat{\nabla}_{j}\hat{\nabla}_{i})\mathbb{S}=0\;.\eeq
For convenience, let us set $\mathcal{B}$ to a constant. Then from $\delta\mathcal{F}_{ai}^{(S)}=D_{a}\delta A^{(S)}_{i}-\hat{\nabla}_{i}\delta A^{(S)}_{a}$, we easily see
\beq \delta A_{a}^{(S)}=\frac{1}{k_{S}}\epsilon_{ab}(r\mathcal{E}^{b}+k_{S}E_{0}X^{b})\;.\eeq
It is straightforward to verify that with this gauge field perturbation that $\delta \mathcal{F}_{ab}^{(S)}=D_{a}\delta A^{(S)}_{b}-D_{b}\delta A^{(S)}_{a}$ gives the first expression in (\ref{eq:mwpertsgen}), where recall $\epsilon_{rt}=+1$.

\vspace{2mm}

\noindent \textbf{Master variables.} The functions $F$ and $F_{ab}$ can be recast in terms of master variables $\Omega^{(S)}$ and $\mathcal{A}^{(S)}$ via\footnote{See, for example, Eq. (5.52) in \cite{Kodama:2003kk}, where here $\tilde{F}_{ab}=F_{ab}$ and $\tilde{F}=F$ since $n=2$. Also note that here we particularize to backgrounds without matter beyond sourceless Maxwell. As such, $F^{a}_{\;a}=0$ and consequently $\tilde{S}^{a}_{\;a}=0$}
\beq
\begin{split} 
&F=\frac{1}{8r^{2}H}\left[(2H-2r\partial_{r}f)\Omega^{(S)}+4rD_{a}(r)D^{a}\Omega^{(S)}\right]+16\pi G_{N}\frac{E_{0}f}{H}\mathcal{A}^{(S)}\;,\\
&F_{ab}=\frac{1}{H}\left(D_{a}D_{b}\Omega^{(S)}-\frac{1}{2}\Box\Omega^{(S)}g_{ab}\right)+\tilde{S}_{ab}\;,\label{eq:Fabmastfield}
\end{split}
\eeq
with
\beq 
\begin{split}
\tilde{S}_{ab}&=-\frac{4r}{H}\left(\delta_{a}^{r}\tilde{S}_{b}+\delta_{b}^{r}\tilde{S}_{a}-2\delta_{a}^{r}\delta_{b}^{r}\tilde{S}_{r}\right)+\frac{2}{H}\left(g_{ab}-\frac{2}{f}\delta_{a}^{r}\delta_{b}^{r}\right)g^{cd}(D_{c}r^{2})\tilde{S}_{d}\;,
\end{split}
\label{eq:Stildabsimp2}\eeq
for $\tilde{S}_{a}=-8\pi G_{N}E_{0}D_{a}\mathcal{A}^{(S)}$.  Here $H=H(r)$ is a function that depends on the background, as we state momentarily.  
Explicitly, 
\beq
\begin{split} 
&F_{tt}=\frac{1}{2H}(\partial_{t}^{2}\Omega^{(S)}+f^{2}\partial_{r}^{2}\Omega^{(S)})+32\pi G_{N}\frac{rf^{2}E_{0}}{H}\partial_{r}\mathcal{A}^{(S)}\;,\\
&F_{tr}=\frac{1}{H}\left(\partial_{r}\partial_{t}\Omega^{(S)}-\frac{(\partial_{r}f)\partial_{t}\Omega^{(S)}}{2f}\right)+32\pi G_{N}\frac{rE_{0}}{H}\partial_{t}\mathcal{A}^{(S)}\;,\\
&F_{rr}=\frac{1}{2Hf^{2}}(\partial_{t}^{2}\Omega^{(S)}+f^{2}\partial_{r}^{2}\Omega^{(S)})+32\pi G_{N}\frac{rE_{0}}{H}\partial_{r}\mathcal{A}^{(S)}\;,
\end{split}
\label{eq:Fabcompsmast}\eeq
where we used 
\beq
\begin{split}
&\tilde{S}_{tt}=-\frac{4r f^{2}}{H}\tilde{S}_{r}=32\pi G_{N}\frac{rf^{2}E_{0}}{H}\partial_{r}\mathcal{A}^{(S)}\;,\\
&\tilde{S}_{tr}=-\frac{4r}{H}\tilde{S}_{t}=32\pi G_{N}\frac{rE_{0}}{H}\partial_{t}\mathcal{A}^{(S)}\;,\\
&\tilde{S}_{rr}=-\frac{4r}{H}\tilde{S}_{r}=32\pi G_{N}\frac{rE_{0}}{H}\partial_{r}\mathcal{A}^{(S)}\;.
\end{split}
\eeq

\vspace{2mm}

\noindent \textbf{Metric and gauge field components.} Let us now express the metric components in terms of the gauge invariant functions. First, from (\ref{eq:FFab}), we have
\beq \label{KIRNdetails}
\begin{split}
&F_{tt}=f_{tt}-\frac{rf}{k_{S}}f_{r}\partial_{r}f\;,\\
&F_{rr}=f_{rr}+\frac{2}{k_{S}}\partial_{r}(rf_{r})+\frac{r}{fk_{S}}f_{r}\partial_{r}f\;,\\
&F_{rt}=f_{rt}+\frac{r}{k_{S}}\partial_{t}f_{r}\;.
\end{split}
\eeq
where we used $f_{t}=0$. Rearranging the first to solve for $f_{r}$, 
and working in the gauge where $0=2\gamma-g^{tt}f_{tt}=2\gamma+f^{-1}f_{tt}$, such that $f_{tt}=-2f\gamma$, we find
\beq
\begin{split} 
&f_{r}=-\frac{k_{S}}{rf}\frac{1}{\partial_{r}f}(F_{tt}+2f\gamma)\;,\quad f_{rr}=F_{rr}+2\partial_{r}\left(\frac{1}{f\partial_{r}f}(F_{tt}+2f\gamma)\right)+\frac{1}{f^{2}}(F_{tt}+2f\gamma)\;,\\
&f_{rt}=F_{rt}+\frac{1}{f\partial_{r}f}\partial_{t}(F_{tt}+2f\gamma)\;.
\end{split}
\label{eq:expfab}\eeq
The components of the scalar-type metric perturbations (\ref{eq:scalmetperts}) are then
\beq 
\begin{split}
&h_{tt}^{(S)}=-2f\gamma\mathbb{S}\;,\\
&h_{tr}^{(S)}=\left(F_{rt}+\frac{1}{f\partial_{r}f}\partial_{t}(F_{tt}+2f\gamma)\right)\mathbb{S}\;,\\
&h_{rr}^{(S)}=\left(F_{rr}+2\partial_{r}\left(\frac{1}{f\partial_{r}f}(F_{tt}+2f\gamma)\right)+\frac{1}{f^{2}}(F_{tt}+2f\gamma)\right)\mathbb{S}\;,\\
&h_{ti}^{(S)}=0\;,\\
&h_{ri}^{(S)}=\frac{1}{f}\frac{1}{\partial_{r}f}(F_{tt}+2f\gamma)\partial_{i}\mathbb{S}\;,\\
&h_{ij}^{(S)}=2r^{2}\gamma\sigma_{ij}\mathbb{S}\;.
\end{split}
\eeq
Further note that $\gamma$ can be directly related to $F$ and $F_{ab}$ via
\beq \gamma=\frac{1}{(r\partial_{r}f-2f)}[r(\partial_{r}f)F+F_{tt}]\;.\eeq
Then we can combine (\ref{eq:Fabmastfield}) and  (\ref{eq:Fabcompsmast}) to express metric perturbations $h_{MN}^{(S)}$ in terms of $\Omega^{(S)}, \mathcal{A}^{(S)}$ and their derivatives and background dependent functions $H$ and $f$. The expressions are rather cumbersome to work with in practice so we will not write them. 

Additionally, gauge invariants $\mathcal{E}$ and $\mathcal{E}_{a}$ may be expressed solely in terms of $\mathcal{A}^{(S)}$ as
\beq \mathcal{E}_{a}=\frac{k_{S}}{r}D_{a}\mathcal{A}^{(S)}\;,\quad r^{2}\mathcal{E}=-k_{S}^{2}\mathcal{A}^{(S)}-2qF\;.\eeq
Consequently, the field strength perturbations (\ref{eq:mwpertsgen}) have the following components
\beq 
\begin{split}
 &\delta \mathcal{F}_{tr}^{(S)}=\frac{\mathbb{S}}{kr^{2}}\left[k_{S}^{3}\mathcal{A}^{(S)}+q(2k_{S}F+f_{r}(r\partial_{r}f-f)+rf\partial_{r}f_{r})\right]\;,\\
 &\delta\mathcal{F}_{ti}^{(S)}=\frac{f}{k_{S}r}(qf_{r}+k_{S}r\partial_{r}\mathcal{A}^{(S)})\partial_{i}\mathbb{S}\;,\\
 &\delta \mathcal{F}_{ri}^{(S)}=\frac{\partial_{t}\mathcal{A}^{(S)}}{f}\partial_{i}\mathbb{S}\;.
\end{split}
\eeq
As with the metric perturbations, the field strength perturbations can be explicitly written in terms of master fields $\Omega^{(S)}$ and $\mathcal{A}^{(S)}$ through expressions (\ref{eq:expfab}) and (\ref{eq:Fabmastfield}). 

\vspace{2mm}

\noindent \textbf{Perturbations about the RN black hole}

Let us apply the above formalism to the non-extremal RN black hole. As with the vector sector, the linearly perturbed Einstein-Maxwell equations reduce to a pair of coupled master field equations of motion for $\Omega^{(S)}$ and $\mathcal{A}^{(S)}$ that can be decoupled by introducing the following linear combination
\beq \Phi^{(S)}_{\pm}=a_{\pm}\Phi^{(S)}+b_{\pm}\mathcal{A}^{(S)}\;,\label{eq:decoupmsfieldsscal}\eeq
for $\Omega^{(S)}\equiv rH\Phi^{(S)}$ and coefficients
\beq 
\begin{split} 
&a_{+}=\frac{m_{S}Q}{2}+\frac{3(M+\mu)}{2r}Q\;,\quad b_{+}=\frac{3(M+\mu)Q}{q}\;,\\
&a_{-}=3(M+\mu)-\frac{4Q^{2}}{r}\;,\quad b_{-}=-\frac{8Q^{2}}{q}\;,
\end{split}
\eeq
with 
\beq \mu^{2}=M^{2}+\frac{4m_{S}Q^{2}}{9}\;.\label{eq:musqRN}\eeq
Further, here $H=m_{S}+3x-4z$, for $x=\frac{2M}{r}$, $z=\frac{Q^{2}}{r^{2}}$, and $m_{S}=k_{S}^{2}-2$.

Then the coupled master field equations become the following pair of decoupled equations
\beq \Box\Phi^{(S)}_{\pm}-\frac{1}{f}V^{(S)}_{\pm}\Phi^{(S)}_{\pm}=0\;,\label{eq:decmastfeqn}\eeq
for effective potentials
\beq V^{(S)}_{\pm}=\frac{fU_{\pm}}{64r^{2}H_{\pm}^{2}}\;,\label{eq:VSpot}\eeq
with 
\beq H_{+}=1-3x\delta \;,\quad H_{-}=m_{S}+3(1+m_{S}\delta)x\;,\quad 
 \delta =\frac{1}{2m_{S}}\left(\frac{\mu}{M}-1\right)\;,\eeq
and (see Eq. (5.63) of \cite{Kodama:2003kk}  with $n=2$ and $y=0$)
\beq
\begin{split}
U_{+}=&
\frac{64}{r^{4}}\Big(
k_{S}^{2} r^{4}
- 6 M r^{2} \big(6 M + (k_{S}^{2}-2) r\big)\delta
+ 288 M^{3} r\delta^{2}\\
&+ 216 M^{3} \big((k_{S}^{2}-2) r - 3 M\big)\delta^{3}
- 648 (k_{S}^{2}-2) M^{4}\delta^{4}
\Big)\;,
\end{split}
\eeq
\beq
\begin{split}
U_{-}=&
64\Bigg(
k_{S}^{2}(k_{S}^{2}-2)^{2}
+ \frac{36 (k_{S}^{2}-2) M^{2}\big(1+(k_{S}^{2}-2)\delta\big)}{r^{2}}
+ \frac{6 (k_{S}^{2}-2)^{2} M\big(1+(k_{S}^{2}-2)\delta\big)}{r}
\\
&- \frac{648 M^{4}\delta\big(1+(k_{S}^{2}-2)\delta\big)^{3}}{r^{4}}
- \frac{72 M^{3}\big(1+(k_{S}^{2}-2)\delta\big)^{2}
\big(3 (k_{S}^{2}-2)\delta - 1\big)}{r^{3}}
\Bigg)\;.
\end{split}
\eeq
Also note $Q^{2}=9M^{2}\delta(1+m_{S}\delta)$, such that $Q=0$ corresponds with $\delta=0$.

\section{WKB analysis of large angular momentum limit} \label{app:WKBlargeL}

Here we provide details for solving the master field equations, 
\beq \label{masterfdwkb}
\left(-\frac{1}{\mathfrak{L}^{2}}\partial^{2}_{r^{\ast}}+\tilde{V}_{\pm}^{(S,V)}\right)\phi^{(S,V)}_{\pm}(r^{\ast})=\frac{\omega^{2}}{\mathfrak{L}^{2}}\phi_{\pm}^{(S,V)}(r^{\ast})\;,
\eeq
in the large-angular momentum limit using a WKB approximation as described in Section \ref{sec:largeLdyn}. 

To proceed, consider the following solution ansatz
\begin{align}\label{ansatzWKB}
    \phi_{\pm}(r^*)&=c_{\pm} \exp\left( i \L \int^{r^*} d\tilde{r} \sum_n^{\infty} \frac{1}{\L^n}\sigma_n^{\pm}(\tilde{r})\right)\;,
\end{align}
where recall $r^{\ast}$ denotes a tortoise coordinate and $c_{\pm}$ are undetermined constants. 
For simplicity, we suppress the index indicating whether the perturbations correspond to the vector or scalar sector, as the analysis presented here applies equally to both. Substituting this ansatz into \eqref{masterfdwkb}, we iteratively solve for the functions $\sigma_n^{\pm}$ order-by-order in the large-$\mathfrak{L}$ expansion.

At leading order we obtain a quadratic equation with solutions
\begin{align}\label{sigma0wkb}
    \sigma_0^{\pm}&=\pm\sqrt{\frac{\omega^2}{\L^2}-\tilde{V}_{\pm}^{(0)}},
\end{align}
where $\tilde{V}_{\pm}^{(0)}$ is defined in \eqref{expansionpotentialL}. We emphasize that the $\pm$ sign appearing in front of the square root is entirely independent of the $\pm$ label on the functions $\sigma_n^{\pm}$, the latter distinguishing the two different potentials. Note, moreover, that $\tilde{V}_{\pm}<\tilde{V}_{\pm}(r_t^*)=\frac{\omega^2}{\L^2}$, so that the quantity appearing under the square root is real and positive throughout the region of interest, namely between the horizon and the turning point. Furthermore, assuming that $\omega$ admits a large-$\mathfrak{L}$ expansion, only the leading order contribution, $\omega_0$, enters \eqref{sigma0wkb}. Finally, recall that we select solutions which are purely ingoing at the horizon, i.e., those which behave as $\sim e^{-i\omega r^*}$. Since near the horizon, $\sigma_0^{\pm}\approx \pm |\frac{\omega}{\L}|$, we need to select the branch with the minus sign. In the following, we assume $\omega_0>0$ at leading order in the large-$\L$ expansion. We will comment on the opposite sign choice momentarily.

Meanwhile, 
at the first subleading order we obtain
\begin{align}
    \sigma_1^{\pm}&=\frac{i\partial_{r^*}\sigma_0^{\pm}-\tilde{V}^{(1/\L)}_{\pm}}{2\sigma_0^{\pm}},
\end{align}
where $\tilde{V}^{(1/\L)}_{\pm}$ is defined in \eqref{expansionpotentialL}.

As is well known in the context of the WKB approximation, the ansatz \eqref{ansatzWKB} is valid only away from the turning point of the potentials, specifically, 
\begin{align}
    |r^*-r^*_t|\gg \L^{-2/3}\;.
\end{align}
Let us now analyze the solutions in the vicinity of the turning point by zooming into a surrounding region of width $\L^{-2/3}$. We introduce the radial coordinate
\begin{align}
    \xi&\equiv (\L^2\partial_{r^*}\tilde{V}_{\pm}(r_t^*))^{1/3}(r_t^*-r^*)
\end{align}
and expand the potentials near the turning point,
\begin{align}
    \tilde{V}_{\pm}(r^*)&=\frac{\omega^2}{\L^2}+\partial_{r^*}\tilde{V}_{\pm}(r^*-r_t^*)+\mathcal{O}((r^*-r_t^*)^2).
\end{align}
In terms of the new radial coordinate, the master-field equations reduce to the Airy differential equation
\begin{align}
    \partial_{\xi}^2\phi_{\pm}+\xi\phi_{\pm}=0\;,
\end{align}
with general solution
\begin{align}\label{generalairy}
\phi_{\pm}(\xi)=c_1 \text{Ai}(-\xi)+ c_2 \text{Bi}(-\xi)\;.
\end{align}
Note that $\xi>0$ when approaching the turning point from the horizon.

Let us now connect the far \eqref{ansatzWKB} and near turning point \eqref{generalairy} solutions. Using that near the turning point, in the large-$\mathfrak{L}$ expansion, $\sigma_0^{\pm}\approx -\sqrt{(\partial_{r_*}\tilde{V}_{\pm}^{(0)}(r_t^*))(r_t^*-r^*)}$ and $\sigma_1^{\pm }\approx \frac{i \partial_{r^*}\sigma_0^{\pm}}{2\sigma_0^{\pm}}$, we find
\begin{align}\label{asymatching}
    \phi_{\pm}(\xi)&=c_{\pm} \frac{e^{\frac{2i}{3}\xi^{3/2}}}{\xi^{1/4}}\;,
\end{align}
where we absorbed extra $\xi$-independent terms into the constants $c_{\pm}$. Note that \eqref{asymatching} perfectly matches the asymptotic $\xi\rightarrow\infty$ behavior of the combination of Airy functions
\begin{align}
    \text{Bi}(-\xi)+i\text{Ai}(-\xi) \sim \text{Ai}(-e^{\frac{2\pi i}{3}}\xi)\;,
\end{align}
where $\sim$ indicates proportionality factors we can absorb into the integration constants $c_{1,2}$ in \eqref{generalairy}. Using
\begin{align}
    r^*(r)&\approx r_t^*+\frac{r-r_t}{f(r_t)}\;,
\end{align}
we conclude the solution near the turning point that is purely ingoing at the horizon is
\begin{align}\label{matchedsolution}
    \phi_{\pm}(r)=c_{\pm} \text{Ai}(e^{\frac{2\pi i}{3}}\gamma(r-r_t))\;,
\end{align}
for some positive real constant $\gamma$.

Let us now comment on the choice of sign of $\omega_{0}$. Had we instead chosen $\omega_0<0$, we would have had to select the opposite sign for $\sigma_0^{\pm}$. Tracking all signs consistently, this would instead lead to the choice $\phi_{\pm}(r)=c_{\pm} \text{Ai}(e^{-\frac{2\pi i}{3}}\gamma(r-r_t))$.

Finally, let us consider a boundary located close to the turning point, $\mathfrak{r}\approx r_t$.  It is beneficial to introduce the near-boundary radial coordinate $r=\mathfrak{r}-\alpha \tilde{\rho} \L^{-2/3}$, where $\alpha>0$ is a constant. It is straightforward to verify that, in the large-$\mathfrak{L}$ limit, the coordinate $\zeta$ defined in \eqref{radialzeta} coincides with $\tilde{\rho}$ for an appropriate choice of $\alpha$. Expressing the master field equations in terms of $\tilde{\rho} $, and using the result \eqref{matchedsolution} for the selection of the Airy function, we conclude that when the boundary is in the vicinity of the turning point of the potentials, the solutions to the master field equations which are ingoing at the horizon have the form
\begin{align}
    \phi_{\pm}(\tilde{\rho} )&=c_{\pm} \text{Ai}(-e^{\frac{2\pi i}{3}}\tilde{\gamma}\tilde{\rho} ),
\end{align}
for some positive constant $\tilde{\gamma}$. Allowing an $\mathcal{O}(\L^{-2/3})$ separation between the boundary and the turning point shifts the Airy argument by an $\mathcal{O}(1)$ constant, denoted by $\nu$ in \eqref{eq:solnphilargeL}. This is the main result of this appendix, which motivates the choice \eqref{eq:solnphilargeL} in the main text.

\section{Linearized dynamics with umbilic conformal boundary} \label{app:umbilicbc}
In this appendix we consider linearized perturbations about the RN black hole with an umbilic conformal boundary that sits at the outer photon sphere. Here, the boundary conformal stress tensor vanishes. As discussed in Section \ref{sec:largeLdyn}, the large-$\L$ expansion leading to the $\L^{1/3}$ instabilities breaks down when the conformal boundary is umbilic \cite{Anninos:2025zgr}. As in \cite{Arias:2026csl,Anninos:2026bmd}, here we find that linearized perturbations around the photon sphere do not have modes that grow exponentially at a rate that diverges when $\L \to \infty$.

\noindent\textbf{Set-up and imposing boundary conditions.} The umbilic conformal boundary of the RN black hole is placed at the outer photon sphere,
\begin{align}
\mathfrak r_u=\frac12\left(3M+\sqrt{9M^2-8Q^2}\right)\;.
\end{align}
We note that $2M\leq \mathfrak{r}_u\leq 3M$, where $2M$ corresponds to the extremal black hole, while $3M$ corresponds to the Schwarzschild case.

We study scalar-type linearized perturbations about this background. 
As observed in \cite{Arias:2026csl}, the gauge used in the main text to automatically preserve the conformal class of the boundary metric becomes singular at the umbilic surface \eqref{eq:delKbc}. We therefore work in Regge--Wheeler gauge, which in the notation used in Appendix \ref{app:KIformalism}, amounts to setting $f_t=f_r=H_T=0$ (see \eqref{eq:scalmetperts}), so that the nonvanishing metric perturbations are 
\begin{align}
h_{ab}^{(S)}&=f_{ab}(r)e^{-i\omega t}\mathbb{S}\;,\qquad h_{ij}^{(S)}=2r^2\gamma(r)\sigma_{ij}e^{-i\omega t}\mathbb{S}\;.
\end{align}
We supplement the Regge--Wheeler perturbation by a
boundary-displacing diffeomorphism,
$h_{\mu\nu}^{\mathrm{diff}}=\mathcal{L}_{\xi}\bar g_{\mu\nu}$,
with radial component
\begin{align}
    \xi_r = e^{-i\omega t}G_r(r)\mathbb{S}.
\end{align}
Requiring the conformal class of the induced metric to remain fixed gives
\begin{align}\label{conformalclassbc}
f_{tt}(\mathfrak r)
+2f(\mathfrak r)\gamma(\mathfrak r)
+2f(\mathfrak r)\frac{2Q^2-3M\mathfrak r+\mathfrak r^2}
{\mathfrak r^3}\,G_r(\mathfrak r)=0\;.
\end{align}
At the umbilic boundary $\mathfrak r=\mathfrak r_u$, the coefficient of $G_r$ vanishes. The remaining boundary condition, $\delta K|_{\Gamma}=0$, relates the radial diffeomorphism to the metric perturbations. Its explicit expression is lengthy and will not be needed below.

In this umbilic case, for a given $l \geq 1$, the gravitational CBCs alone admit a
boundary-displacing diffeomorphism, just like in the Schwarzschild case \cite{Arias:2026csl}. However, for nonzero charge, this perturbation is excluded by the Maxwell
Dirichlet condition, so there are no physical diffeomorphisms with $l\geq 1$ in this case. The spherically symmetric mode is discussed in the main text.

Thus, we are only left with bulk perturbations. At the umbilic boundary, \eqref{conformalclassbc}
reduces to
\begin{align}
f_{tt}(\mathfrak r_u)
+2f(\mathfrak r_u)\gamma(\mathfrak r_u)=0\;.
\end{align}
The radial displacement enters both the fixed-mean-curvature
condition, $\delta K|_\Gamma=0$, and the Maxwell Dirichlet
condition. For nonzero charge, the latter can be used to
eliminate $G_r(\mathfrak r_u)$ in terms of the bulk
perturbations. Expressing the metric and Maxwell perturbations in terms of the master fields $\phi_\pm$
then yields two coupled boundary conditions, corresponding
to preservation of the conformal class and of the mean
curvature, which together fix the allowed frequencies. We omit the intermediate steps and directly analyze the resulting boundary
conditions in the large-$\L$ limit below.

\vspace{2mm}

\noindent\textbf{Large-$\L$ limit.}
We solve the master-field equations at large $\L$ using the WKB approximation of Appendix \ref{app:WKBlargeL}. At leading order, the effective potential has a maximum at the umbilic radius $\mathfrak r_u$, so the usual simple-turning-point approximation becomes inadequate when the turning point approaches the boundary.

Let $r_t^*$ and $\mathfrak r_u^*$ denote the turning point and umbilic boundary in tortoise coordinates, respectively. We parametrize their separation by
\begin{align}
\delta\equiv\mathfrak r_u^*-r_t^*>0\;,
\qquad
\frac{\delta}{M}\sim\L^{-\alpha}\;,
\qquad \alpha\geq0\;.
\end{align}
For $\alpha=0$, the separation remains finite, while for $\alpha>0$ the turning point approaches the boundary as $\L\to\infty$.

The WKB solution can be matched to the near-turning-point solution provided an overlap region exists. For RN, this requires
\begin{align}
\frac{1}{\L^\alpha}\gg r_t^*-r^*
\gg\max\left(
\frac{1}{\L^{(2-\alpha)/3}},
\frac{1}{\L^{1-\alpha}}
\right)\;,
\end{align}
where $r^*$ lies on the horizon side of the turning point and all distances are understood in units of $M$. The first lower bound arises from the usual WKB validity condition near a turning point, while the second reflects the $\L^{-1}$ correction to the effective potentials \eqref{expansionpotentialL}, absent in Schwarzschild.

The two lower bounds become comparable at $\alpha=1/2$, where the overlap region disappears. This distinguishes three regimes: $0\leq\alpha<1/2$, where WKB and Airy solutions can be matched; $\alpha=1/2$, where the turning point approaches the potential maximum on the $\L^{-1/2}$ scale; and $\alpha>1/2$, where the turning point lies within this near-maximum region. We analyze these cases separately below.

\textbf{Case I: $0\leq\alpha<\frac{1}{2}$.} Matching the WKB solutions to the Airy solutions near the turning point and imposing the conformal and gauge-field boundary conditions yields no allowed frequencies. Thus, there are no solutions satisfying the boundary conditions in this regime.

\textbf{Case II: $\alpha=\frac{1}{2}$.} The relevant region near the maximum of the effective potentials has width $\delta\sim\L^{-1/2}$. We introduce a rescaled radial coordinate $y$ through
\begin{align}
    r&=\mathfrak r_u
    \left(
    1+
    \frac{\sqrt{f(\mathfrak r_u)}}
    {(2-3M/\mathfrak r_u)^{1/4}}
    \frac{y}{\sqrt{\L}}
    +\mathcal{O}(\L^{-1})
    \right).
\end{align}
A consistent expansion of the frequencies takes the form
\begin{align}
    \omega=\omega_0\L+\omega_1+\cdots\;.
\end{align}
At leading order, the master-field equations fix
\begin{align}\label{usualomega0RN}
    \omega_0=\pm\frac{\sqrt{f(\mathfrak r_u)}}{\mathfrak r_u}\;.
\end{align}
At the next order, the equations reduce to parabolic-cylinder differential equations \cite{Hadar:2022xag}. Selecting the solutions which are ingoing at the horizon, we obtain
\begin{align}\label{RNumbilicmaster}
    \phi_+&=c_+D_{\nu_+}\left((-1+i)y\right),
    \qquad
    \nu_+=-\frac{1}{2}
    -i\sqrt{\frac{\mathfrak r_u-3M}{6M-4\mathfrak r_u}}
    +\frac{i\mathfrak r_u^{3/2}\omega_1}
    {\sqrt{(2\mathfrak r_u-3M)f(\mathfrak r_u)}}\;,\\
    \phi_-&=c_-D_{\nu_-}\left((-1+i)y\right),
    \qquad
    \nu_-=-\frac{1}{2}
    +i\sqrt{\frac{\mathfrak r_u-3M}{6M-4\mathfrak r_u}}
    +\frac{i\mathfrak r_u^{3/2}\omega_1}
    {\sqrt{(2\mathfrak r_u-3M)f(\mathfrak r_u)}}\;.
\end{align}
Here $D_\nu$ denotes the parabolic-cylinder function.

Imposing the conformal and gauge-field boundary conditions at $y=0$ and eliminating the relative normalization of the two master fields, we find the following condition for $\omega_1$
\begin{align}\label{umbiliceqfinal}
    \frac{
\left(4\mathfrak{r}_u^2\omega_1-\sqrt{(3M-\mathfrak{r}_u)(\mathfrak{r}_u-M)}\right)^2
}{
\Gamma\left(-\frac{\nu_-}{2}\right)
\Gamma\left(\frac{1-\nu_+}{2}\right)
}
+
\frac{
\left(4\mathfrak{r}_u^2\omega_1+\sqrt{(3M-\mathfrak{r}_u)(\mathfrak{r}_u-M)}\right)^2
}{
\Gamma\left(\frac{1-\nu_-}{2}\right)
\Gamma\left(-\frac{\nu_+}{2}\right)
}
=0,
\end{align}
where $\nu_{\pm}$ defined in \eqref{RNumbilicmaster} also depend on $\omega_1$. We note that in the Schwarzschild limit $\mathfrak{r}_u\to 3M$, the two terms in the spectral equation become identical and the equation factorizes as $\omega_1^2 D_\nu(0)D'_\nu(0)=0$. This yields the two towers $\omega_1=-i(4n+3)/(6\sqrt{3}\,M)$ and $\omega_1=-i(4n+1)/(6\sqrt{3}\,M)$, as found in \cite{Arias:2026csl}, together with the degenerate root $\omega_1=0$, which corresponds to the $\alpha>\frac12$ case. For nonzero charge, the degeneracy is lifted: the two parabolic-cylinder indices are split, $\nu_{+}\neq\nu_-$, and the two terms in the spectral equation acquire opposite charge-dependent shifts, so that the Schwarzschild factorized condition is replaced by the coupled equation \eqref{umbiliceqfinal}.

\begin{figure}[t!]
 \centering  \includegraphics[width=.5\textwidth]{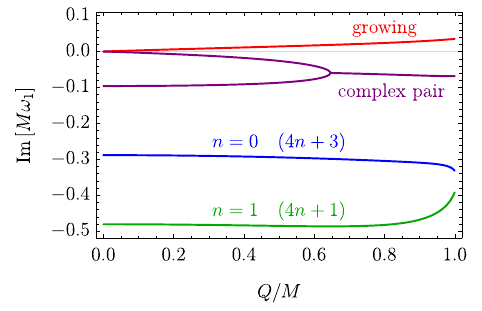}
 \caption{Numerical solutions for the imaginary part of $M\omega_1$ in the umbilic case, interpolating between the Schwarzschild and the extremal cases. We show only the first five modes of the infinite spectrum. The zero mode of Schwarzschild splits into a purely imaginary growing mode and a purely imaginary decaying mode. The imaginary part of the growing mode remains positive all the way to the extremal limit. The purely decaying mode combines with the first mode of the Schwarzschild tower to give a pair of complex frequencies. The imaginary parts of the other Schwarzschild modes remain negative in the whole range and these modes do not mix (bottom two curves).} \label{fig:umbilic}
 \end{figure}

In general, the spectral equation is complicated and has to be solved numerically. Nevertheless, some analytic information can be extracted perturbatively near the Schwarzschild limit. Moving slightly away from Schwarzschild, we find numerically that the corrections to the nonzero modes scale as $(Q/M)^2$. Expanding the spectral equation at small $Q/M$, the two towers become\footnote{These closed forms are conjectures that  agree, at least, with the first $100$ overtones in each tower.}
\begin{align}
M\omega_1^{(n)}
&=
-\frac{i(4n+3)}{6\sqrt{3}} \nonumber \\
& \qquad 
-\frac{i}{108\sqrt{3}}
\left[
4n+3+\frac{8}{4n+3}+\frac{2}{n+1}+4\log 2+4H_n-4H_{2n+2}
\right]
\left(\frac{Q}{M}\right)^2
+\mathcal{O}\!\left(\frac{Q^4}{M^4}\right),
\\
M\omega_1^{(n)}
&=
-\frac{i(4n+1)}{6\sqrt{3}}
-\frac{i}{108\sqrt{3}}
\left[
4n+1-\frac{8}{4n+1}+4\log 2+4H_n-4H_{2n}
\right]
\left(\frac{Q}{M}\right)^2
+\mathcal{O}\!\left(\frac{Q^4}{M^4}\right),
\end{align}
where $H_n$ denotes the $n$-th harmonic number, $H_n=\sum_{k=1}^n 1/k$, with $H_0=0$. Thus, the two Schwarzschild towers remain purely imaginary at this order, with their leading charge corrections entering quadratically in $Q/M$. 
Note that the complicated dependence on $n$ of the correction makes the modes not be equally spaced anymore. Nevertheless, at large overtone number $n$, both towers become asymptotically equally spaced. Expanding the spacing at small $Q/M$, we find
\begin{align}
M\left(\omega_{1,n+1}-\omega_{1,n}\right)
=
-\frac{2i}{3\sqrt{3}}
\left[
1+\frac{1}{18}\left(\frac{Q}{M}\right)^2
\right]
+\mathcal{O}\!\left(\frac{1}{n^2},\frac{Q^4}{M^4}\right).
\end{align}
The zero-frequency solution behave differently. Turning on a small charge gives
\begin{align}
M\omega_1
=
\pm \frac{i}{18\sqrt{3}}\frac{Q}{M}
+\mathcal{O}\!\left(\frac{Q^2}{M^2}\right),
\end{align}
such that we get a growing mode.

The other limit in which the equation \eqref{umbiliceqfinal} simplifies is the extremal case, $\mathfrak{r}_u=2M$. In this case, the equation \eqref{umbiliceqfinal} becomes
\begin{equation}
\frac{\left(1-16M\omega_1\right)^2}
{\Gamma\left(\frac{3}{4}
+\frac{i\left(1-8M\omega_1\right)}{2\sqrt{2}}\right)
\Gamma\left(\frac{1}{4}
-\frac{i\left(1+8M\omega_1\right)}{2\sqrt{2}}\right)}
+
\frac{\left(1+16M\omega_1\right)^2}
{\Gamma\left(\frac{1}{4}
+\frac{i\left(1-8M\omega_1\right)}{2\sqrt{2}}\right)
\Gamma\left(\frac{3}{4}
-\frac{i\left(1+8M\omega_1\right)}{2\sqrt{2}}\right)}
=0 .
\end{equation}
Solving numerically for $M\omega_1$, we find the roots closest to the origin to be $M\omega_1\simeq 0.03513\,i$, $M\omega_1\simeq \pm 0.09910-0.06865\,i$, $M\omega_1\simeq -0.33190\,i$, $M\omega_1\simeq -0.39251\,i$, and $M\omega_1\simeq -0.64515\,i$. In particular, one of the roots has positive imaginary part and leads to a growing mode. All the other roots we inspected numerically are purely imaginary, with negative imaginary part.

In the large-damping regime, with $i M\omega_1\gg1$, while still remaining within the regime of validity of the large-$\L$ expansion, the spectrum approaches a simple tower structure.
The spectral condition reduces to $\cosh(4\sqrt{2}\pi M \omega_1)=0$. The highly damped roots therefore organize again into two interlaced towers,
\begin{align}
M\omega_{1,n}^{(1)} &\simeq -\frac{i(4n+1)}{8\sqrt{2}}, \qquad
M\omega_{1,n}^{(2)} \simeq -\frac{i(4n+3)}{8\sqrt{2}},
\qquad n\gg1,
\end{align}
each with asymptotic spacing $M\Delta\omega_1\simeq-i/(2\sqrt{2})$.

For the lowest-lying modes, we study numerically the interpolation between the Schwarzschild and extremal limits, see Figure \ref{fig:umbilic}. Tracking the roots as the charge is increased, we find that one of the branches emerging from the degenerate Schwarzschild zero mode develops a positive imaginary part and connects continuously to the growing mode of the extremal solution. The other branch is damped and eventually collides with the lowest mode of the Schwarzschild $4n+1$ tower. Beyond the collision, the two roots acquire nonzero real parts and form a complex pair. The remaining damped modes that we have tracked do not exhibit such mixing.

\textbf{Case III: $\alpha>\frac{1}{2}$.}
The boundary and turning point approach each other faster than $\L^{-1/2}$. At leading order, the master-field solutions are therefore still given by \eqref{RNumbilicmaster}, but with the constant frequency correction set to zero, $\omega_1=0$. However, the $\alpha=\frac12$ spectral condition \eqref{umbiliceqfinal} admits no solution with $\omega_1=0$ for nonzero charge. Hence, there are no modes satisfying the boundary conditions in the regime $\alpha>\frac12$.

\section{Details of the computations in the near-extremal limit} \label{app:detailsnearextremal}

Here we provide additional details supplementing the linearized analysis of the stretched horizon near the near-extremal RN black hole in Section \ref{section6:nearextremallimit}.

\subsection{The scalar sector equation for the frequencies}

The coefficients appearing in \eqref{eqscaalrne} are
\begin{align}
    A&=(l+2)
\bigl(l+iQ\omega\bigr)
\bigl(l+1+iQ\omega\bigr)
\Big[
l(l+1)\varrho(2+\varrho)
\Bigl(
l-2+2(l^2-1)\varrho(2+\varrho)
\Bigr)
\nonumber\\
&-\Bigl(
(l+1)(4l-3)\varrho(2+\varrho)-2
\Bigr)Q^2\omega^2
+2Q^4\omega^4
\Big]    \\
B&=-l^2(l+1)^2\varrho(2+\varrho)
\Bigl[
\bigl(4l(l+1)+1\bigr)\varrho^2(2+\varrho)^2+2\bigl(l(l+1)-2\bigr)\varrho(2+\varrho)
+2l(l+1)-7
\Bigr]\nonumber\\
&+\Bigl[
18l^2(l+1)^2\varrho^2(2+\varrho)^2
+2\bigl(2l(l+1)-1\bigr)
  \bigl(l(l+1)-1\bigr)\varrho(2+\varrho)
-6l(l+1)
\Bigr]Q^2\omega^2
\nonumber\\
&-\Bigl[
\bigl(22l(l+1)-2\bigr)\varrho(2+\varrho)
+6\bigl(l(l+1)-1\bigr)
\Bigr]Q^4\omega^4
+6Q^{6}\omega^6\\
C&=-(l-1)
\bigl(l-iQ\omega\bigr)
\bigl(l+1-iQ\omega\bigr)
\Big[
l(l+1)\varrho(2+\varrho)
\Bigl(
2l(l+2)\varrho(2+\varrho)-l-3
\Bigr)
\nonumber\\
&\qquad
- \Bigl(
l(4l+7)\varrho(2+\varrho)-2
\Bigr)Q^2\omega^2
+2Q^4\omega^4
\Big].
\end{align}

\subsection{The large-$\varrho$ limit of the associated Legendre functions}
Here we show that, in the limit $\varrho\rightarrow\infty$,
after the frequency rescaling $\omega\to\varrho\omega$, the associated Legendre functions $P^{i\varrho\omega Q}_{n}(1+\varrho)$ reduce to Hankel functions, up to multiplicative coefficients that cancel in the ratios appearing in the equations from Section \ref{section6:nearextremallimit}. The formulas that we use here can be found in \href{https://dlmf.nist.gov/10}{Digital Library of Mathematical Functions}. We denote
\begin{align}
x&=1+\varrho,\qquad\mu=iQ\varrho\,\omega,\qquad
z= Q\omega,
\end{align}
so that $\mu=i\varrho z$. We are interested in the $\varrho\to\infty$ limit, with $n$ and $z\ne0$ fixed.

We start from the definition of the associated Legendre functions. For $x>1$
\begin{align}
P_\nu^\mu(x)
=
\left(\frac{x+1}{x-1}\right)^{\mu/2}
\mathbf{F}\left(
\nu+1,-\nu;1-\mu;\frac{1-x}{2}
\right),
\end{align}
where $\mathbf{F}$ denotes the regularized hypergeometric function. Setting $\nu=n\in\mathbb{N}$ and using the notations introduced before
\begin{align}
P_n^{\,i\varrho z}(1+\varrho)
=
\left(\frac{\varrho+2}{\varrho}\right)^{i\varrho z/2}
\mathbf{F}\left(
n+1,-n;1-i\varrho z;-\frac{\varrho}{2}
\right).
\end{align}
Since one of the first two parameters is $-n$, the hypergeometric series terminates at $n$,
\begin{align}
\mathbf{F}\left(
n+1,-n;1-i\varrho z;-\frac{\varrho}{2}
\right)
=
\sum_{k=0}^{n}
\frac{(n+1)_k(-n)_k}
{\Gamma(1-i\varrho z+k)\,k!}
\left(-\frac{\varrho}{2}\right)^k.
\end{align}
Using the definition of the Pochhammer symbol
\begin{align}
(n+1)_k&=\frac{(n+k)!}{n!},\quad
(-n)_k=(-1)^k\frac{n!}{(n-k)!},
\end{align}
and factoring out $\Gamma(1-i\varrho z)^{-1}$, we obtain
\begin{align}
\mathbf{F}
=
\frac{1}{\Gamma(1-i\varrho z)}
\sum_{k=0}^{n}
\frac{(n+k)!}{(n-k)!k!}
\frac{(\varrho/2)^k}
{(1-i\varrho z)_k}.
\end{align}
For fixed $k$, in the large-$\varrho$ limit,
\begin{align}
(1-i\varrho z)_k
=
\prod_{j=0}^{k-1}(1-i\varrho z+j)
\sim
(-i\varrho z)^k,
\end{align}
so that the regularized hypergeometric function 
\begin{align}
\mathbf{F}
\sim
\frac{1}{\Gamma(1-i\varrho z)}
\sum_{k=0}^{n}
\frac{(n+k)!}{2^k k!(n-k)!}
\frac{i^k}{z^k}.
\end{align}
The remaining prefactor gives
\begin{align}
\left(\frac{\varrho+2}{\varrho}\right)^{i\varrho z/2}
\rightarrow
e^{iz},
\end{align}
and therefore
\begin{align}
P_n^{\,i\varrho z}(1+\varrho)
\sim
\frac{e^{iz}}{\Gamma(1-i\varrho z)}
\sum_{k=0}^{n}
\frac{(n+k)!}{2^k k!(n-k)!}
\frac{i^k}{z^k}.
\end{align}
It is straightforward to identify the finite sum with the spherical Hankel function of the first kind
\begin{align}
h_n^{(1)}(z)
=
e^{iz}
\sum_{k=0}^{n}
i^{\,k-n-1}
\frac{(n+k)!}{2^k k!(n-k)!z^{k+1}},
\end{align}
or directly with the Hankel functions of the first kind, related by
\begin{align}
h_n^{(1)}(z)
=
\sqrt{\frac{\pi}{2z}}\,
H_{n+\frac12}^{(1)}(z).
\end{align}
We finally obtain
\begin{align}
P_n^{\,i\varrho z}(1+\varrho)
\sim
\frac{i^{n+1}}{\Gamma(1-i\varrho z)}
\sqrt{\frac{\pi z}{2}}\,
H_{n+\frac12}^{(1)}(z).
\end{align}
Apart from the phase factor $i^{n+1}$, the prefactor is
independent of $n$ and therefore cancels in ratios of
associated Legendre functions. Consequently, the ratios appearing in the frequency equations of Section~\ref{section6:nearextremallimit} satisfy
\begin{equation}
R_n \longrightarrow
i\,\frac{H_{n+\frac12}^{(1)}(z)}
        {H_{n-\frac12}^{(1)}(z)},
\qquad
R_{l+1}R_l \longrightarrow
-\frac{H_{l+\frac32}^{(1)}(z)}
       {H_{l-\frac12}^{(1)}(z)},
\end{equation}
as $\varrho\to\infty$, where $z=Q\omega$.

\bibliography{bdryrefs}

\end{document}